\documentclass{article}
\usepackage{fullpage}
\usepackage[hidelinks, colorlinks = true]{hyperref}
\usepackage{multirow}

\usepackage{amssymb}
\newcommand{\C}{\ensuremath{\mathbb{C}}}
\newcommand{\D}{\ensuremath{\mathcal{D}}}
\newcommand{\E}{\ensuremath{\mathbb{E}}}
\renewcommand{\H}{\ensuremath{\mathcal{H}}}
\newcommand{\N}{\ensuremath{\mathbb{N}}}
\renewcommand{\P}{\ensuremath{\mathbb{P}}}
\newcommand{\R}{\ensuremath{\mathbb{R}}}

\newcommand{\W}{\ensuremath{\mathcal{W}}}

\usepackage{amsmath}
\DeclareMathOperator{\ADV}{ADV}
\DeclareMathOperator{\diag}{diag}

\newcommand{\norm}[1]{\ensuremath{\left\|#1\right\|}}
\newcommand{\ket}[1]{\ensuremath{\left|#1\right\rangle}}
\newcommand{\bra}[1]{\ensuremath{\left\langle#1\right|}}
\newcommand{\braket}[2]{\ensuremath{\left\langle#1\middle|#2\right\rangle}}

\newcommand{\Q}{\mathsf{Q}}
\newcommand{\SparseTriangle}{\mathtt{SparseTriangle}}
\newcommand{\UniformDegreeTriangle}{\mathtt{UniformDegreeTriangle}}

\newcommand{\Clique}{\mathtt{Clique}}

\usepackage{amsthm}
\usepackage{cleveref}

\newtheorem{theorem}{Theorem}[section]
\newtheorem{corollary}[theorem]{Corollary}
\newtheorem{lemma}[theorem]{Lemma}
\newtheorem{proposition}[theorem]{Proposition}
\theoremstyle{definition}
\newtheorem{definition}[theorem]{Definition}

\IfFormatAtLeastF{2026-06-01}{
	\AddToHook{env/corollary/begin}{\crefalias{theorem}{corollary}}
	\AddToHook{env/lemma/begin}{\crefalias{theorem}{lemma}}
	\AddToHook{env/proposition/begin}{\crefalias{theorem}{proposition}}
	\AddToHook{env/definition/begin}{\crefalias{theorem}{definition}}
}

\usepackage{tikz}
\usepackage{enumitem}
\IfFileExists{bbm.sty}{\usepackage{bbm}}{\let\mathbbm\mathbf}
\usepackage{mathtools}

\title{Sparse clique detection through amortized nested quantum walks}
\title{Sparse clique detection: where amortization and nesting meet}
\title{Sparse Clique Detection with Amortized and Nested Quantum Walks}
\title{Walking Deeper, Querying Less: Amortized Quantum Algorithms for Clique Finding}
\title{Nested Walks, Amortized Costs: \\
	Quantum Algorithms for Clique Detection}

\usepackage{authblk}
\author[1]{Arjan Cornelissen}
\author[2]{Amin Shiraz Gilani}
\author[3]{Subhasree Patro}
\affil[1]{Department of Computer Science, Cambridge University}
\affil[2]{Joint Center for Quantum Information and Computer Science, University of Maryland}
\affil[3]{Department of Mathematics and Computer Science, Eindhoven University of Technology}

\makeatletter
\renewcommand{\@author}{\AB@authlist}
\newcommand{\affiliationfootnote}{%
	\begingroup
	\renewcommand{\@makefntext}[1]{\noindent ##1}%
	\begin{NoHyper}\footnotetext{\AB@affillist}\end{NoHyper}%
	\endgroup
}
\makeatother

\usepackage{xcolor}

\begin{document}
	\maketitle
	\affiliationfootnote
	
	\begin{abstract}
		We introduce an amortized version of the nested quantum walk framework of Jeffery, Kothari and Magniez~(SODA~2013). By expressing nested quantum walks as compositions of feasible solutions to the quantum adversary bound, we amortize the costs of the setup, update, and checking routines. This allows us to exploit sparsity that holds only on average over the sampled vertex sets.
		
		We apply this framework to clique detection in graphs with $n$ vertices and at most $m$ edges, given query access to their adjacency matrices. For triangle detection, our algorithm uses $O(n^{5/6}m^{1/6}+m^{12/17})$ queries for $n\leq m\leq n^{17/10}$, improving previous bounds in this range. For $n^{17/10}\leq m\leq n^2$, we remove the logarithmic factors from the bound of Carette, Lauri\`ere and Magniez~(STACS~2017).
		
		For every fixed $k\geq4$, we improve the quantum query bounds for $k$-clique detection in both sparse and dense graphs. In the sparse case, our algorithm uses $\widetilde O(\min\{n\sqrt m,\,n+m^{11/10}\})$ queries, with sharper bounds for each fixed $k$. For graphs with $\Theta(n)$ edges, this improves upon the bound of Childs and Kothari~(STACS~2011), whose exponent approaches $3/2$ as $k$ increases. In the dense case, for large fixed $k$, we improve the exponent of Lee, Magniez and Santha~(CJTCS~2012) from $2-2/k-\Theta(k^{-3})$ to $2-2/k-4/(3k^2)+O(k^{-3})$.
		
	\end{abstract}
	\clearpage
	\tableofcontents
	
	\clearpage
	\section{Introduction}
	
	A graph $H$ is a subgraph of $G$ if it can be obtained by removing edges and isolated vertices. The subgraph containment problem asks whether a given $n$-vertex graph $G$ contains a fixed graph $H$ as a subgraph. We access $G$ through queries to its adjacency matrix. We denote the problem on a graph with $n$ vertices by $\mathtt{Subgraph}_n^H$, and its corresponding bounded-error quantum query complexity by $\mathsf{Q}(\mathtt{Subgraph}_n^H)$.
	
	Subgraph containment is a natural problem for studying how quantum algorithms can exploit combinatorial structure. A copy of a fixed graph of constant size can be verified with a constant number of queries, but locating one requires searching among many overlapping candidates. The study of quantum algorithms exploiting this property has led to several novel algorithmic techniques, such as learning graphs~\cite{belovs2012certificates,lee2012learning,carette2020extended} and (nested) quantum walks~\cite{magniez2011search,jeffery2013nested}. For general subgraphs, Lee, Magniez and Santha proved the following upper bound on the query complexity using a learning graph.
	
	\begin{theorem}[\cite{lee2012learning}]
		\label{thm:general-subgraph-containment}
		Let $H$ be a graph of constant size with $k \geq 3$ vertices, $m_H$ edges, and minimum degree $d_H \geq 1$. Then, $\mathsf{Q}(\mathtt{Subgraph}_n^H)\in O(n^{2-2/k-t})$, where
		\begin{equation*}
			t=\max\left\{
			\frac{k^2-2(m_H+1)}{k(k+1)(m_H+1)},
			\frac{2k-d_H-3}{k(d_H+1)(m_H-d_H+2)}
			\right\}.
		\end{equation*}
	\end{theorem}
	
	Every subgraph containment problem can also be studied in the \textit{sparse} setting, where we are promised that the input graph contains at most $m$ edges, where the upper bound on the number of edges satisfies $1 \leq m \leq \binom{n}{2}$. We denote the resulting problem by $\mathtt{SparseSubgraph}^H_{n,m}$. Childs and Kothari proved the following general upper bound for any subgraph $H$.
	
	\begin{theorem}[\cite{childs2012quantum}]
		\label{thm:sparse-subgraph-containment}
		Let $H$ be a constant-size graph, and let $H'$ be obtained by deleting the degree-$1$ vertices of $H$ that do not belong to an isolated edge. Let $\mathrm{vc}(H')$ be the minimum number of vertices needed to cover every edge of $H'$. For $n\leq m\leq\binom n2$,
		\begin{equation*}
			\mathsf{Q}(\mathtt{SparseSubgraph}^H_{n,m})
			\in\widetilde O\!\left(
			\sqrt m\,n^{1-\frac{1}{\mathrm{vc}(H')+1}}
			\right).
		\end{equation*}
	\end{theorem}
	
	The sparse setting imposes a global property on the input graph, since the total number of edges is bounded. This global property does not necessarily translate to a local property, since for a particular small subset of the vertices, the input graph might be fully dense and exhibit no sparsity properties at all. Conversely, we \textit{can} conclude that a uniformly random sampled subset of vertices does inherit the sparsity properties from the global property on average. Thus, if an algorithm searches over subsets of vertices in the graph to find the subgraph it's looking for, it must find a way to exploit this sparsity property that only holds on average. In other words, its cost analysis must amortize over the subsets of vertices it considers.
	
	Oftentimes, handling such amortization requires overcoming additional technical hurdles. The most noteworthy example of such a result is Ambainis's \textit{variable-time search}~\cite{ambainis2010quantum}, which can be seen as an amortized version of Grover's algorithm for unstructured search~\cite{grover1996fast}. In short, given $n$ bounded-error algorithms for decision problems, where the $j$th algorithm makes $T_j$ queries to the input, we can decide whether any of these algorithms accepts with $\widetilde O\bigl((\sum_{j=1}^n T_j^2)^{1/2}\bigr)$ queries with high probability.\footnote{The polylogarithmic overhead in variable-time search can be removed if the query complexity bounds $T_j$ are known beforehand. Conversely, the polylogarithmic overhead is necessary in the worst case if they are not known~\cite{ambainis2023improved}.} In the spirit of variable-time search, it is natural to investigate whether the subsequent algorithmic frameworks we mentioned before, like learning graphs and nested quantum walks, admit similar amortization results.
	
	The key theoretical result underlying learning graphs is the quantum adversary bound, which was developed over a long line of work~\cite{ambainis2000quantum,spalek2006all,hoyer2007negative,reichardt2009span,reichardt2011reflections}. It resulted in a tight characterization of quantum query complexity of boolean functions in terms of a semidefinite program (SDP), which we refer to as the quantum adversary bound. That implicitly means that coming up with feasible solutions to the minimization version of the SDP is enough to prove upper bounds on the quantum query complexity. This is beneficial, since these feasible solutions have a complexity measure that depends on the specific input, meaning that composing feasible solutions very naturally supports amortization.
	
	For learning graphs, Belovs built on these amortization properties of the adversary bound and introduced the first version of amortized learning graphs, which he dubbed \textit{adaptive learning graphs}~\cite{belovs2012learning}. Belovs's techniques were subsequently generalized by Carette, Lauri\`ere and Magniez, who introduced \textit{extended learning graphs}~\cite{carette2020extended}. Both of these results rely on explicitly generating a feasible solution to the dual adversary bound, where the norm of the generated solution naturally amortizes over its respective components. Carette, Lauri\`ere and Magniez~\cite{carette2020extended} used their framework to improve the previous quantum query bounds for sparse triangle detection, which is the subgraph containment problem where $H$ is a triangle.
	
	Obtaining similar amortized bounds for quantum walks proved more difficult. The main obstacle is that quantum walks feature compositions at the level of quantum circuits, i.e., several subroutines are supplied to the framework as quantum circuits, which composes them into a bigger one. When we run a quantum circuit in superposition, we must execute it until (almost) all branches of the computation are done, even if some terminate much quicker than others. This setting is thus not easily amenable to amortization, and as such, amortizing quantum walks remained elusive.
	
	However, recently, several new ideas have related quantum walks and the quantum adversary bound more directly with one another. Belovs and Yolcu~\cite{belovs2023one}, and later Belovs, Jeffery and Yolcu~\cite{belovs2024taming} developed a different lens through which to view feasible solutions to the adversary bound, known as \textit{transducers}. With this new perspective, a recent line of works~\cite{jeffery2022quantum,cornelissen2025quantum,apers2026elfs,cornelissen2026improved} ported several techniques for quantum walks to the setting of the adversary bound, obtaining amortized analyses in the process.
	
	In this work, we build on this recent line of research to improve the amortized version of quantum walk search, introduced by Magniez, Nayak, Roland and Santha~\cite{magniez2011search}. We also expand our results to \textit{nested} quantum walk search, amortizing the framework introduced by Jeffery, Kothari and Magniez~\cite{jeffery2013nested}. We elaborate on these results more thoroughly in \Cref{subsec:quantum-walk-search-intro}, including how they precisely relate to the existing literature.
	
	Finally, we demonstrate the use of these amortized frameworks by applying them to subgraph containment problems where $H = K_k$ is a clique. We obtain improved upper bounds for sparse triangle detection (i.e., where $k = 3$), and for $k$-clique detection in both sparse and dense graphs, where $k \geq 4$. We elaborate more on these results and how they relate to the existing literature in \Cref{subsec:sparse-clique-intro}.
	
	\subsection{Amortization of quantum walk search with databases}
	\label{subsec:quantum-walk-search-intro}
	
	We first introduce the \textit{random} walk search problem with databases, i.e., the classical variant of the \textit{quantum} walk search problem that we consider in this work. The existing literature on quantum walk search considers more general settings, and we comment on how our work relates to the existing literature in \Cref{subsec:discussion}. We consider this problem in the query model. To that end, we assume to have query access to an implicit input $x \in \D$, where $\D$ is the problem's domain.
	
	Let $G=(V,E)$ be a nonempty fixed connected undirected graph, and let $r : E \to \R_{>0}$ assign a resistance to each edge. We refer to the tuple $(G,r)$ as an electric network. From a vertex $v$, the walk transitions to a neighbor $w$ with probability $P_{vw}$ proportional to $1/r_{vw}$. The resulting walk is reversible and irreducible, with a unique stationary distribution $\pi$ satisfying $\pi_v > 0$ for all $v \in V$. We denote the spectral gap of the probability-transition matrix $P$ by $\delta$. For a general introduction to random walks, see Levin and Peres~\cite{levin2026markov}.
	
	For each input $x \in \D$ and vertex $v \in V$, let $D_{v,x} \in \mathcal{S}$ denote the information stored at $v$, where $\mathcal S$ is the state space of the database. Let $M_x \subseteq V$ be the set of marked vertices, and let $\varepsilon>0$ be a known lower bound on $\pi(M_x)$ whenever $M_x$ is nonempty. Let $f : \D \to \{0,1\}$ be the function such that $f(x) = 1$ if and only if the set of marked vertices $M_x$ is nonempty. Our goal is to compute $f(x)$ using the following three randomized subroutines.
	\begin{enumerate}
		\setlength\itemsep{-.2em}
		\item \textbf{Setup:} For every $v \in V$, a routine that computes the database entry $D_{v,x}$ with $\mathsf{S}_{v,x}$ queries.
		\item \textbf{Update:} For every edge $vw \in E$, a routine that updates the database from $D_{v,x}$ to $D_{w,x}$ with $\mathsf{U}_{vw,x}$ queries.
		\item \textbf{Check:} For every $v \in V$ and corresponding database entry $D_{v,x} \in \mathcal{S}$, a routine that computes whether $v \in M_x$, with $\mathsf{C}_{v,x}$ queries.
	\end{enumerate}
	
	For convenience, we assume that the three routines always return the correct answer, and that their query costs may depend on their internal randomness. As such, the quantities $\mathsf{S}_{v,x}$, $\mathsf{U}_{vw,x}$ and $\mathsf{C}_{v,x}$ are random variables. Note that one can instead assume that the input routines succeed with bounded error (say probability at least $2/3$), and use standard error reduction techniques to achieve failure probability at most $\varepsilon$ with polylogarithmic multiplicative overhead in terms of $1/\varepsilon$. Thus, up to polylogarithmic overhead, the analysis presented in this work can be used to analyze the bounded-error setting too.
	
	A naive solution for random walk search with databases is given by the following algorithm. First, sample $v$ from $\pi$ and use the setup routine to compute $D_{v,x}$. Next, repeat the following $\lceil 8/\varepsilon\rceil$ times. Take $\lceil 2/\delta\rceil$ steps of the lazy walk $(I+P)/2$, updating the database whenever the vertex changes, and subsequently check whether the current vertex is marked using the checking routine. Accept as soon as a check finds a marked vertex. If none of the checks succeeds, reject.
	
	The walk between checks has spectral gap at least $1-e^{-1}$. Thus, by the standard hitting time bound for a walk started in stationarity, the algorithm finds a marked vertex with probability at least $2/3$ whenever $M_x$ is nonempty. If $M_x$ is empty, the algorithm always rejects. Since the walk starts in stationarity, the expected number of queries when run on input $x \in \D$ is at most
	\begin{equation*}
		O\left(\underset{v \sim \pi}{\E} [\E[\mathsf{S}_{v,x}]] + \frac{1}{\varepsilon}\left(\frac{1}{\delta} \cdot \underset{\substack{v \sim \pi \\ w \sim P(v,\cdot)}}{\E} \left[\E[\mathsf{U}_{vw,x}]\right] + \underset{v \sim \pi}{\E} \left[\E[\mathsf{C}_{v,x}]\right]\right)\right).
	\end{equation*}
	We remark that the number of queries depends on the \textit{expected} query cost of each of the subroutines. As such, we say that this is an \textit{amortized} analysis of the proposed randomized algorithm.
	
	In a landmark result, Magniez, Nayak, Roland and Santha developed a quantum version of this result, which became known as the MNRS framework~\cite{magniez2011search}. In the context of quantum walk search with databases, their result can be phrased as follows.
	
	\begin{theorem}[\cite{magniez2011search} in the context of quantum walk search with databases]
		\label{thm:mnrs}
		Let $(G = (V,E),r)$ be an electric network with random walk $P$, stationary distribution $\pi$ and spectral gap $\delta$. For every $x \in \D$, let $\ket{D_{v,x}}$ be a database state associated to the vertex $v \in V$, and let $M_x\subseteq V$ be the set of marked vertices. Let $\varepsilon>0$ be a known lower bound on $\pi(M_x)$ whenever $M_x$ is nonempty. Suppose we have access to quantum circuits that act as follows:
		\begin{enumerate}
			\setlength\itemsep{-.2em}
			\item \textbf{Setup:} For every $v \in V$, a routine that prepares $\ket{D_{v,x}}$ with at most $\mathsf{S}_v$ queries.
			\item \textbf{Update:} For every $vw \in E$, a routine that maps $\ket{D_{v,x}}$ to $\ket{D_{w,x}}$ with at most $\mathsf{U}_{vw}$ queries.
			\item \textbf{Check:} For every $v \in V$, a routine that uses at most $\mathsf{C}_v$ queries to determine whether $v$ is marked while preserving $\ket{D_{v,x}}$.
		\end{enumerate}
		Then, we can solve the quantum walk search problem with a number of queries that scales as
		\begin{equation*}
			O\left(\max_{v \in V} \mathsf{S}_v + \frac{1}{\sqrt{\varepsilon}} \left(\frac{1}{\sqrt{\delta}} \cdot \max_{vw \in E} \mathsf{U}_{vw} + \max_{v \in V} \mathsf{C}_v\right)\right).
		\end{equation*}
	\end{theorem}
	
	This result can similarly handle errors in the input subroutines using standard techniques, with multiplicative polylogarithmic overhead. Indeed, if each of the input routines works with bounded error, then we can approximate the exact routines up to operator norm $\eta$ with polylogarithmic overhead in terms of $1/\eta$. Subsequently, if every input subroutine makes an error in operator norm at most $\eta$, then the accumulated error in the $\ell_2$ norm is at most $\eta$ times the number of calls to these subroutines.
	
	However, this result does not handle amortization in the same way that the randomized algorithm does. In fact, there are three types of amortization that were immediate in the randomized setting that do not directly carry over to the quantum setting. First, we do not obtain a cost that depends on the input $x$, but merely a worst-case cost over all inputs. Second, the quantities $\mathsf{S}_v$, $\mathsf{U}_{vw}$ and $\mathsf{C}_v$ are not random variables or average query counts, but merely uniform upper bounds. And finally, the cost expression contains a maximum over the vertices rather than an expectation involving the stationary distribution.
	
	It is clear that porting all these flavors of amortization to the quantum setting cannot be achieved using quantum circuits without intermediate measurements, since they inherently don't admit a number of queries that depends on the specific input on which they are run. As such, Jeffery~\cite{jeffery2022quantum} introduced the notion of \emph{variable-time quantum subroutines}, where the number of queries are random variables that depend on the input and the internal randomness. Suppose to have access to the three input routines in \Cref{thm:mnrs} as variable-time quantum subroutines with error probability zero, and with query complexities described by the random variables $\mathsf{S}_{v,x}$, $\mathsf{U}_{vw,x}$ and $\mathsf{C}_{v,x}$. Then, Jeffery showed that one can decide whether $M_x$ is nonempty with high probability in a number of queries that satisfies~\cite[Corollary~4.3]{jeffery2022quantum}
	\begin{equation*}
		\widetilde{O}\left(\underset{v \sim \pi}{\E} \left[\E[\mathsf{S}_{v,x}]\right] + \frac{1}{\sqrt{\varepsilon}} \left(\frac{1}{\sqrt{\delta}} \cdot \max_{x \in f^{-1}(0)} \sqrt{\underset{\substack{v \sim \pi \\ w \sim P(v,\cdot)}}{\E} \left[\E[\mathsf{U}_{vw,x}^2]\right]} + \max_{x \in f^{-1}(0)} \sqrt{\underset{v \sim \pi}{\E} \left[\E[\mathsf{C}_{v,x}^2]\right]}\right)\sqrt{\log\frac{1}{\pi_{\min}}}\right),
	\end{equation*}
	where $\pi_{\min} = \min_{v \in V} \pi_v$. Here the innermost expectation values are over the internal randomness of the variable-time subroutines. If, additionally, the expectation values $\E[\mathsf{U}_{vw,x}]$ and $\E[\mathsf{C}_{v,x}]$ are known beforehand, then the squares can be placed outside the innermost expectation. Since this result is not a composition on the level of quantum circuits, we cannot use standard techniques to analyze what happens when the input routines have non-zero error probability. Nonetheless, Jeffery proves that such an analysis is possible using their work, and it leads to the anticipated multiplicative polylogarithmic overhead~\cite[Theorem~4.1]{jeffery2022quantum}.
	
	An alternative approach was considered by Cornelissen~\cite{cornelissen2025quantum}, by instead phrasing the input subroutines as state conversion problems, a notion first introduced by Lee, Mittal, Reichardt and \v{S}palek~\cite{lee2011quantum}. In a state conversion problem, the task is to map a given source state $\ket{\sigma_x}$ to a target state $\ket{\tau_x}$, given access to an oracle $O_x$, for every $x \in \D$. We can construct a quantum query algorithm that approximately performs this map from a feasible solution to the dual adversary bound for the corresponding state conversion problem. Following the exposition by Belovs and Yolcu~\cite{belovs2023one}, and later by Belovs, Jeffery and Yolcu~\cite{belovs2024taming}, such a feasible solution $S$ to the dual adversary bound for a particular state conversion problem has a positive and negative complexity for every input $x \in \D$, denoted by $w_+(x,S)$ and $w_-(x,S)$, respectively. Once we turn a feasible solution to the dual adversary bound $S$ into a bounded-error quantum query algorithm, the resulting complexity becomes
	\begin{subequations}
		\begin{align}
			O\left(\sqrt{\max_{x \in \D} w_+(x,S) \cdot \max_{x \in \D} w_-(x,S)}\right), && \text{for general state conversion problems}, \\
			O\left(\sqrt{\max_{x \in f^{-1}(1)} w_+(x,S) \cdot \max_{x \in f^{-1}(0)} w_-(x,S)}\right), && \text{for a decision problem } f : \D \to \{0,1\}.\label{eq:adv-to-algo-decision-problem}
		\end{align}
	\end{subequations}
	Here, we phrase the decision problem as a state-conversion problem in the canonical way: we write $\ket{\sigma_x} = \ket{0}$ and $\ket{\tau_x} = \ket{f(x)}$ for all $x \in \D$.
	
	It turns out that these feasible solutions to the dual adversary bound for state conversion problems very naturally allow for amortization. Indeed, Cornelissen~\cite{cornelissen2025quantum} obtained an amortized result for quantum walk search in the special case where the database states $\ket{D_{v,x}}$ are always computational states. In this work, we remove this restriction, and we present the following result:
	
	\begin{theorem}[Amortized quantum walk search with databases, see \Cref{cor:MNRS}]
		\label{thm:amortized-mnrs}
		Let $(G = (V,E),r)$ be an electric network with random walk $P$, stationary distribution $\pi$ and spectral gap $\delta$. For every $x \in \D$, let $\ket{D_{v,x}}$ be the database state associated to the vertex $v \in V$, and let $M_x \subseteq V$ be the set of marked vertices, such that if it is nonempty, we write $\varepsilon_x := \P_{v \sim \pi}[v \in M_x]$. Suppose that:
		\begin{enumerate}
			\setlength\itemsep{-.2em}
			\item \textbf{Setup:} For all $v \in V$, let $\mathsf{S}_v$ be a feasible solution to the dual adversary bound for the state conversion problem that constructs the database state $\ket{D_{v,x}}$.
			\item \textbf{Update:} For all $vw \in E$, let $\mathsf{U}_{vw}$ be a feasible solution to the dual adversary bound for the state conversion problem that maps $\ket{D_{v,x}}$ to $\ket{D_{w,x}}$.
			\item \textbf{Check:} For all $v \in V$, let $\mathsf{C}_v$ be a feasible solution to the dual adversary bound for the state conversion problem that maps $\ket{D_{v,x}}$ to $(-1)^{[v \in M_x]}\ket{D_{v,x}}$.
		\end{enumerate}
		Then, we can obtain a feasible solution $\mathsf{W}$ to the dual adversary bound for the decision problem $f : \D \to \{0,1\}$ that computes whether $M_x$ is nonempty, with complexities
		\begin{align*}
			w_+(x,\mathsf{W}) &\leq 2 \cdot \underset{v \sim \pi}{\E} \left[w_+(x,\mathsf{S}_v)\right] + \frac{2}{\varepsilon_x \delta} \cdot \max_{vw \in E} w_+(x,\mathsf{U}_{vw}) + \frac{1}{\varepsilon_x} \cdot \underset{v \sim \mu_x}{\E} \left[w_+(x,\mathsf{C}_v)\right], & \text{if } M_x \neq \varnothing, \\
			w_-(x,\mathsf{W}) &\leq 2 \cdot \underset{v \sim \pi}{\E} \left[w_-(x,\mathsf{S}_v)\right] + \underset{\substack{v \sim \pi \\ w \sim P(v,\cdot)}}{\E} \left[w_-(x, \mathsf{U}_{vw})\right] + \underset{v \sim \pi}{\E} \left[w_-(x, \mathsf{C}_v)\right], & \text{if } M_x = \varnothing,
		\end{align*}
		where $\mu_x$ is the distribution $\pi$ conditioned on $M_x$.
	\end{theorem}
	
	Our bound uses the improved effective resistance analysis~\cite[Lemma~3.2]{cornelissen2025quantum} to remove the factor $\sqrt{\log(1/\pi_{\min})}$ multiplying the update and checking terms in Jeffery's bound. This factor can be polynomial in the input size when $\pi_{\min}$ is exponentially small. To further compare our result to Jeffery's complexity, one can plug our obtained complexities into \Cref{eq:adv-to-algo-decision-problem}. As we present the construction purely on the level of feasible solutions to the dual adversary bound, we can use the constructed feasible solution as the input routine in another quantum walk search problem, allowing our construction to be \textit{recursed} without introducing additional overhead.
	
	\subsubsection{Amortized nested quantum walks}
	
	Since the checking routine in the MNRS-framework, i.e., \Cref{thm:mnrs}, can compute any decision problem, it is conceivable that this problem itself is a quantum walk search problem with databases. If this is the case, then we call this a \textit{nested} quantum walk problem with databases, and it was first considered by Jeffery, Kimmel and Magniez~\cite{jeffery2013nested}. Concretely, suppose that the outer graph is $G_1 = (V_1,E_1)$, and for every $v \in V_1$, the inner graph is $G_2^v = (V_2^v,E_2^v)$. Suppose we have associated resistance functions $r_1$ and $r_2^v$, spectral gaps $\delta_1$ and $\delta_2^v$, and stationary distributions $\pi_1$ and $\pi_2^v$, respectively. For every input $x \in \D$, we let $M_x^v \subseteq V_2$ be the set of marked vertices, and we assume that $\pi_2^v(M_x^v) \geq \varepsilon_2^v$ if $M_x^v$ is nonempty. Finally, we define $M_x \subseteq V_1$, where $v \in M_x$ if and only if $M_x^v$ is nonempty, and we assume that $\pi_1(M_x) \geq \varepsilon_1$ if $M_x$ is nonempty. Suppose we are given access to setup and update routines for both graphs, making $(\mathsf{S}_1)_v$ and $(\mathsf{S}_2^v)_{v'}$, and $(\mathsf{U}_1)_{vw}$ and $(\mathsf{U}^v_2)_{v'w'}$ queries, respectively, and a checking routine for every vertex in $v \in V_1$ and $v' \in V_2$ making $\mathsf{C}^v_{v'}$ queries that checks if $v' \in M_x^v$.
	
	Naively, we can use \Cref{thm:mnrs} recursively to obtain a quantum query algorithm for this problem with a number of queries that satisfies
	\[\widetilde{O}\left(\max_{v \in V_1} (\mathsf{S}_1)_v + \frac{1}{\sqrt{\varepsilon_1}}\left(\frac{1}{\sqrt{\delta_1}} \max_{vw \in E_1} (\mathsf{U}_1)_{vw} + \max_{v \in V_1} \left[ \max_{v' \in V_2} (\mathsf{S}^v_2)_{v'} + \frac{1}{\sqrt{\varepsilon_2^v}}\left(\frac{1}{\sqrt{\delta_2^v}} \max_{v'w' \in E_2} (\mathsf{U}^v_2)_{v'w'} + \max_{v' \in V_2} \mathsf{C}^v_{v'}\right)\right]\right)\right).\]
	
	If the database states in the outer walk are denoted by $\ket{(D_1)_{v,x}}$, and in the inner walk by $\ket{(D_2^v)_{v',x}}$, then Jeffery, Kimmel and Magniez~\cite{jeffery2013nested} propose a modified database state on the outer level, defined as
	\[\ket{(D_1')_{v,x}} := \ket{(D_1)_{v,x}} \otimes \sum_{v' \in V_2^v} \sqrt{(\pi_2^v)_{v'}} \ket{v'}\ket{(D_2^v)_{v',x}}.\]
	This state can be constructed using one call to the outer and inner setup routines, but requires a modified update routine on the outer level, say with complexity $(\mathsf{U}_1')_{vw}$ for every edge $vw \in E_1$. The resulting query complexity avoids the setup routine in the inner loop, and results in a quantum algorithm that runs with a number of queries that satisfies.
	\[\widetilde{O}\left(\max_{v \in V_1} (\mathsf{S}_1)_v + \max_{v \in V_1} \max_{v' \in V_2} (\mathsf{S}_2^v)_{v'} + \frac{1}{\sqrt{\varepsilon_1}}\left(\frac{1}{\sqrt{\delta_1}} \max_{vw \in E_1} (\mathsf{U}_1')_{vw} + \max_{v \in V} \frac{1}{\sqrt{\varepsilon_2^v}} \left(\frac{1}{\sqrt{\delta_2^v}}\max_{v'w' \in E_2} (\mathsf{U}_2^v)_{v'w'} + \max_{v' \in V_2} \mathsf{C}^v_{v'}\right)\right)\right).\]
	
	Jeffery, Kimmel and Magniez showcase several situations in which this rearrangement of the terms is beneficial, one of which is the triangle detection problem we mentioned before. In this work, we follow their approach and introduce an amortized version of their construction. We phrase our construction with an arbitrary number of recursions $t$, in \Cref{thm:AmortizedNestedQWalk}. Taking $t = 1$ recovers \Cref{thm:amortized-mnrs}. We design a quantum algorithm for the $k$-clique detection problem using three levels of nested quantum walks, and we use the amortized analysis of this construction to improve the number of queries in the sparse setting.
	
	\subsection{Application to sparse clique finding}
	\label{subsec:sparse-clique-intro}
	
	A natural family of subgraph containment problems that prior literature focused on is the family of clique detection problems. Here, for a given $k \geq 3$, we consider the subgraph $H = K_k$, i.e., a clique on $k$ vertices. We denote this problem by $\mathtt{Clique}_n^k := \mathtt{Subgraph}_n^{K_k}$, and its corresponding sparse version by $\mathtt{SparseClique}_{n,m}^k := \mathtt{SparseSubgraph}_{n,m}^{K_k}$ for all $1 \leq m \leq \binom{n}{2}$. We first consider the case where $k = 3$, in \Cref{subsec:sparse-triangle}, and then the case where $k \geq 4$, in \Cref{subsec:intro-sparse-cliques}.
	
	\subsubsection{Sparse triangle detection}
	\label{subsec:sparse-triangle}
	
	When $k = 3$, clique detection is the triangle detection problem\footnote{In the literature, this is more commonly referred to as the triangle \textit{finding} problem. Indeed, for any unrestricted subgraph containment problem, the quantum query complexities of the finding and detection problems are equal up to constants, as shown explicitly in~\cite{cornelissen2026cycle}.}, which we dub $\mathtt{Triangle}_n := \mathtt{Clique}_n^3$, and \Cref{thm:general-subgraph-containment} gives $\mathsf{Q}(\mathtt{Triangle}_n) \in O(n^{35/27})$. Following a long line of work~\cite{magniez2007quantum,belovs2012span,LMS17,jeffery2013nested}, Le Gall reduced the query complexity to $\widetilde{O}(n^{5/4})$~\cite{le2014improved}, and the logarithmic factors were subsequently removed by Carette, Lauri\`ere and Magniez~\cite{carette2020extended}. Kintali~\cite{kintali2026quantum} recently obtained a slight improvement, leading to the current state-of-the-art upper bound on its query complexity.
	
	\begin{theorem}[\cite{kintali2026quantum}]
		\label{thm:dense-triangle-detection-intro}
		$\mathsf{Q}(\mathtt{Triangle}_n) \in O(n^{5/4}\exp(-c\log^*(n)))$, for a universal constant $c > 0$.
	\end{theorem}
	
	In the sparse setting, the first nontrivial result was by Buhrman et al.~\cite{buhrman2001quantum}, who gave a quantum query algorithm that makes $O(n + \sqrt{nm})$ queries, which is better than Le Gall's algorithm as long as $m \in o(n^{3/2})$. Subsequently, Le Gall and Nakajima~\cite{le2017quantum} developed a sparse triangle finding algorithm based on a preprocessing routine that groups vertices by degree. Then, Carette, Lauri\`ere and Magniez~\cite{carette2020extended} developed another sparse triangle finding algorithm based on the extended learning graph framework. \Cref{thm:prior-bounds-sparse-triangle} summarizes the bounds from these three papers.
	
	\begin{theorem}[Prior upper bounds for sparse triangle detection]
		\label{thm:prior-bounds-sparse-triangle}
		\begin{equation*}
			\mathsf{Q}(\mathtt{SparseTriangle}_{n,m}) \in \begin{cases}
				O(n), & \text{if } 3 \leq m \leq n, \text{in~\cite{buhrman2001quantum}}, \\
				O(\sqrt{nm}), & \text{if } n \leq m \leq n^{7/6}, \text{in~\cite{buhrman2001quantum}}, \\
				\widetilde{O}(nm^{1/14}), & \text{if } n^{7/6} \leq m \leq n^{7/5}, \text{in~\cite{le2017quantum}}, \\
				\widetilde{O}(n^{1/6}m^{2/3}), & \text{if } n^{7/5} \leq m \leq n^{3/2}, \text{in~\cite{le2017quantum}}, \\
				\widetilde{O}(n^{11/12}m^{1/6}), & \text{if } n^{3/2} \leq m \leq \binom{n}{2}, \text{in~\cite{carette2020extended}}.
			\end{cases}
		\end{equation*}
	\end{theorem}
	
	We note here that these algorithms can also be used if we don't know the number of edges beforehand, as we can always estimate this number up to a multiplicative constant, using just $O(n)$ queries. We can then choose the value of $m$ to be a constant times our estimate and run the corresponding sparse algorithm on our input.
	
	Carette, Lauri\`ere and Magniez~\cite{carette2020extended} also considered triangle detection under the additional promise that every vertex has degree between $d/2$ and $d$ for some $d$. Summing the degrees gives $nd/4\leq |E|\leq nd/2$, so $d \in \Theta(|E|/n) \subseteq O(m/n)$. We denote this problem by $\UniformDegreeTriangle_{n,m}$. They proved the following bound.
	
	\begin{theorem}[Triangle detection under uniform-degree constraint~\cite{carette2020extended}]
		\begin{equation*}
			\mathsf{Q}(\mathtt{UniformDegreeTriangle}_{n,m}) \in \begin{cases}
				\widetilde{O}(n^{5/6}m^{1/6}), & \text{if } n \leq m \leq n^{8/5}, \\
				\widetilde{O}(m/\sqrt{n}), & \text{if } n^{8/5} \leq m \leq n^{17/10}, \\
				\widetilde{O}(n^{11/12}m^{1/6}), & \text{if } n^{17/10} \leq m \leq \binom{n}{2}.
			\end{cases}
		\end{equation*}
	\end{theorem}
	
	From the lower bound perspective, a trivial unconditional lower bound for the triangle problem is $\Omega(n)$, at every level of sparsity as long as $m \geq 3$. This is also the best we can obtain with the adversary bound with nonnegative weights, due to the certificate barrier~\cite{zhang2005power,spalek2006all}. It has been a longstanding open problem to find a superlinear lower bound for this problem, which was recently achieved by Cornelissen, Gilani and Zhou~\cite{cornelissen2026quantum}. They proved a lower bound of $\Omega(n^{13/12})$ for $m = n^{3/2}$, and a linear progression $\Omega(n^{5/6}m^{1/6})$ for $n \leq m \leq n^{3/2}$. We summarize the resulting lower bounds below.
	
	\begin{theorem}[Previous lower bounds for sparse triangle detection]
		\begin{equation*}
			\mathsf{Q}(\mathtt{SparseTriangle}_{n,m}) \in \begin{cases}
				\Omega(n), & \text{if } 3 \leq m \leq n, \text{~[Unstructured search]}, \\
				\Omega(n^{5/6}m^{1/6}), & \text{if } n \leq m \leq n^{3/2}, \text{in~\cite{cornelissen2026quantum}}, \\
				\Omega(n^{13/12}), & \text{if } n^{3/2} \leq m \leq \binom{n}{2}, \text{in~\cite{cornelissen2026quantum}}.
			\end{cases}
		\end{equation*}
	\end{theorem}
	
	In this work, we apply our newly developed amortized quantum walk search framework to obtain an improved sparse triangle finding algorithm. The core idea is to divide the problem up into three subproblems, which we solve separately.
	
	\begin{enumerate}
		\setlength\itemsep{-.2em}
		\item \textbf{Case I. A vertex of low degree.} We search for a triangle containing a vertex $v$ of degree at most $d$, where $d$ is a parameter to be chosen later. We use the walk designed for graphs with uniform degrees in~\cite{carette2020extended}. To decide whether to run the walk for $v$, we choose a uniformly random set $Y$ of $\lfloor n/(2d)\rfloor$ vertices and test whether $v$ has no neighbor in $Y$. For any fixed $v$ of degree at most $d$, this event has probability at least $1/2$.
		\item \textbf{Case II. High degree and high codegree.} Fix a parameter $x$ to be chosen later. If the endpoints of an edge $ww'$ have more than $n/x$ common neighbors, then more than a $1/x$ fraction of all vertices complete $ww'$ to a triangle. We search over all vertices $v$ for one whose neighborhood contains an edge.
		\item \textbf{Case III. High degree and low codegree.} We seek a triangle $vww'$ whose vertices all have degree at least $d$ and whose edge $ww'$ has codegree at most $n/x$. We use independent samples $Y$ and $Y'$ for the degree tests on $v$ and on $w,w'$, respectively. Following Le Gall~\cite{le2014improved}, we use a third sample $X$ for the codegree test. We then search for a triangle using a variant of the sparse quantum walk of~\cite{carette2020extended}.
	\end{enumerate}
	
\begin{figure}[!ht]
		\centering
		\def\sx{.9}
		\def\sy{.95}
		\def\ex{2.1}
		\def\ey{1.3}
		\begin{tikzpicture}[scale = 10.9, yscale = 2, dot/.style = {circle, fill, minimum size=.5em, inner sep=0}]
			\begin{scope}
				\clip ({\sx-.21},{\sy-.04}) rectangle ({\ex+.1},{\ey+.03});
				
				\draw[->] (\sx,\sy) to (\sx,\ey) node[above] {~\hspace{3em}$\mathsf{Q}(\mathtt{SparseTriangle}_{n,m})$};
				\draw[->] (\sx,\sy) to (\ex,\sy) node[right] {$m$};
				
				\fill[gray!40] (2,{5/4}) to ({17/10},{6/5}) to ({17/11},{12/11}) to ({3/2},{13/12}) to (2,{13/12}) to cycle;
				\node[align = center] at (1.875,1.15) {Optimality \\ gap};
				
				\draw[dashed] (\sx,{1-.001}) to (2,{1-.001}) node[below left] {Trivial lower bound};
				
				\draw[orange, dashed] (1,{1-.001}) to ({3/2+.001},{13/12}) to (2,{13/12}) node[below left] {\cite{cornelissen2026quantum}};
				
				\draw (\sx,1) to (1,1) to node[above, rotate = 45] {\cite{buhrman2001quantum}} (2,{3/2});
				\draw[dotted] (1,\sy) node[below] {$n$} to (1,1) to (\sx,1) node[left] {$n$};
				
				\draw[blue] ({7/6},{13/12}) to
				({7/5},{11/10}) to ({3/2},{7/6}) to ({13/8},{6/5}) to node[above, rotate = {atan(2*(5/4-6/5)/(2-13/8))}] {\cite{le2017quantum}} (2,{5/4});
				\draw[dotted] ({7/6},\sy) node[below] {$n^{7/6}$} to ({7/6},{13/12}) to (\sx,{13/12}) node[left] {$n^{13/12}$};
				\draw[dotted] ({7/5},\sy) node[below] {$n^{7/5}$} to ({7/5},{11/10});
				\draw[dotted] ({3/2},\sy) node[below] {$n^{3/2}$} to ({3/2},{7/6}) to (\sx,{7/6}) node[left] {$n^{7/6}$};
				\draw[dotted] ({13/8},{\sy-.02}) node[below] {$n^{13/8}$} to ({13/8},{6/5});
				\draw[dotted] (2,\sy) node[below] {$n^2$} to (2,{5/4}) to (\sx,{5/4}) node[left] {$n^{5/4}$};
				
				\draw[red] ({5/4},{9/8}) to node[above, pos = .35, rotate = {atan(2*(6/5-9/8)/(17/10-5/4))}] {\cite{carette2020extended}} ({17/10},{6/5}) to (2,{5/4});
				\draw[dotted] ({5/4},\sy) node[below] {$n^{5/4}$} to ({5/4},{9/8}) to (\sx,{9/8}) node[left] {$n^{9/8}$};
				\draw[dotted] ({8/5},\sy) node[below] {$n^{8/5}$} to ({8/5},{11/10}) to (\sx,{11/10}) node[left] {$n^{11/10}$};
				\draw[dashed, red] (1,{1-.001}) to ({8/5},{11/10-.001}) to node[below, rotate = {atan(2*(6/5-11/10)/(17/10-8/5))}, align = center] {\cite{carette2020extended} \\ unif.\ degree} ({17/10},{6/5});
				
				\draw[teal] (1,1) to node[above, rotate = {atan(2*(12/11-1)/(17/11-1))}] {\bf This work} ({17/11},{12/11}) to ({17/10},{6/5});
				\draw[dotted] ({3/2},{13/12}) to ({7/6},{13/12});
				\draw[dotted] ({17/10},\sy) node[below] {$n^{17/10}$} to ({17/10},{6/5}) to (\sx,{6/5}) node[left] {$n^{6/5}$};
				\draw[dotted] ({17/11},{12/11}) to ({17/11},{\sy-.02}) node[below] {$n^{17/11}$};
				\draw[dotted] ({17/11},{12/11}) to ({\sx-.091},{12/11}) node[left] {$n^{12/11}$};
				
				\node[dot] at (1,1) {};
				\node[dot] at (2,1) {};
				\node[orange,dot] at ({3/2},{13/12}) {};
				\node[orange,dot] at (2,{13/12}) {};
				\node[dot,blue] at ({7/6},{13/12}) {};
				\node[dot,blue] at ({7/5},{11/10}) {};
				\node[dot,blue] at ({3/2},{7/6}) {};
				\node[dot,blue] at ({13/8},{6/5}) {};
				\node[dot,blue] at (2,{5/4}) {};
				\node[dot,red] at ({5/4},{9/8}) {};
				\node[dot,red] at ({8/5},{11/10}) {};
				\node[dot,teal] at ({17/11},{12/11}) {};
				\node[dot,teal] at ({17/10},{6/5}) {};
			\end{scope}
		\end{tikzpicture}
		\caption{Overview of our improved query complexity bounds for the sparse triangle finding problem, and their relation to prior and concurrent work. The red, dashed line is an upper bound under the promise that the degrees are uniform. Our upper bound in the regime where $n^{17/11} \leq m \leq n^{17/10}$ cannot be improved without improving the bound for graphs with uniform degrees at $m = n^{17/10}$.}
		\label{fig:results}
	\end{figure}
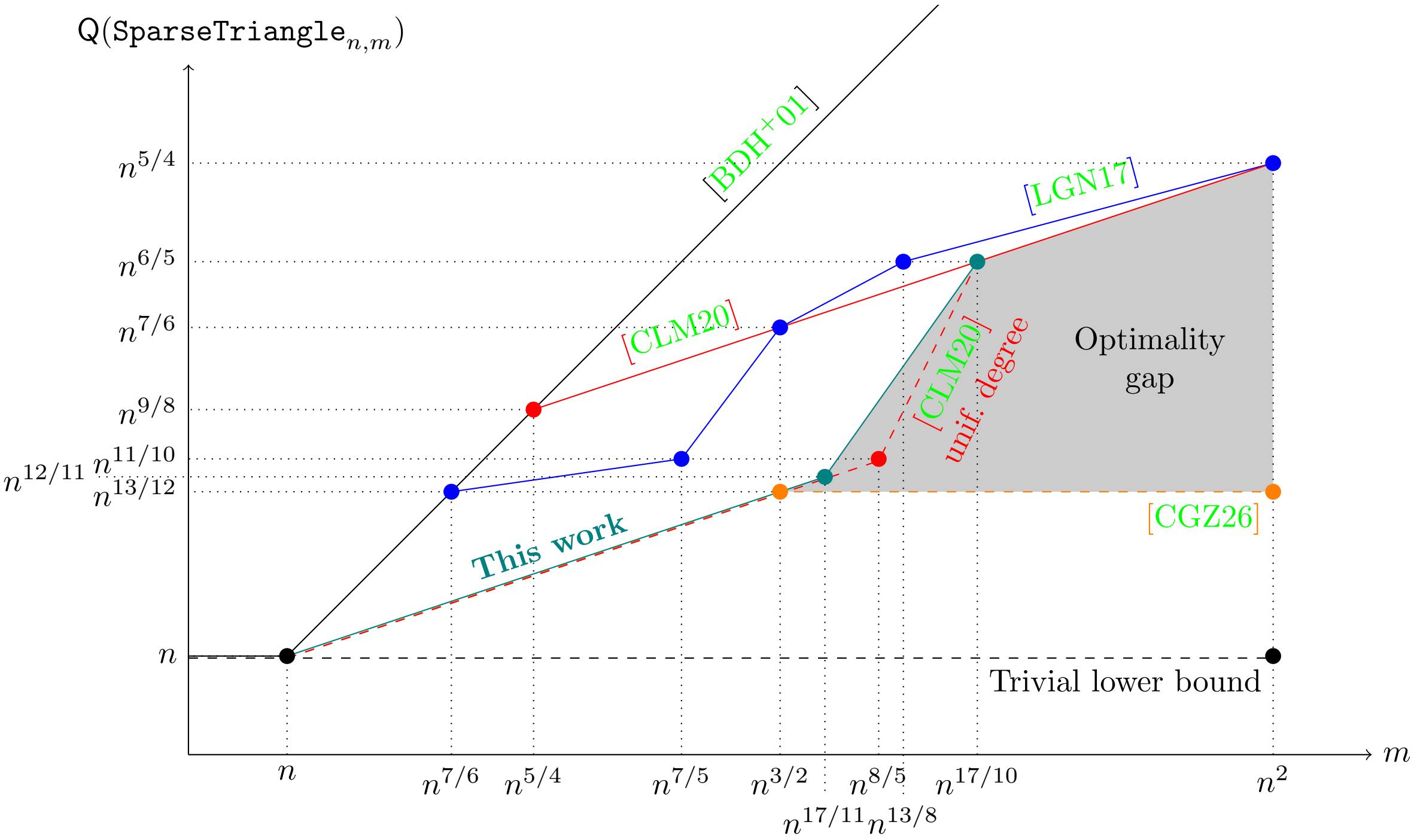

	Le Gall and Nakajima~\cite{le2017quantum} separate vertices by degree during preprocessing. This step would be too costly for our bounds, so we perform the degree tests on the fly. Combining the three cases gives the following upper bounds for sparse triangle detection. \Cref{fig:results} compares them with previous bounds.
	
	\begin{theorem}[Restatement of \Cref{cor:sparse-triangle-results}]
		Let $n \in \N$ and $3 \leq m \leq \binom{n}{2}$. We have
		\begin{equation*}
			\mathsf{Q}(\mathtt{SparseTriangle}_{n,m}) \in \begin{cases}
				O(n), & \text{if } 3 \leq m \leq n, \\
				O(n^{5/6}m^{1/6}), & \text{if } n \leq m \leq n^{17/11}, \\
				O(m^{12/17}), & \text{if } n^{17/11} \leq m \leq n^{17/10}, \\
				O(n^{11/12}m^{1/6}), & \text{if } n^{17/10} \leq m \leq \binom{n}{2}.
			\end{cases}
		\end{equation*}
	\end{theorem}
	
	Our algorithm improves the previous query bounds for sparse triangle detection when $n \leq m \leq n^{17/10}$. For $n \leq m \leq n^{3/2}$, our upper bound matches the lower bound of Cornelissen, Gilani and Zhou and is therefore optimal. For $n \leq m \leq n^{17/11}$, we also match the bound for graphs with uniform degrees without imposing this promise.
	
	Finally, we give a conditional lower bound for the range $n^{17/11}\leq m\leq n^{17/10}$.
	
	\begin{theorem}[See also \Cref{thm:conditionalLowerBounds}]
		\label{thm:intro-conditional-triangle}
		Suppose that $\mathsf{Q}(\mathtt{UniformDegreeTriangle}_{n,n^{17/10}}) \in \Omega(n^{6/5})$. Then $\mathsf{Q}(\mathtt{SparseTriangle}_{n,m}) \in \Omega(m^{12/17})$ for $n^{17/11} \leq m \leq n^{17/10}$.
	\end{theorem}
	
	Thus, improving the $O(m^{12/17})$ bound for $n^{17/11}\leq m\leq n^{17/10}$ would also improve the bound at $m=n^{17/10}$ for graphs with uniform degrees.
	
	\subsubsection{Sparse $k$-clique finding}
	\label{subsec:intro-sparse-cliques}
	
	For $H = K_k$, the upper bound of Lee, Magniez and Santha~\cite{lee2012learning} takes the following form.
	
	\begin{corollary}[Specialization of \Cref{thm:general-subgraph-containment} to cliques]
		Let $k \geq 3$. Then, $\mathsf{Q}(\mathtt{Clique}_n^k) \in O(n^{2-2/k-t})$, where $t = \frac{2(k-2)}{k^2(k^2 - 3k + 6)} \in O\left(\frac1k\right)$.
	\end{corollary}
	
	Recently, Gilani and Zhou~\cite{gilani2026superlinear} proved the first unconditional superlinear quantum query lower bounds for subgraph containment. In particular, their bounds are superlinear for every fixed clique $K_k$ with $k\geq4$, and the lower bound exponents approach $2$ as $k$ grows. These results show that even certificates of constant size can be difficult to find, while leaving a substantial gap between known upper and lower bounds. This motivates the search for better algorithms and a more precise understanding of how the query complexity depends on both the target subgraph and the sparsity of the input.
	
	We obtain improved bounds both in the dense setting, considered in \Cref{sec:dense-clique}, and in the sparse setting, considered in \Cref{sec:sparse-clique}.
	
	Without a sparsity promise, the learning graph algorithm of Lee, Magniez and Santha~\cite{lee2012learning} gives a quantum query algorithm that makes $O(n^{\gamma_k})$ queries, where $\gamma_k=2-\frac2k-\frac{2(k-2)}{k^2(k^2-3k+6)}$. Their subsequent work~\cite{LMS17} allows the sizes of the vertex sets and the degrees of the sampled bipartite graphs to be chosen separately. In the sparse setting, the general subgraph algorithm of Childs and Kothari~\cite{childs2012quantum} gives $\widetilde O(n^{1-1/k}\sqrt m)$ queries for $m\geq n$, since the vertex cover number of $K_k$ is $k-1$; see \Cref{thm:sparse-subgraph-containment}.
	
	Our result improves these bounds for every fixed $k$, and in part of the sparse range the saving in the exponent remains positive as $k$ increases. The construction and analysis are presented in \Cref{sec:dense-clique,sec:sparse-clique}. In particular, for every fixed $k\geq4$ we obtain the simpler bound $\widetilde O\!\left(\min\{n\sqrt m,\,n+m^{11/10}\}\right)$. The bounds below give the additional savings for finite $k$.
	
\begin{figure}[!ht]
		\centering
		\begin{tikzpicture}[scale=4, xscale=1.5]
			\begin{scope}[shift={(0,0)}]
				\draw[->] (.9,.9) to (2.1,.9) node[right] {$m$};
				\draw[->] (.9,.9) to (.9,2.1) node[above right] {$~\hspace{-1em}\mathsf{Q}(\mathtt{SparseClique}_{n,m}^4)$};
				\draw[dotted] (1,2) to (1,.9) node[below] {$n$};
				\draw[dotted] (2,2) to (2,.9) node[below] {$n^2$};
				\draw[dotted] (2,2) to (.9,2) node[left] {$n^2$};
				\node[left] at (.9,1) {$n$};
				
				\fill[gray!20] (1,1) to ({3/2},{13/12}) to (2,{13/12}) to (2,{10/7}) to ({25/14},{4/5*25/14})  to ({15/11},{3/4+1/4*15/11}) to cycle;
				\node[align = center] at (1.85,1.25) {Optimality \\ gap};
				
				\draw[red] (.9,{59/40}) to (2,{59/40});  
				\draw[blue] (.9,{5/4}) to (1,{5/4}) to (2,{3/4+1/2*2}); 
				
				\draw[dashed] (1,1) to (2,1); 
				\draw[blue,dashed] (1,1) to ({3/2},{13/12}) to (2,{13/12}); 
				\draw[red,dashed] (1,1) to (1.5,1) to ({8/5},{31/30}) to (2,{19/18}); 
				
				\draw[thick,teal] (.9,1) to (1,1) to ({15/11},{3/4+1/4*15/11}) to ({25/14},{4/5*25/14}) to (2,{10/7});
			\end{scope}
			
			\begin{scope}[shift={(1.3,0)}]
				\draw[->] (.9,.9) to (2.1,.9) node[right] {$m$};
				\draw[->] (.9,.9) to (.9,2.1) node[above right] {$~\hspace{-1em}\mathsf{Q}(\mathtt{SparseClique}_{n,m}^5)$};
				\draw[dotted] (1,2) to (1,.9) node[below] {$n$};
				\draw[dotted] (2,2) to (2,.9) node[below] {$n^2$};
				\draw[dotted] (2,2) to (.9,2) node[left] {$n^2$};
				\node[left] at (.9,1) {$n$};
				
				\fill[gray!20] (1,1) to ({3/2},{13/12}) to (2,{13/12}) to (2,{110/71}) to (1.79273,1.54930) to (1.24068,1.07220) to cycle;
				\node[align = center] at (1.8,1.3) {Optimality \\ gap};
				
				\draw[red] (.9,{317/200}) to (2,{317/200});  
				\draw[blue] (.9,{13/10}) to (1,{13/10}) to (2,{4/5+1/2*2}); 
				\draw[dashed] (1,1) to (2,1); 
				\draw[blue,dashed] (1,1) to ({3/2},{13/12}) to (2,{13/12}); 
				\draw[red,dashed] (1,1) to (1.5,1) to ({11/7},{1/4+1/2*11/7}) to ({21/13},{15/16 + 1/16*21/13}) to ({5/3},{1/2+1/3*5/3}) to (2,{13/12});   
				
				\draw[thick,teal] (.9,1) to (1,1) to (1.24068,1.07220) to (1.79273,1.54930) to (2,{110/71});
			\end{scope}
			
			\begin{scope}[shift={(0,-1.5)}]
				\draw[->] (.9,.9) to (2.1,.9) node[right] {$m$};
				\draw[->] (.9,.9) to (.9,2.1) node[above right] {$~\hspace{-1em}\mathsf{Q}(\mathtt{SparseClique}_{n,m}^6)$};
				\draw[dotted] (1,2) to (1,.9) node[below] {$n$};
				\draw[dotted] (2,2) to (2,.9) node[below] {$n^2$};
				\draw[dotted] (2,2) to (.9,2) node[left] {$n^2$};
				\node[left] at (.9,1) {$n$};
				
				\fill[gray!20] (1,1) to ({122/105},{2/3+1/3*122/105}) to ({13725/7636},{75/46}) to (2,{75/46}) to (2,{11/10}) to ({5/3},{13/12}) to ({3/2},{13/12}) to cycle;
				\node[align = center] at (1.8,1.3) {Optimality \\ gap};
				
				\draw[red] (.9,{179/108}) to (2,{179/108});  
				\draw[blue] (.9,{4/3}) to (1,{4/3}) to (2,{5/6+1/2*2}); 
				\draw[dashed] (1,1) to (2,1); 
				\draw[blue,dashed] (1,1) to ({3/2},{13/12}) to (2,{13/12}); 
				\draw[red,dashed] (1,1) to (1.5,1) to ({14/9},{1/10+3/5*14/9}) to ({69/44},{47/50 + 3/50*69/44}) to ({13/8},{1/4+1/2*13/8}) to (2,{11/10}); 
				
				\draw[thick,teal] (.9,1) to (1,1) to ({122/105},{2/3+1/3*122/105}) to ({13725/7636},{75/46}) to (2,{75/46});
			\end{scope}
			
			\begin{scope}[shift={(1.3,-1.5)}]
				\draw[->] (.9,.9) -- (2.1,.9) node[right] {$m$};
				\draw[->] (.9,.9) -- (.9,2.1) node[above right] {$~\hspace{-1em}\mathsf{Q}(\mathtt{SparseClique}_{n,m}^{20})$};
				\draw[dotted] (1,2) to (1,.9) node[below] {$n$};
				\draw[dotted] (2,2) to (2,.9) node[below] {$n^2$};
				\draw[dotted] (2,2) to (.9,2) node[left] {$n^2$};
				\node[left] at (.9,1) {$n$};
				
				\def\ubStart{(\fpeval{20786/21745},1)}
				\def\ubBend{(\fpeval{675545/410321},\fpeval{1413425/820642})}
				\def\lmsHeight{\fpeval{65731/34600}}
				
				\def\gzTail{%
					-- ({50/31},{883/806}) -- ({3243/2008},{4401/4016})
					-- ({49/30},{10/9})    -- ({1319/806},{448/403})
					-- ({48/29},{719/638}) -- ({2103/1267},{1429/1267})
					-- ({47/28},{8/7})     -- ({327/194},{111/97})
					-- ({46/27},{563/486}) -- ({1231/718},{1667/1436})
					-- ({45/26},{61/52})   -- ({222/127},{299/254})
					-- ({44/25},{83/70})   -- ({603/337},{402/337})
					-- ({43/24},{43/36})   -- (2,{71/57})}
				
				\fill[gray!20] \ubStart -- (1,1) -- ({3/2},{13/12})
				-- ({211/132},{13/12}) \gzTail
				-- (2,{1083/571}) -- \ubBend -- cycle;
				\node[align=center] at (1.7,1.4) {Optimality \\ gap};
				
				\draw[red] (.9,\lmsHeight) -- (2,\lmsHeight); 
				\draw[blue] (.9,{29/20}) -- (1,{29/20}) -- (2,{39/20}); 
				\draw[dashed] (.9,1) -- (2,1); 
				\draw[blue,dashed] (1,1) -- ({3/2},{13/12}) -- (2,{13/12}); 
				
				\draw[red,dashed] (1,1) -- (1.5,1)
				-- ({56/37},{1423/1406}) -- ({8511/5623},{5691/5623})
				-- ({55/36},{83/81})     -- ({7423/4858},{2489/2429})
				-- ({54/35},{247/238})   -- ({6423/4162},{8639/8324})
				-- ({53/34},{143/136})   -- ({1377/883},{1857/1766})
				-- ({52/33},{211/198})   -- ({935/593},{632/593})
				-- ({51/32},{121/112})   -- ({3921/2458},{1328/1229})
				\gzTail; 
				
				\draw[thick,teal] (.9,1) -- \ubStart -- \ubBend -- (2,{1083/571});
			\end{scope}
			
			\begin{scope}[shift={(0,-3)}]
				\draw[->] (.9,.9) -- (2.1,.9) node[right] {$m$};
				\draw[->] (.9,.9) -- (.9,2.1) node[above right] {$~\hspace{-1em}\mathsf{Q}(\mathtt{SparseClique}_{n,m}^{\infty})$};
				\draw[dotted] (1,2) to (1,.9) node[below] {$n$};
				\draw[dotted] (2,2) to (2,.9) node[below] {$n^2$};
				\draw[dotted] (2,2) to (.9,2) node[left] {$n^2$};
				\node[left] at (.9,1) {$n$};
				
				\def\ubStart{(\fpeval{20786/21745},1)}
				\def\ubBend{(\fpeval{675545/410321},\fpeval{1413425/820642})}
				\def\lmsHeight{\fpeval{65731/34600}}
				
				\def\gzTail{%
					-- ({50/31},{883/806}) -- ({3243/2008},{4401/4016})
					-- ({49/30},{10/9})    -- ({1319/806},{448/403})
					-- ({48/29},{719/638}) -- ({2103/1267},{1429/1267})
					-- ({47/28},{8/7})     -- ({327/194},{111/97})
					-- ({46/27},{563/486}) -- ({1231/718},{1667/1436})
					-- ({45/26},{61/52})   -- ({222/127},{299/254})
					-- ({44/25},{83/70})   -- ({603/337},{402/337})
					-- ({43/24},{43/36})   -- (2,{71/57})}
				
				\fill[gray!20] ({10/11},1) -- ({5/3},{5/3*11/10}) -- (2,2) -- (1,1) -- cycle;
				\node[align=center] at (1.7,1.4) {Optimality \\ gap};
				\draw[->] (1.7,1.5) to (1.62,1.68);
				
				\draw[red] (.9,2) -- (2,2); 
				\draw[blue] (.9,{3/2}) -- (1,{3/2}) -- (2,2); 
				\draw[dashed] (.9,1) -- (2,1); 
				\draw[blue,dashed] (1,1) -- ({3/2},{13/12}) -- (2,{13/12}); 
				\draw[red,dashed] (1,1) -- (2,2);
				
				\draw[thick,teal] (.9,1) -- ({10/11},1) -- ({5/3},{5/3*11/10}) -- (2,2);
			\end{scope}
			
			\begin{scope}[shift={(1.3,-3)}]
				\draw[red] (1,1.85) to (1.2,1.85) node[right] {\cite{lee2012learning}};
				\draw[blue] (1,1.7) to (1.2,1.7) node[right] {\cite{childs2012quantum}};
				\draw[red,dashed] (1,1.55) to (1.2,1.55) node[right] {\cite{gilani2026superlinear}};
				\draw[blue,dashed] (1,1.4) to (1.2,1.4) node[right] {\cite{cornelissen2026quantum}};
				\draw[dashed] (1,1.25) to (1.2,1.25) node[right] {Trivial lower bound};
				\draw[teal] (1,1.1) to (1.2,1.1) node[right] {This work};
			\end{scope}
		\end{tikzpicture}
		\caption{The state-of-the-art bounds on the quantum query complexity of the clique detection problem, for $k = 4,5,6$ and $k = 20$. The green line is new in this work and follows from~\Cref{thm:intro-sparse-clique}. Our upper bound beats the best prior upper bounds in all regimes. The blue dashed line is the triangle detection lower bound, which beats the clique detection lower bound for $k = 4,5$. For $k \geq 6$, the clique detection bound by Gilani and Zhou is still optimal in the dense regime~\cite{gilani2026superlinear}. We also include the limiting behavior when $k \to \infty$.}
		\label{fig:clique-results}
	\end{figure}
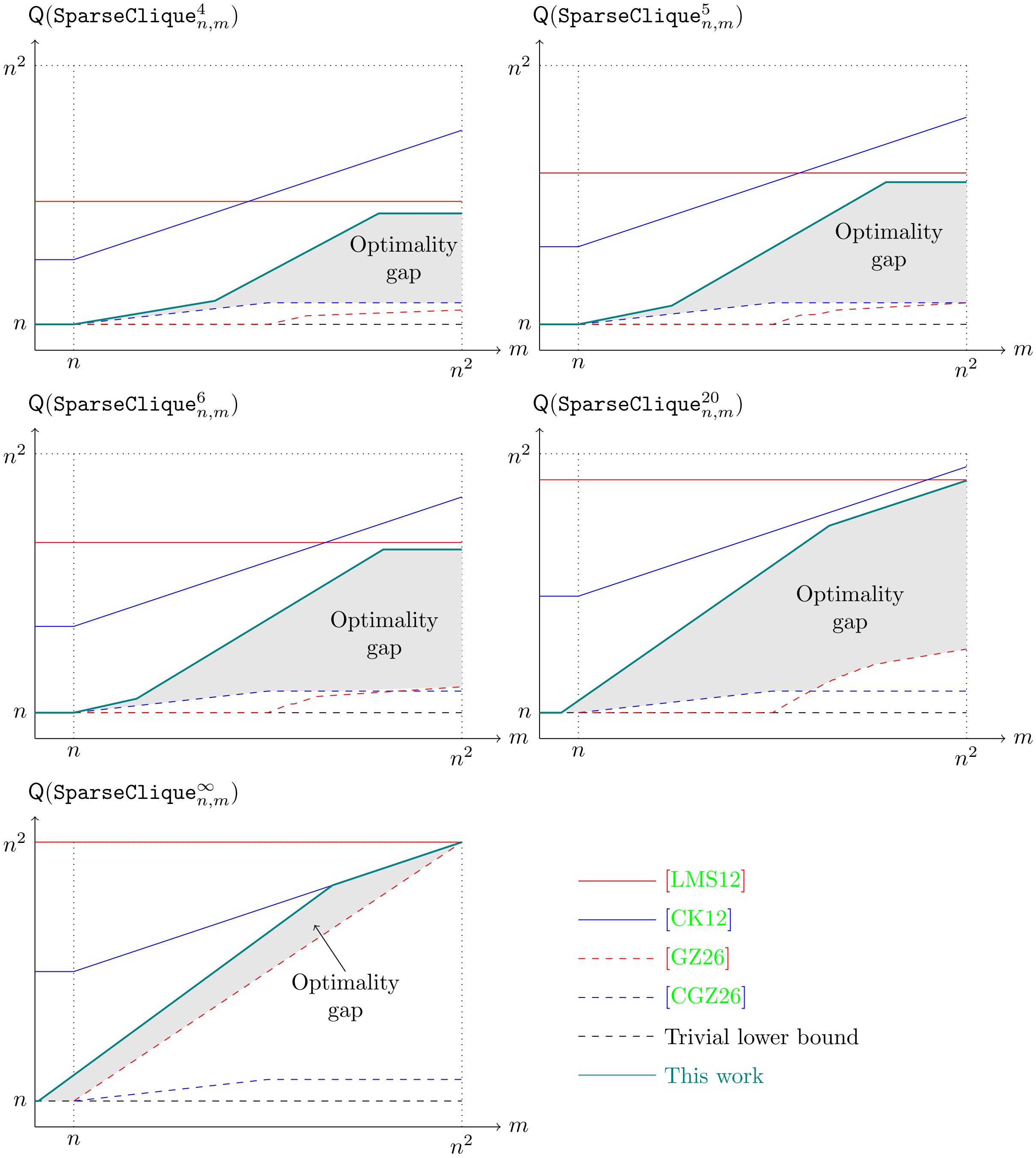

	To describe this improvement, let $m=\Theta(n^\mu)$, with $1\leq\mu\leq2$. We compare the exponents as $k$ increases, keeping $k$ fixed independently of $n$ in each query bound. The exponents in the Childs--Kothari and Lee--Magniez--Santha bounds tend to $1+\mu/2$ and $2$, respectively. In contrast, the exponent in our bound tends to
	\begin{equation}
		\label{eq:intro-clique-large-k}
		\begin{cases}
			11\mu/10,&1\leq\mu\leq5/3,\\[3pt]
			1+\mu/2,&5/3\leq\mu\leq2.
		\end{cases}
	\end{equation}
	Thus, for $m=\Theta(n)$ the limiting exponent decreases from $3/2$ to $11/10$, and for $m=\Theta(n^{3/2})$ it decreases from $7/4$ to $33/20$. More generally, the saving over the better of the two preceding bounds tends to $1-3\mu/5$ for $1\leq\mu<5/3$. Above this range the limiting exponents agree, but our bound still improves the exponent for each fixed $k$. \Cref{fig:clique-results} compares our result with the two preceding bounds.
	
	The two choices of walk parameters in \Cref{sec:dense-clique,sec:sparse-clique} give rise to the denominators $\Delta_k=3k^2-3k+2$ and $\Delta'_k=k^2(k-2)-4$. Let $\alpha_3=5/4$ and, for $k\geq4$, let
	\begin{equation*}
		\alpha_k=
		\begin{cases}
			2-\dfrac{2(k^2-k-4)}{\Delta'_k},&4\leq k<6,\\[6pt]
			\dfrac{6(k-1)^2}{\Delta_k},&k\geq6.
		\end{cases}
	\end{equation*}
	Here $\alpha_k$ is the exponent in the dense case. The sparse bound also uses the exponents
	\begin{equation*}
		(a_k,b_k)=
		\begin{cases}
			\left(1-\dfrac{2(k-2)(k-3)}{\Delta'_k},
			\dfrac12-\dfrac{2(2k-5)}{\Delta'_k}\right),&4\leq k\leq11,\\[6pt]
			\left(1-\dfrac{6(k-3)}{\Delta_k},
			\dfrac12-\dfrac8{\Delta_k}\right),&k\geq12,
		\end{cases}
	\end{equation*}
	and let
	\begin{equation*}
		\sigma_k=\frac12+
		\frac{(\alpha_{k-1}-1/2)(a_k+b_k-1/2)}
		{a_k+\alpha_{k-1}-1/2}.
	\end{equation*}
	
	\begin{theorem}[Consequence of \Cref{thm:dense-clique,thm:sparse-clique}]
		\label{thm:intro-sparse-clique}
		Let $k\geq4$ be fixed, $n\geq k$, and $\binom k2\leq m\leq\binom n2$. Then
		\begin{equation*}
			\Q(\mathtt{SparseClique}^k_{n,m})
			\in\widetilde O\!\left(\min\left\{
			n^{\alpha_k},\,
			n+n^{1/2+1/k}m^{1/2-1/k}+m^{\sigma_k}\right\}\right).
		\end{equation*}
		For $k\geq12$, we have the sharper bound
		\begin{equation*}
			\Q(\mathtt{SparseClique}^k_{n,m})
			\in\widetilde O\!\left(n+
			\min\left\{m^{\sigma_k},\,n^{a_k}m^{b_k}\right\}\right).
		\end{equation*}
	\end{theorem}
	
	For $4\leq k\leq11$, this gives $\widetilde O(n)$ queries when $m\leq n$. For large fixed $k$, we have
	\begin{equation*}
		\sigma_k=\frac{11}{10}-\frac{26}{25k}+O(k^{-2}),
		\qquad
		a_k=1-\frac2k+O(k^{-2}),
		\qquad
		b_k=\frac12+O(k^{-2}).
	\end{equation*}
	For $m=\Theta(n^\mu)$ with $1\leq\mu\leq2$, the exponent in the final bound therefore tends to $\min\{11\mu/10,1+\mu/2\}$, giving \eqref{eq:intro-clique-large-k}. The transition occurs at $\mu=5/3$ in the limit.
	
	In the dense case, the bound is $\widetilde O(n^{\alpha_k})$, improving the exponent $\gamma_k$ for every fixed $k\geq4$. For large fixed $k$,
	\begin{equation*}
		\alpha_k=2-\frac2k-\frac{4}{3k^2}+O(k^{-3}),
		\qquad
		\gamma_k=2-\frac2k-\frac{2}{k^3}+O(k^{-4}).
	\end{equation*}
	Relative to the exponent $2-2/k$, our saving is of order $1/k^2$, whereas the saving in the earlier bound is of order $1/k^3$. In particular, $\gamma_k-\alpha_k=4/(3k^2)+O(k^{-3})$; this improvement is not visible if one only takes the limit of the dense exponents.
	
	\subsection{Discussion}
	\label{subsec:discussion}
	
	Our framework associates a database state with each vertex of the walk, which lets us analyze the cost of updating the database separately for each edge. However, earlier works on quantum walks, e.g., by Szegedy~\cite{szegedy2004quantum} and Magniez, Nayak, Roland and Santha~\cite{magniez2007quantum}, consider a more general setting, in which one has access to an update routine $U$ that performs a single step of the walk, i.e.,
	\[U : \mathcal{E}_x(\ket{v}) \otimes \ket{\perp} \mapsto \mathcal{E}(\ket{v}) \otimes \sum_{w \in V} \sqrt{P_{vw}} \cdot \mathcal{E}_x(\ket{w}).\]
	Here, $\mathcal{E}_x$ is some isometric embedding of $\C^V$ into a larger Hilbert space, which is allowed to depend on the hidden input $x \in \D$, and $\ket{\perp}$ is an arbitrary reference state that does not depend on the input.
	
	This setting is more general than the quantum walk search problem with \textit{classical} databases, i.e., where the database states are computational basis states, similar to the setting considered by Cornelissen~\cite[Section~8]{cornelissen2025quantum}. In this case, we can take the embedding to be $\mathcal{E}_x(\ket{v})$ to be $\ket{v}\ket{D_{v,x}}$, and we can implement the above update routine in two steps:
	\[\ket{v}\ket{D_{v,x}} \otimes \ket{\perp}\ket{\perp} \mapsto \ket{v}\ket{D_{v,x}} \otimes \sum_{w \in V} \sqrt{P_{vw}} \ket{w}\ket{D_{v,x}} \mapsto \ket{v}\ket{D_{v,x}} \otimes \sum_{w \in V} \sqrt{P_{vw}} \ket{v}\ket{D_{w,x}}.\]
	If we now consider the setting stated in \Cref{thm:mnrs}, then the first step does not cost any queries, since it only depends on the structure of the graph, and copies the database register. The second step, then, is implemented with a single coherent call to the update routines.
	
	It was already remarked by Magniez, Nayak, Roland and Santha, however, that the requirement of having \textit{classical} database states is not necessary. Indeed, one can instead use an isometric embedding $\mathcal{E}_x$ of the edge space $\C^{V \otimes V}$, defined as $\mathcal{E}_x(\ket{v,w}) = \ket{v,w}\ket{D_{v,x}}$, which avoids copying of the database register. This is the formulation that Jeffery, Kimmel and Magniez use~\cite{jeffery2013nested}.
	
	Apers, Gily\'en and Jeffery~\cite{apers2019unified} unify these more general approaches for quantum walk search using the quantum singular value transform, including settings where one can start with an arbitrary initial state, rather than the stationary state. However, this approach does not seem to allow for amortization easily, since we would have to track the intermediate states of the quantum walk.
	
	Concurrently to this work, Cornelissen, Apers and Gribling~\cite{cornelissen2026improved} built on the recent transducer framework~\cite{belovs2023one,belovs2024taming} to construct a transducer that amortizes the reflection through the stationary state of the quantum walk. The key idea is to replace the update routines with reflections through the star states, first considered by Jeffery and Zur~\cite{jeffery2023multidimensional}, defined for every $v \in V$ to be
	\[\ket{*_v} := \sum_{w \in V} \sqrt{P_{vw}} \ket{w}.\]
	If one now assumes access to a \textit{transducer} that reflects through these star states, which is equivalent to having a feasible solution to the corresponding state-conversion problem as shown by Belovs, Jeffery and Yolcu~\cite{belovs2024taming}, then Cornelissen, Apers and Gribling show that one can implement a transducer that reflects through the stationary state $\ket{\pi}$ with an amortized analysis~\cite[Theorem~4.7]{cornelissen2026improved}. Since the reflection through the stationary state is the crucial ingredient in the MNRS-framework, it henceforth seems readily possible to obtain an amortized quantum walk search framework in this more general setting as well. We leave this to future work.
	
	\subsection{Paper outline}
	
	We start by fixing notation and introducing several results from the literature in \Cref{sec:prelims}. Then, we introduce the amortized nested quantum walk framework in \Cref{sec:amortized-quantum-walk}. We apply this framework to the sparse triangle detection problem in \Cref{sec:sparse-triangle}. In \Cref{sec:dense-clique}, we give a nested quantum walk for $k$-clique detection on arbitrary graphs. In \Cref{sec:sparse-clique}, we use sparse learning to reduce the setup and update costs of this walk and combine it with degree preprocessing to obtain our bounds for sparse graphs.
	
	\section{Preliminaries}
	\label{sec:prelims}
	
	\subsection{Notation}
	\label{sec:notation}
	
	Let $\N=\{1,2,\dots\}$ be the set of all positive integers, and for $n\in\N$, let $[n]=\{1,\dots,n\}$. For a finite set $S$ and an integer $0\leq r\leq|S|$, let $\binom{S}{r}$ denote the set of all subsets of $S$ of size $r$.
	
	We use the standard asymptotic notation $O$, $\Omega$, and $\Theta$. The notation $\widetilde O$ suppresses factors polylogarithmic in the input size. The target subgraph is of constant size, and implicit constants may depend on it.
	
	Unless stated otherwise, input graphs are simple and undirected. Let $G=(V,E)$ be such a graph, where $E\subseteq\binom V2$. For all $v\in V$, let $N_v=\{w\in V:vw\in E\}$ be its neighborhood and $\deg(v)=|N_v|$ its degree. For $S\subseteq V$, let $G[S]$ denote the subgraph induced by $S$.
	
	The Johnson graph $J(V,r)$ has vertex set $\binom Vr$, with two subsets adjacent if their symmetric difference has size $2$. One step of the random walk replaces a uniformly random element of the current subset by a uniformly random element outside it. We define the spectral gap by $\delta=1-\lambda_2(P)$, where $P$ is the transition matrix and $\lambda_2(P)$ is its second largest eigenvalue.
	
	\begin{theorem}[{\cite[Chapter~12]{brouwer2011spectra}}]
		\label{thm:johnson-graph-spectral-gap}
		Let $V$ be a finite set with $|V|=n$, and let $1\leq r<n$ be an integer. The random walk on $J(V,r)$ defined above has spectral gap $\delta=n/(r(n-r))$. In particular, $\delta\in\Theta(1/r)$ when $r\leq n/2$.
	\end{theorem}

	\subsection{Adversary bounds for state conversion}
	
	First, we recall the definition of a state conversion problem.
	
	\begin{definition}[State conversion problem~{\cite[Definition~7]{belovs2015variations}}]
		Let $\D$ be a set, and $\mathcal{V}_I$, $\mathcal{V}_O$ and $\mathcal{H}$ be Hilbert spaces. For all $x \in \D$, we let $\ket{\sigma_x} \in \mathcal{V}_I$, $\ket{\tau_x} \in \mathcal{V}_O$, and $O_x \in \mathcal{U}(\mathcal{H})$, i.e., the set of unitaries acting on $\mathcal{H}$. We say that $P = \{(\ket{\sigma_x},\ket{\tau_x},O_x)\}_{x \in \D}$ is a state conversion problem. An algorithm $\mathcal{A}$ acting on $\mathcal{V}_I \oplus \mathcal{V}_O \oplus (\mathcal{H} \otimes \mathcal{W})$, for an arbitrary Hilbert space $\mathcal{W}$, solves the state conversion problem with precision $\varepsilon > 0$, if for every $x \in \D$ it makes queries to $O_x$, and acts as $\norm{\mathcal{A}(O_x)\ket{\sigma_x} - \ket{\tau_x}}_2 \leq \varepsilon$. The unidirectional and bidirectional quantum query complexity of $P$ is the minimum number of queries to $O_x$ and $O_x \oplus O_x^{\dagger}$ an algorithm must make to solve the state conversion problem with a given precision $\varepsilon > 0$, denoted by $\overrightarrow{\mathsf{Q}}_{\varepsilon}(P)$ and $\overleftrightarrow{\mathsf{Q}}_{\varepsilon}(P)$, respectively. Let $\overrightarrow{\mathsf{Q}}(P) := \overrightarrow{\mathsf{Q}}_{1/3}(P)$ for simplicity, and similarly for the bidirectional version.
	\end{definition}
	
	Next, we introduce the unidirectional and bidirectional adversary bounds for state conversion problems.
	
	\begin{definition}[Adversary bounds for state conversion~{\cite[Definitions~7.3 and 9.2]{belovs2023one}}]
		Suppose we have a state conversion problem $P = \{(\ket{\sigma_x}, \ket{\tau_x}, O_x)\}_{x \in \D}$. The unidirectional adversary bound of $P$ is defined as
		\begin{align*}
			\overrightarrow{\ADV}(P) := \min\quad & \max_{x \in \D} \norm{\ket{w_x}}^2, \\
			\text{s.t.}\quad & \bra{w_x}(I_{\H \otimes \W} - (O_x^{\dagger}O_y) \otimes I_\W)\ket{w_y} = \braket{\sigma_x}{\sigma_y} - \braket{\tau_x}{\tau_y}, & \forall x,y \in \D, \\
			& \ket{w_x} \in \H \otimes \W, \quad \forall x \in \D, \quad \text{and } \W \text{ Hilbert space}.
		\end{align*}
		Similarly, the bidirectional adversary bound of $P$ is defined as
		\begin{align*}
			\overleftrightarrow{\ADV}(P) := \min\quad & \sqrt{\max_{x \in \D} \norm{\ket{w_x^+}}^2 \cdot \max_{x \in \D} \norm{\ket{w_x^-}}^2}, \\
			\text{s.t.}\quad & \bra{w_x^+}(I_{\H \otimes \W} - (O_x^{\dagger}O_y) \otimes I_\W)\ket{w_y^-} = \braket{\sigma_x}{\sigma_y} - \braket{\tau_x}{\tau_y}, & \forall x,y \in \D, \\
			& \ket{w_x^{\pm}} \in \H \otimes \W, \quad \forall x \in \D, \quad \text{and } \W \text{ Hilbert space}.
		\end{align*}
		Let $W = \{\ket{w_x^{\pm}}\}_{x \in \D}$ be a feasible solution to the bidirectional adversary bound of $P$. Then, for all $x \in \D$, let $w_{\pm}(x,W) := \norm{\ket{w_x^{\pm}}}^2$.
	\end{definition}
	
	We learn from the work by Belovs and Yolcu~\cite{belovs2023one} that one can turn a feasible solution to the bidirectional adversary bound into a quantum algorithm that solves the state conversion problem.
	
	\begin{theorem}[{\cite[Sections~7.4 and 9.1]{belovs2023one}}]
		\label{thm:state-conversion-complexity}
		Let $P = \{(\ket{\sigma_x},\ket{\tau_x},O_x)\}_{x \in \D}$ be a state conversion problem, and let $\{\ket{w_x^{\pm}}\}_{x \in \D}$ be a feasible solution to its unidirectional or bidirectional adversary bound, with objective value $C$. Then, for every $\varepsilon > 0$, there is an algorithm $\mathcal{A}_{\varepsilon}$ that solves the state conversion problem up to precision $\varepsilon$, making a number of controlled queries to $O_x$ or $O_x \oplus O_x^{\dagger}$ that satisfies $O(C/\varepsilon^2)$, respectively. Consequently,
		\begin{equation*}
			\mathsf{\overrightarrow{Q}}_{\varepsilon}(P) \in O\left(\frac{\overrightarrow{\ADV}(P)}{\varepsilon^2}\right), \qquad \text{and} \qquad \mathsf{\overleftrightarrow{Q}}_{\varepsilon}(P) \in O\left(\frac{\overleftrightarrow{\ADV}(P)}{\varepsilon^2}\right).
		\end{equation*}
	\end{theorem}
	
	We infer from the previous theorem that we can prove upper bounds on the quantum query complexity of state conversion, by providing feasible solutions to the corresponding adversary bound. The remainder of this paper will be geared towards constructing such feasible solutions.
	
	Conversely, we recall that an exact quantum algorithm can be turned into a feasible solution to the bidirectional adversary bound.
	
	\begin{theorem}[Exact algorithms~{\cite[Theorem~10.3]{belovs2024taming}}]
		\label{thm:ZeroErrorFeasibleSolution}
		Let $P = \{(\ket{\sigma_x},\ket{\tau_x},O_x)\}_{x \in \D}$ be a state conversion problem, and $\mathcal{A}(O_x \oplus O_x^{\dagger})$ be a $T$-query quantum algorithm that solves it with zero error. Then, we can construct a feasible solution $W = \{\ket{w_x^\pm}\}_{x \in \D}$ to the bidirectional adversary bound for $P$ with $w_{\pm}(x,W) \leq T$.
	\end{theorem}
	
	\begin{proof}
		Apply \cite[Theorem~10.3]{belovs2024taming} to the unidirectional problem $\overleftrightarrow{P}=\{(\ket{\sigma_x},\ket{\tau_x},O_x\oplus O_x^\dagger)\}_{x\in\D}$. Its adversary bound is at most $T$ and equals the bidirectional adversary bound of $P$ by \cite[Proposition~9.4]{belovs2023one}. Rescaling the positive and negative witness vectors of an optimal solution by reciprocal factors makes both maximum squared norms at most $T$.
	\end{proof}
	
	We realize that we can invert a state conversion problem by multiplying all negative witness vectors by $-1$, in the following proposition.
	
	\begin{proposition}[Inversion]
		\label{prop:inversion}
		Let $P = \{(\ket{\sigma_x},\ket{\tau_x},O_x)\}_{x \in \D}$ be a state conversion problem, with feasible solution to the bidirectional adversary bound $W = \{\ket{w_x^{\pm}}\}_{x \in \D}$. Then, $W^{\dagger} := \{\pm\ket{w_x^{\pm}}\}_{x \in \D}$ is a feasible solution to the bidirectional adversary bound of the state conversion problem $P^{\dagger} := \{(\ket{\tau_x},\ket{\sigma_x},O_x)\}_{x \in \D}$.
	\end{proposition}
	
	\begin{proof}
		For $x,y \in \D$, we have
		\begin{equation*}
			\bra{w_x^+} (I - O_x^{\dagger}O_y) (-\ket{w_y^-}) = -(\braket{\sigma_x}{\sigma_y} - \braket{\tau_x}{\tau_y}) = \braket{\tau_x}{\tau_y} - \braket{\sigma_x}{\sigma_y}.\qedhere
		\end{equation*}
	\end{proof}
	
	We show that one can trivially resize the positive and negative norms of bidirectional adversary bound solutions.
	
	\begin{lemma}[{\cite[Lemma~4.4]{cornelissen2025quantum}}]
		\label{thm:Resize}
		Let $P = \{(\ket{\sigma_x},\ket{\tau_x},O_x)\}_{x \in \D}$ be a state conversion problem, and let $W = \{\ket{w_x^{\pm}}\}_{x \in \D}$ be a feasible solution to its bidirectional adversary bound. Then, for any $C > 0$, we define $C \cdot W := \{C^{\pm1/2}\ket{w_x^{\pm}}\}_{x \in \D}$, which is also a feasible solution to the bidirectional adversary bound for $P$. Consequently,
		\begin{equation*}
			w_+(x,C \cdot W) = C \cdot w_+(x,W), \qquad \text{and} \qquad w_-(x,C \cdot W) = \frac{1}{C} \cdot w_-(x,W).
		\end{equation*}
	\end{lemma}
	
	Next, we recall a composition construction known as parallel composition. We include the proof in our notation for convenience.
	
	\begin{theorem}[Parallel composition~{\cite[Proposition~9.4]{belovs2024taming}}]
		\label{thm:ParallelComposition}
		Let $n \in \N$, and for all $j \in [n]$, let $P_j = \{(|\sigma^{(j)}_x\rangle,|\tau^{(j)}_x\rangle,O_x)\}_{x \in \D}$, and suppose we have feasible solutions $W_j$ to the bidirectional adversary bound for $P_j$. Then, we can construct a feasible solution $W$ to the bidirectional dual adversary bound for the state conversion problem $P$, where $p = (p_j)_{j=1}^n$ is a probability distribution,
		\begin{equation*}
			P = \left\{\left(\sum_{j=1}^n \sqrt{p_j}\ket{j}\ket{\sigma^{(j)}_x}, \sum_{j=1}^n \sqrt{p_j}\ket{j}\ket{\tau^{(j)}_x}, O_x\right)\right\}_{x \in \D}, \quad \text{and} \quad w_{\pm}(x,W) = \underset{j \sim p}{\E} [w_{\pm}(x,W_j)].
		\end{equation*}
	\end{theorem}
	
	\begin{proof}
		Suppose that for all $j \in [n]$, we have $W_j = \{\ket{w_{x,j}^{\pm}}\}_{x \in \D}$. Then, we define $W = \{\ket{w_x^{\pm}}\}_{x \in \D}$, where $\ket{w_x^{\pm}} = \bigoplus_{j=1}^n \sqrt{p_j} \ket{w_{x,j}^{\pm}}$. The constraints and objective values follow immediately.
	\end{proof}
	
	We will also make use of a construction known as sequential composition.
	
	\begin{theorem}[Sequential composition~{\cite[Definition~9.8]{belovs2024taming}}]
		\label{thm:sequential-composition}
		Let $\D$ be a finite set and consider the state conversion problems $P = \{(\ket{\sigma_x},\ket{\tau_x},O_x)\}_{x \in \D}$ and $\overline{P} = \{(\ket{\tau_x}, \ket{\upsilon_x}, O_x)\}_{x \in \D}$. Let $W$ and $\overline{W}$ be feasible solutions to $P$ and $\overline{P}$, respectively. Then, we can implement a feasible solution $V = W \circ \overline{W}$ for the state conversion problem $P \circ \overline{P} = \{(\ket{\sigma_x}, \ket{\upsilon_x}, O_x)\}_{x \in \D}$, with $w_{\pm}(x,V) = w_{\pm}(x,W) + w_{\pm}(x,\overline{W})$.
	\end{theorem}
	
	\begin{proof}
		Let $W = \{\ket{w_x^{\pm}}\}_{x \in \D}$ and $\overline{W} = \{\ket{\overline{w}_x^{\pm}}\}_{x \in \D}$. We define $V = \{\ket{v_x^{\pm}}\}_{x \in \D}$, where for every $x \in \D$, we let $\ket{v_x^{\pm}} = \ket{w_x^{\pm}} \oplus \ket{\overline{w}_x^{\pm}}$. The claimed complexities are then clear, and for the constraints, take $x,y \in \D$. Then, we have
		\begin{align*}
			\bra{v_x^+}(I - O_x^{\dagger}O_y)\ket{v_y^-} &= \bra{w_x^+}(I - O_x^{\dagger}O_y)\ket{w_y^-} + \bra{\overline{w}_x^+}(I - O_x^{\dagger}O_y)\ket{\overline{w}_y^-} \\
			&= \braket{\sigma_x}{\sigma_y} - \braket{\tau_x}{\tau_y} + \braket{\tau_x}{\tau_y} - \braket{\upsilon_x}{\upsilon_y} = \braket{\sigma_x}{\sigma_y} - \braket{\upsilon_x}{\upsilon_y}.\qedhere
		\end{align*}
	\end{proof}
	
	Parallel and sequential compositions can be used to perform conditional computations. We define such a conditional composition below.
	
	\begin{proposition}[Conditional computation]
		\label{prop:conditional-computation}
		Let $P = \{(\ket{\sigma_x}, \ket{\tau_x}, O_x)\}_{x \in \D}$ be a state conversion problem with a feasible solution $W$ to its bidirectional adversary bound. Suppose $\ket{\tau_x}=\sum_{o\in\mathcal O}\sqrt{p_{o,x}}\ket{o}\ket{\psi_{o,x}}\ket{\sigma_{o,x}}$ for every $x\in\D$. For every $o\in\mathcal O$, let $W_o$ be a feasible solution to the bidirectional adversary bound for $P_o=\{(\ket{\sigma_{o,x}},\ket{\tau_{o,x}},O_x)\}_{x\in\D}$. Then, we can construct a feasible solution $W' := W \circ (W_o)_{o \in \mathcal O}$ for the state conversion problem
		\begin{equation*}
			P' = \left\{\left(\ket{\sigma_x}, \sum_{o \in \mathcal O} \sqrt{p_{o,x}}\ket{o}\ket{\psi_{o,x}}\ket{\tau_{o,x}}, O_x\right)\right\}_{x \in \D},
		\end{equation*}
		with $w_{\pm}(x,W') = w_{\pm}(x,W) + \sum_{o \in \mathcal O} p_{o,x} w_{\pm}(x, W_o)$.
	\end{proposition}
	
	\begin{proof}
		Let $W = \{\ket{w_x^{\pm}}\}_{x \in \D}$, and for all $o \in \mathcal O$, $W_o = \{\ket{(w_o)_x^{\pm}}\}_{x \in \D}$. Then, we define $W' = \{\ket{v_x^{\pm}}\}_{x \in \D}$ as
		\begin{equation*}
			\ket{v_x^{\pm}} = \ket{w_x^{\pm}} \oplus \sum_{o \in \mathcal O} \sqrt{p_{o,x}} \ket{o}\ket{\psi_{o,x}} \otimes \ket{(w_o)_x^{\pm}}.
		\end{equation*}
		Now, for any $x,y \in \D$, we verify feasibility as
		\begin{align*}
			\bra{v_x^+}(I - O_x^{\dagger}O_y)\ket{v_y^-} &= \bra{w_x^+}(I - O_x^{\dagger}O_y)\ket{w_y^-} + \sum_{o \in \mathcal O} \sqrt{p_{o,x}p_{o,y}} \cdot \braket{\psi_{o,x}}{\psi_{o,y}} \cdot \bra{(w_o)_x^+} (I - O_x^{\dagger}O_y) \ket{(w_o)_y^-} \\
			&= \braket{\sigma_x}{\sigma_y} - \sum_{o \in \mathcal O} \sqrt{p_{o,x}p_{o,y}} \cdot \braket{\psi_{o,x}}{\psi_{o,y}} \cdot \braket{\sigma_{o,x}}{\sigma_{o,y}} + \\
			&\qquad \sum_{o \in \mathcal O} \sqrt{p_{o,x}p_{o,y}} \cdot \braket{\psi_{o,x}}{\psi_{o,y}} \cdot (\braket{\sigma_{o,x}}{\sigma_{o,y}} - \braket{\tau_{o,x}}{\tau_{o,y}}) \\
			&= \braket{\sigma_x}{\sigma_y} - \sum_{o \in \mathcal O} \sqrt{p_{o,x}p_{o,y}} \cdot \braket{\psi_{o,x}}{\psi_{o,y}} \cdot \braket{\tau_{o,x}}{\tau_{o,y}}.
		\end{align*}
		The claimed complexities follow immediately.
	\end{proof}
	
	Even though the proof of the condition computation composition is rather mechanical, we find the following consequence interesting: we can use the first state conversion problem to learn something about our input $x \in \D$, and then subsequently perform a computation based on the outcome of that computation.
	
	\subsection{Adversary bounds for decision problems}
	
	For a decision problem, we introduce a slight variation of the adversary bound.
	
	\begin{definition}[Bidirectional adversary bound for decision problems]
		Let $f : \D \to \{0,1\}$, and for all $x \in \D$, let $O_x \in \mathcal{U}(\H)$. Then, the bidirectional adversary bound for $f$ is defined as
		\begin{align*}
			\ADV(f,\{O_x\}_{x \in \D}) := \min\quad & \sqrt{\max_{x \in f^{-1}(1)} \norm{\ket{w_x^+}}^2 \cdot \max_{x \in f^{-1}(0)} \norm{\ket{w_x^-}}^2}, \\
			\text{s.t.}\quad & \bra{w_x^+}(I_{\H \otimes \W} - (O_x^{\dagger}O_y) \otimes I_\W) \ket{w_y^-} = 2, & \forall (x,y) \in f^{-1}(1) \times f^{-1}(0), \\
			& \ket{w_x^+},\ket{w_y^-} \in \H \otimes \W, & \forall x \in f^{-1}(1), y \in  f^{-1}(0), \\
			& \W \text{ Hilbert space}.
		\end{align*}
		For a feasible solution $W = \{\ket{w_x^+}\}_{x \in f^{-1}(1)} \cup \{\ket{w_x^-}\}_{x \in f^{-1}(0)}$, let $w_+(x,W) = \norm{\ket{w_x^+}}^2$ and $w_-(x,W) = \norm{\ket{w_x^-}}^2$, for $x \in f^{-1}(1)$ and $x \in f^{-1}(0)$, respectively.
	\end{definition}
	
	Next, we show that for decision problems, it suffices to supply the vectors $\ket{w_x^+}$ and $\ket{w_x^-}$ for positive and negative instances, respectively.
	
	\begin{theorem}
		\label{thm:decision-to-state-conversion}
		Let $f : \D \to \{0,1\}$ be a boolean function. Then, we have the equality $\ADV(f,\{O_x\}_{x \in \D}) = \overleftrightarrow{\ADV}(\{(\ket{0},(-1)^{f(x)}\ket{0},O_x)\}_{x \in \D})$.
	\end{theorem}
	
	\begin{proof}
		We prove the two inequalities separately. Let $\{\ket{w_x^{\pm}}\}_{x \in \D}$ be a feasible solution to the bidirectional adversary bound to the state conversion problem. Then, we observe readily that $\{\ket{w_x^+}\}_{x \in f^{-1}(1)} \cup \{\ket{w_x^-}\}_{x \in f^{-1}(0)}$ is a feasible solution to the adversary bound for the decision problem. As such, we have $\ADV(f,\{O_x\}_{x \in \D}) \leq \overleftrightarrow{\ADV}(\{(\ket{0},(-1)^{f(x)}\ket{0},O_x)\}_{x \in \D})$.
		
		For the reverse inequality, let $\{\ket{w_x^+}\}_{x \in f^{-1}(1)} \cup \{\ket{w_x^-}\}_{x \in f^{-1}(0)}$ be an optimal solution to the adversary bound for the decision problem. We can rescale the positive and negative witnesses by reciprocal factors so that both maximum squared norms equal $\ADV(f,\{O_x\}_{x \in \D})$. Now, for every $x \in \D$, we define
		\begin{align*}
			\ket{v_x^+} = \begin{bmatrix}
				\ket{w_x^+} \\ 0
			\end{bmatrix}, & \qquad \text{and} \qquad \ket{v_x^-} = \begin{bmatrix}
				0 \\ \ket{w_x^+}
			\end{bmatrix}, & \text{if } f(x) = 1, \\
			\ket{v_x^+} = \begin{bmatrix}
				0 \\ \ket{w_x^-}
			\end{bmatrix}, & \qquad \text{and} \qquad \ket{v_x^-} = \begin{bmatrix}
				\ket{w_x^-} \\ 0
			\end{bmatrix}, & \text{if } f(x) = 0.
		\end{align*}
		Then, $\{\ket{v_x^{\pm}}\}_{x \in \D}$ is a feasible solution to the bidirectional adversary bound for the state conversion problem, with the same objective value, and as such $\overleftrightarrow{\ADV}(\{(\ket{0}, (-1)^{f(x)}\ket{0}, O_x)\}_{x \in \D}) \leq \ADV(f,\{O_x\}_{x \in \D})$.
	\end{proof}
	
	We can use negation and OR composition on the level of feasible solution to the adversary bounds for decision problems to obtain feasible solutions that are the result of applying boolean logic to the individual decision problems. We start with negation.
	
	\begin{proposition}[Negation of adversary bound solution]
		Let $\D$ be a set and $f : \D \to \{0,1\}$ be a decision problem. Suppose that $W = \{\ket{w_x^+}\}_{x \in f^{-1}(1)} \cup \{\ket{w_x^-}\}_{x \in f^{-1}(0)}$ is a feasible solution to the bidirectional decision adversary bound for $f$. Define $\lnot W = \{\ket{v_x^+}\}_{x \in (\lnot f)^{-1}(1)} \cup \{\ket{v_x^-}\}_{x \in (\lnot f)^{-1}(0)}$ by $\ket{v_x^+} = \ket{w_x^-}$ and $\ket{v_y^-} = \ket{w_y^+}$ for $x \in f^{-1}(0)$ and $y \in f^{-1}(1)$. Then, $\lnot W$ is a feasible solution to the bidirectional decision adversary bound for $\lnot f$, with the same objective value, and for all $x \in f^{-1}(0)$ and $y \in f^{-1}(1)$, we have $w_+(x,\lnot W) = w_-(x,W)$ and $w_-(y,\lnot W) = w_+(y,W)$. Consequently, $\ADV(f,\{O_x\}_{x \in \D}) = \ADV(\lnot f, \{O_x\}_{x \in \D})$.
	\end{proposition}
	
	Next, we consider OR composition, inspired by the composition construction considered in \cite[Section~5.1]{cornelissen2020span}. We base our exposition on \cite{cornelissen2023quantum}.
	
	\begin{proposition}[OR composition~{\cite[Definition~7.1.5]{cornelissen2023quantum}}]
		\label{thm:var-time-search}
		Let $\D$ be a finite set and $n \in \N$. Let $f_1, \dots, f_n : \D \to \{0,1\}$, with feasible solutions $W_j$ to the corresponding adversary bounds. Then, we can generate a feasible solution $W := \lor_{j=1}^n W_j$ to the function evaluation problem of $f := \lor_{j=1}^n f_j$, with
		\begin{equation*}
			w_+(x,W) = \left[\sum_{\substack{j=1 \\ f_j(x) = 1}}^n \frac{1}{w_+(x,W_j)}\right]^{-1}, \qquad \text{and} \qquad w_-(x,W) = \sum_{j=1}^n w_-(x,W_j).
		\end{equation*}
	\end{proposition}
	
	Using De Morgan's formulas, we can compose feasible solutions to the bidirectional decision adversary bound according to any Boolean formula.
	
	We note one specific consequence of this result.
	
	\begin{proposition}[OR composition analysis]
		\label{prop:conditional-expectation}
		Let $\D$ be a finite set and $n \in \N$. Let $f_1, \dots, f_n : \D \to \{0,1\}$, with feasible solutions $W_j$ to the corresponding adversary bounds. Let $p = (p_j)_{j=1}^n$ be a probability distribution over $[n]$ such that $p_j > 0$ for all $j \in [n]$, and let $W = \bigvee_{j=1}^n p_j^{-1} W_j$ be a feasible solution for $f := \bigvee_{j=1}^n f_j$. Let $x \in \D$.
		\begin{enumerate}[nosep]
			\item If $f(x)=1$, then for any $B_x\subseteq\{j\in[n]:f_j(x)=1\}$ with $\P_{j\sim p}[j\in B_x]>0$, we have
			\begin{equation*}
				w_+(x,W)\leq\frac{\E_{j\sim p}[w_+(x,W_j)\mid j\in B_x]}{\P_{j\sim p}[j\in B_x]}.
			\end{equation*}
			\item If $f(x) = 0$, then $w_-(x,W) = \E_{j \sim p} [w_-(x,W_j)]$.
		\end{enumerate}
	\end{proposition}
	
	\begin{proof}
		For $f(x)=1$, restrict the sum in \Cref{thm:var-time-search} to $B_x$. The weighted harmonic mean is at most the weighted arithmetic mean under the conditional distribution of $j$ given $j\in B_x$. Hence
		\begin{equation*}
			w_+(x,W)=\left(\sum_{j:f_j(x)=1}\frac{p_j}{w_+(x,W_j)}\right)^{-1}
			\leq\left(\sum_{j\in B_x}\frac{p_j}{w_+(x,W_j)}\right)^{-1}
			\leq\frac{\E_{j\sim p}[w_+(x,W_j)\mid j\in B_x]}{\P_{j\sim p}[j\in B_x]}.
		\end{equation*}
		The second claim follows directly from \Cref{thm:var-time-search}, as
		\begin{equation*}
			w_-(x,W) = \sum_{j=1}^n w_-\left(x,\frac{W_j}{p_j}\right) = \underset{j \sim p}{\E} \left[w_-(x,W_j)\right].\qedhere
		\end{equation*}
	\end{proof}
	
	Finally, we note that conditional compositions can also be used in the decision setting.
	
	\begin{proposition}[Conditional computation for decision problems]
		\label{prop:conditional-decision}
		Suppose that we have a state conversion problem $P = \{(\ket{\perp},\ket{\tau_x},O_x)\}_{x \in \D}$ with feasible solution to the bidirectional adversary bound $W$, where $\ket{\tau_x} = \sum_{o \in \mathcal O} \sqrt{p_{o,x}} \ket{o}\ket{\psi_{o,x}}$. Next, suppose that for every $o \in \mathcal O$, we have a boolean function $f_o : \D \to \{0,1\}$ with feasible solution to the decision adversary bound $W_o$, with induced boolean function $f : \D \to \{0,1\}$ such that for every $o,o' \in \mathcal O$ for which $p_{o,x} > 0$ and $p_{o',x} > 0$, we have $f(x) := f_o(x) = f_{o'}(x)$. Then, we can compute a feasible solution to the decision adversary bound for $f$, $W' := W \circ (W_o)_{o \in \mathcal O}$, with complexities
		\begin{equation*}
			w_+(x,W') = 2w_+(x,W) + \sum_{o:\,p_{o,x}>0} p_{o,x} w_+(x,W_o), \qquad
			w_-(y,W') = 2w_-(y,W) + \sum_{o:\,p_{o,y}>0} p_{o,y} w_-(y,W_o),
		\end{equation*}
		for $x \in f^{-1}(1)$ and $y \in f^{-1}(0)$, respectively.
	\end{proposition}
	
	\begin{proof}
		We use \Cref{thm:decision-to-state-conversion} to convert all feasible solutions to decision adversary bounds into feasible solutions to the corresponding state conversion problems. Then, we use \Cref{prop:conditional-computation} to combine these feasible solutions. If $f(x) = 1$, we pick up a minus sign, whereas if $f(x) = 0$, the state is left invariant. Finally, we use the feasible solution $W^{\dagger}$ to uncompute the superposition, resulting in us only picking up a phase. The resulting complexities follow.
	\end{proof}
	
	If the outcome of the first computation is unique, i.e., for every $x \in \D$, there is a unique $o_x \in \mathcal O$ such that $p_{o_x,x} = 1$, then let $W' := W \circ W_{o_x}$ be the conditional computation composition above.
	
	\subsection{Adversary bounds for learning bit strings}
	
	In this subsection, we specialize to the setting where $\D \subseteq \{0,1\}^{\mathcal{I}}$, and for every input $x \in \D$, we have the oracle $O_x \in \mathcal{U}(\C^{\mathcal{I}})$ that acts as $\ket{j} \mapsto (-1)^{x_j}\ket{j}$ for all $j \in \mathcal{I}$. We start with a feasible solution to the decision adversary bound for the dictator function, i.e., the function that simply evaluates the $j$th bit of the bit string.
	
	\begin{proposition}
		Let $\D \subseteq \{0,1\}^{\mathcal{I}}$, $j \in \mathcal{I}$, and $f : \D \to \{0,1\}$ defined by $f(x) = x_j$. Then, we define $\mathtt{Query}_j = \{\ket{j}\}_{x \in \D}$, which is a feasible solution to the bidirectional adversary bound for $f$. Consequently, $w_+(x,\mathtt{Query}_j) = 1$ if $x_j = 1$, and $w_-(x,\mathtt{Query}_j) = 1$ if $x_j = 0$.
	\end{proposition}
	
	We can learn several bits of a bit string at once, by a construction that we refer to as a learner.
	
	\begin{proposition}
		Let $\mathcal{I},\D$ be finite sets, and for all $j \in \mathcal{I}$, let $f_j : \D \to \{0,1\}$ be a decision problem with corresponding feasible solution $W_j$. Then, we can construct a feasible solution $W := \mathtt{Learn}_{\mathcal{I}}(j \mapsto W_j)$ that solves the state conversion problem $\{(\ket{\perp}, \ket{(f_j(x))_{j \in \mathcal{I}}}, O_x)\}_{x \in \D}$, such that for all $x \in \D$,
		\begin{equation*}
			w_+(x,W) = w_-(x,W) = \sum_{j \in \mathcal{I} : f_j(x) = 1} w_+(x,W_j) + \sum_{j \in \mathcal{I} : f_j(x) = 0} w_-(x,W_j).
		\end{equation*}
	\end{proposition}
	
	Since we can invert state conversion problems, we can use the above construction to \textit{unlearn} the state $\ket{(f_j(x))_{j \in \mathcal{I}}}$ as well. More generally, for the state conversion problem that maps $\ket{(f_j(x))_{j \in \mathcal{I}}}$ to $\ket{(f_j(x))_{j \in \mathcal{J}}}$, we define the feasible solution
	\begin{equation*}
		\mathtt{Learn}_{\mathcal{I} \to \mathcal{J}}(j \mapsto W_j) = \mathtt{Learn}_{\mathcal{I} \setminus \mathcal{J}}^{\dagger}(j \mapsto W_j) \circ \mathtt{Learn}_{\mathcal{J} \setminus \mathcal{I}}(j \mapsto W_j).
	\end{equation*}
	
	If we have access to a regular phase oracle, then we can improve the complexities in the case where the bit string we're learning is sparse, i.e., has small Hamming weight. An earlier version of this result with polylogarithmic overhead appeared in \cite[Lemma~4]{carette2020extended}. We provide a construction that removes the log factors. It is not necessary to know the Hamming weight of the bit string we're learning beforehand.
	
	\begin{theorem}[Sparse learning]
		\label{thm:sparse-learning}
		Let $\varnothing \neq \mathcal{I}$, $|\mathcal{I}| = n$, $\D = \{0,1\}^{\mathcal{I}}$, and $P = \{(\ket{\perp}, \ket{x}, O_x)\}_{x \in \D}$. Let $\H = \C^{\mathcal{I}}$, and for all $x \in \D$, let $O_x = \diag((-1)^{x_j})_{j\in\mathcal{I}}$. Then, we can generate a feasible solution $\mathtt{SparseLearn}_{\mathcal{I}} = \mathtt{SL}_{\mathcal{I}} = \{\ket{w_x^{\pm}}\}_{x \in \D}$ to the bidirectional adversary bound for $P$, such that for all $x \in \D$, $\norm{\ket{w_x^+}}^2 \in O(n)$ and $\norm{\ket{w_x^-}}^2 \in O(|x|+1)$.
	\end{theorem}
	
	\begin{proof}
		We list $\mathcal{I} = \{i_1, \dots, i_n\}$ in arbitrary order. Next, for any permutation $\pi \in S_n$ and $j \in [n]$, let $r_{j,\pi} := \sum_{j'=1}^{j-1} x_{i_{\pi(j')}}$, i.e., the number of $1$'s we see when traversing $\mathcal{I}$ according to $\pi$ for the first $j-1$ steps. Now, we define
		\begin{align*}
			\ket{w_x^+} &= \frac{1}{\sqrt{2n!}} \sum_{\pi \in S_n} \ket{\pi} \sum_{j = 1}^n \left(\frac{(nj)^{1/4}}{\sqrt{r_{j,\pi}+1}}\right)^{x_{i_{\pi(j)}}} \ket{i_{\pi(j)}}\ket{x_{i_{\pi(1)}} \cdots x_{i_{\pi(j-1)}}}, \\
			\ket{w_x^-} &= \frac{1}{\sqrt{2n!}} \sum_{\pi \in S_n} \ket{\pi} \sum_{j=1}^n \left(\frac{(nj)^{1/4}}{\sqrt{r_{j,\pi} + 1}}\right)^{x_{i_{\pi(j)}}-1} \ket{i_{\pi(j)}}\ket{x_{i_{\pi(1)}} \cdots x_{i_{\pi(j-1)}}}.
		\end{align*}
		Fix distinct inputs $x,y$ and a permutation $\pi$. Before the first position at which the two strings differ in this order, $I-O_x^\dagger O_y$ vanishes on the corresponding query indices. After that position the prefix states are orthogonal. At the first difference the prefixes agree, so the two weights have the same base. Their exponents sum to zero because the two bits sum to one. The weights therefore cancel, and $I-O_x^\dagger O_y$ contributes a factor of two. Each permutation contributes $1/n!$, giving $\bra{w_x^+}(I-O_x^\dagger O_y)\ket{w_y^-}=1$.
		
		To bound the positive witness size, fix $x$ and $j$ and choose $\pi$ uniformly from $S_n$. Let $s=r_{j,\pi}+x_{i_{\pi(j)}}$ be the number of ones among the first $j$ bits. Given $s$, the $j$th bit is one with probability $s/j$, in which case $1+r_{j,\pi}=s$. If $s=0$, the numerator below vanishes. Thus
		\begin{equation*}
			\E\!\left[\frac{x_{i_{\pi(j)}}}{1+r_{j,\pi}}\ \middle|\ s\right]=\frac{\mathbbm{1}_{\{s>0\}}}{j}\leq\frac1j.
		\end{equation*}
		Taking expectations and substituting into the squared norm gives
		\begin{align*}
			\norm{\ket{w_x^+}}^2 &= \frac12 \underset{\pi \sim S_n}{\E} \left[(n-|x|) + \sum_{j=1}^n \frac{\sqrt{nj}x_{i_{\pi(j)}}}{r_{j,\pi} + 1}\right] = \frac12\left(n-|x| + \sqrt{n}\sum_{j=1}^n \sqrt{j} \underset{\pi \sim S_n}{\E} \left[\frac{x_{i_{\pi(j)}}}{r_{j,\pi} + 1}\right]\right) \\
			&\leq \frac12 \left(n - |x| + \sqrt{n} \sum_{j=1}^n \frac{1}{\sqrt{j}}\right) \in O(n).
		\end{align*}
		Finally,
		\begin{align*}
			\norm{\ket{w_x^-}}^2 &= \frac12 \underset{\pi \sim S_n}{\E} \left[|x| + \sum_{j=1}^n \frac{(r_{j,\pi} + 1)(1-x_{i_{\pi(j)}})}{\sqrt{nj}}\right] \leq \frac12\left(|x| + \frac{1}{\sqrt{n}} \sum_{j=1}^n \frac{1}{\sqrt{j}} \cdot \left(1 + \underset{\pi \sim S_n}{\E} \left[r_{j,\pi}\right]\right)\right) \\
			&= \frac12\left(|x| + \frac{1}{\sqrt{n}} \sum_{j=1}^n \frac{1}{\sqrt{j}} \cdot \left(1 + \frac{(j-1)|x|}{n}\right)\right) \in O\left(|x| + 1 + \frac{|x|}{n^{3/2}} \sum_{j=1}^n \sqrt{j}\right) \subseteq O(|x|+1).\qedhere
		\end{align*}
	\end{proof}
	
	Similarly as before, let $\mathtt{SL}_{\mathcal{I} \to \mathcal{J}} := \mathtt{SL}_{\mathcal{I} \setminus \mathcal{J}}^{\dagger} \circ \mathtt{SL}_{\mathcal{J} \setminus \mathcal{I}}$.
	
	\section{Amortized nested quantum walk search}
	\label{sec:amortized-quantum-walk}
	
	In this section, we port the nested quantum walk framework, as defined by Jeffery, Kothari and Magniez~\cite{jeffery2013nested}, to the level of the adversary bound. The added benefit is that we can amortize the costs of the setup, update, and checking routines, which will be essential to the results obtained in this work. This approach builds on the techniques developed by Jeffery~\cite{jeffery2022quantum}, and later generalized by Cornelissen~\cite{cornelissen2025quantum}.
	
	We first of all define electrical networks.
	
	\begin{definition}[Electrical networks]
		Let $G = (V,E)$ be a connected undirected graph, and $r : E \to \R_{>0}$ be a resistance function, i.e., a function that attaches a resistance to every edge in the graph. We say that $(G,r)$ is an electric network, and we say that it is normalized if $\sum_{e \in E} 1/r_e = 1/2$. For a normalized electric network, let
		\begin{equation*}
			r_v = \left[\sum_{w \in N_v} \frac{1}{r_{vw}}\right]^{-1}, \qquad \text{and} \qquad \pi_v = \frac{1}{r_v}.
		\end{equation*}
		Let $\delta$ denote the spectral gap of the graph, i.e., the second smallest eigenvalue of the normalized Laplacian of $G$ is $\delta$. Finally, let $\pi^E$ denote the probability distribution over the edges, where $\pi^E(e) = 2/r_e$.
	\end{definition}
	
	Next, we define an instance of nested quantum walk search.
	
	\begin{definition}[Nested quantum walk search problem]
		Let $(G = (V,E),r)$ be a normalized electric network. Now, for every $v \in V$, let $(G^v = (V^v, E^v), r^v)$ be a normalized electric network. Next, for every $v' \in V^v$, we let $(G^{v,v'} = (V^{v,v'}, E^{v,v'}), r^{v,v'})$ be a normalized electric network. We repeat this process for a total of $t\in\N$ levels. We refer to a finite sequence of vertices $(v_j)_{j=1}^{\ell}$ as a \textit{vertex index sequence}, as long as $0\leq\ell\leq t$, and for all $j\in[\ell]$, we have $v_j\in V^{v_1,\ldots,v_{j-1}}$, where the prefix is empty for $j=1$ and $(G^{\varnothing},r^{\varnothing})=(G,r)$. For every $0\leq\ell\leq t$, let $V^{(\ell)}$ be the set of vertex index sequences of length $\ell$, with $V^{(0)}=\{\varnothing\}$. For every vertex index sequence $\overline{v}\in V^{(\ell)}$ with $\ell<t$, the graph $G^{\overline{v}}$ has a stationary distribution $\pi^{\overline{v}}$. We let $\pi^{(\ell)}$ be the distribution over all vertex index sequences of length $\ell$, obtained by iteratively sampling $v_j \sim \pi^{v_1, \dots, v_{j-1}}$. Let $\pi^{(0)}$ be the point mass at $\varnothing$, and let $\pi=\pi^{(t)}$.
		
		Let $\D$ be a finite set, and let $x \in \D$. For every vertex index sequence $\overline{v} \in V^{(t)}$, we let $\ket{D^{\overline{v}}_x}$ be a database state that depends on the input. Next, for all vertex index sequences $\overline{v} \in V^{(\ell)}$ with $\ell < t$, we recursively define
		\begin{equation*}
			\ket{D^{\overline{v}}_x} = \sum_{v \in V^{\overline{v}}} \sqrt{\pi_v^{\overline{v}}} \ket{v}\ket{D^{\overline{v},v}_x}.
		\end{equation*}
		For the $0$th level, let $\ket{D_x}=\ket{D^{\varnothing}_x}$.
		
		Let $M_x$ be the set of \textit{marked} vertex index sequences. A prefix $\overline v$ of length less than $t$ is marked if and only if $(\overline v,w)\in M_x$ for some $w\in V^{\overline v}$. In the graph $G^{\overline v}$, we call a vertex $w$ marked if $(\overline v,w)\in M_x$. Thus $\varepsilon^{\overline v}_x=\pi^{\overline v}(M_x)$ denotes the probability that $(\overline v,w)\in M_x$ when $w\sim\pi^{\overline v}$. If $\overline v$ is marked, let $\mu^{\overline v}_x=(\pi^{\overline v}|_{M_x})/\varepsilon^{\overline v}_x$ be the stationary distribution conditioned on $w$ being marked.
		
		Let $\varepsilon^{(0)}_{\varnothing,x}=1$, and let $\mu_x^{(0)}$ be the point mass at $\varnothing$. Next, for every $\overline{v} \in V^{(\ell-1)}$ with $\ell \in [t]$ and $v \in V^{\overline{v}}$ such that $(\overline{v},v) \in M_x$, let $\varepsilon^{(\ell)}_{(\overline{v},v),x} = \varepsilon^{(\ell-1)}_{\overline{v},x} \cdot \varepsilon^{\overline{v}}_x$, and $(\mu^{(\ell)}_x)_{(\overline{v},v)} = (\mu^{(\ell-1)}_x)_{\overline{v}} \cdot (\mu^{\overline{v}}_x)_v$. Finally, for every $0\leq\ell\leq t$, let $M_x^{(\ell)} = V^{(\ell)} \cap M_x$.
		
		The nested quantum walk search problem asks whether $M_x$ is nonempty.
	\end{definition}
	
	We now provide an algorithm that solves the nested quantum walk search problem.
	
	\begin{theorem}[Amortized nested quantum walk]
		\label{thm:AmortizedNestedQWalk}
		Consider an instance of nested quantum walk search. Fix an arbitrary orientation of each edge in each graph. We use the following three state conversion problems.
		\begin{enumerate}[nosep]
			\item For every vertex index sequence $\overline{v}$ of length $t$, let $\mathcal{S}^{\overline{v}} = \{(\ket{0}, \ket{D^{\overline{v}}_x}, O_x)\}_{x \in \D}$.
			\item For every prefix $\overline v$ of length less than $t$ and every edge $ww'\in E^{\overline v}$ oriented from $w$ to $w'$, let $\mathcal{U}^{\overline{v},(w,w')} = \{(\ket{D^{\overline{v},w}_x}, \ket{D^{\overline{v},w'}_x}, O_x)\}_{x \in \D}$.
			\item For every vertex index sequence $\overline{v}$ of length $t$, let $\mathcal{C}^{\overline{v}} = \{(\ket{D^{\overline{v}}_x},(-1)^{\overline{v} \in M_x}\ket{D^{\overline{v}}_x},O_x)\}_{x \in \D}$.
		\end{enumerate}
		Let $S^{\overline{v}}$, $U^{\overline{v},(w,w')}$ and $C^{\overline{v}}$ be feasible solutions to the bidirectional adversary bound for these state conversion problems. Then, we can construct a feasible solution $W$ to the bidirectional decision adversary bound for the nested quantum walk search problem, with complexities:
		\begin{align*}
			w_+(x,W) &\leq 2\underset{\overline{v} \sim \pi}{\E} \left[w_+(x,S^{\overline{v}})\right] + \sum_{\ell=1}^t \underset{\overline{v} \sim \mu^{(\ell-1)}_x}{\E} \left[\frac{2}{\varepsilon^{(\ell-1)}_{\overline{v},x}\varepsilon^{\overline{v}}_x\delta^{\overline{v}}} \cdot \max_{ww' \in E^{\overline{v}}} w_+(x,U^{\overline{v},(w,w')})\right] \\
			&\qquad + \underset{\overline{v} \sim \mu^{(t)}_x}{\E} \left[\frac{1}{\varepsilon^{(t)}_{\overline{v},x}} \cdot w_+(x,C^{\overline{v}})\right], & \text{if } M_x \neq \varnothing, \\
			w_-(x,W) &\leq 2\underset{\overline{v} \sim \pi}{\E} \left[w_-(x,S^{\overline{v}})\right] + \sum_{\ell=1}^t \underset{\substack{\overline{v} \sim \pi^{(\ell-1)} \\ ww' \sim \pi^{E^{\overline{v}}}}}{\E} \left[w_-(x, U^{\overline{v},(w,w')})\right] + \underset{\overline{v} \sim \pi}{\E} \left[w_-(x, C^{\overline{v}})\right], & \text{if } M_x = \varnothing.
		\end{align*}
	\end{theorem}
	
	\begin{proof}
		If $M_x = \varnothing$, then we define the vector $\ket{w_x^-}$ as
		\begin{equation*}
			\ket{w_x^-} = \underbrace{\bigoplus_{\overline{v} \in V^{(t)}} \sqrt{2\pi_{\overline{v}}} \ket{(S^{\overline{v}})_x^-}}_{=: \ket{S_x^-}} \oplus \bigoplus_{\ell=1}^t \underbrace{\bigoplus_{\substack{\overline{v} \in V^{(\ell-1)} \\ ww' \in E^{\overline{v}}}} \sqrt{\pi^{(\ell-1)}_{\overline{v}}\pi^{E^{\overline{v}}}_{ww'}} \ket{(U^{\overline{v},(w,w')})_x^-}}_{=: \ket{(U^{(\ell)})_x^-}} \oplus \underbrace{\bigoplus_{\overline{v} \in V^{(t)}} \sqrt{\pi_{\overline{v}}}\ket{(C^{\overline{v}})_x^-}}_{=: \ket{C_x^-}}.
		\end{equation*}
		On the other hand, suppose that $M_x \neq \varnothing$. Then, for every marked vertex index sequence $\overline{v}$ of length strictly less than $t$, let the net flow on $G^{\overline{v}}$ be $\nu^{\overline{v}}_x = \pi^{\overline{v}} - (\pi^{\overline{v}}|_{M_x})/\varepsilon^{\overline{v}}_x$. Let $f^{\overline{v}}_x$ be the flow of minimum energy with net flow $\nu^{\overline{v}}_x$. We define
		\begin{align*}
			\ket{w_x^+} &= \underbrace{\bigoplus_{\overline{v} \in V^{(t)}} \sqrt{2\pi_{\overline{v}}}\ket{(S^{\overline{v}})_x^+}}_{=: \ket{S_x^+}} \oplus \bigoplus_{\ell=1}^t \underbrace{\bigoplus_{\substack{\overline{v} \in M^{(\ell-1)}_x \\ ww' \in E^{\overline{v}}}} \frac{1}{\varepsilon^{(\ell-1)}_{\overline{v},x}} \sqrt{\pi^{(\ell-1)}_{\overline{v}}}(f^{\overline{v}}_x)_{ww'}\sqrt{2r^{\overline{v}}_{ww'}} \ket{(U^{\overline{v},(w,w')})_x^+}}_{=: \ket{(U^{(\ell)})_x^+}} \\
			&\qquad \oplus \underbrace{\bigoplus_{\overline{v} \in M^{(t)}_x} \frac{1}{\varepsilon^{(t)}_{\overline{v},x}} \sqrt{\pi_{\overline{v}}} \ket{(C^{\overline{v}})_x^+}}_{=: \ket{C_x^+}}.
		\end{align*}
		
		We now check the constraints in the bidirectional decision adversary bound. Let $x,y \in \D$, where $M_x \neq \varnothing$ and $M_y = \varnothing$. We start with
		\begin{equation*}
			\bra{S_x^+}(I - O_x^{\dagger}O_y)\ket{S_y^-} = \sum_{\overline{v} \in V^{(t)}} 2\pi_{\overline{v}} \bra{(S^{\overline{v}})_x^+}(I - O_x^{\dagger}O_y)\ket{(S^{\overline{v}})_y^-} = 2 - 2\sum_{\overline{v} \in V^{(t)}} \pi_{\overline{v}} \braket{D^{\overline{v}}_x}{D^{\overline{v}}_y} = 2 - 2\braket{D_x}{D_y}.
		\end{equation*}
		Next, let $\ell \in [t]$. We observe that
		\begin{align*}
			&\bra{(U^{(\ell)})_x^+}(I - O_x^{\dagger}O_y)\ket{(U^{(\ell)})_y^-} \\
			&\qquad = \sum_{\overline{v} \in M^{(\ell-1)}_x} \frac{\pi^{(\ell-1)}_{\overline{v}}}{\varepsilon^{(\ell-1)}_{\overline{v},x}} \cdot \sum_{ww' \in E^{\overline{v}}} \sqrt{\pi^{E^{\overline{v}}}_{ww'}} (f^{\overline{v}}_x)_{ww'} \sqrt{2r^{\overline{v}}_{ww'}} \bra{(U^{\overline{v},(w,w')})_x^+}(I - O_x^{\dagger}O_y)\ket{(U^{\overline{v},(w,w')})_y^-} \\
			&\qquad = 2\sum_{\overline{v} \in M^{(\ell-1)}_x} \frac{\pi^{(\ell-1)}_{\overline{v}}}{\varepsilon^{(\ell-1)}_{\overline{v},x}} \cdot \sum_{ww' \in E^{\overline{v}}} (f^{\overline{v}}_x)_{ww'} \left(\braket{D^{\overline{v},w}_x}{D^{\overline{v},w}_y} - \braket{D^{\overline{v},w'}_x}{D^{\overline{v},w'}_y}\right) \\
			&\qquad = 2 \sum_{\overline{v} \in M_x^{(\ell-1)}} \frac{\pi^{(\ell-1)}_{\overline{v}}}{\varepsilon^{(\ell-1)}_{\overline{v},x}} \cdot \sum_{w \in V^{\overline{v}}} (\nu^{\overline{v}}_x)_w\braket{D^{\overline{v},w}_x}{D^{\overline{v},w}_y} = 2\sum_{\overline{v} \in M_x^{(\ell-1)}} \frac{\pi^{(\ell-1)}_{\overline{v}}}{\varepsilon^{(\ell-1)}_{\overline{v},x}} \braket{D^{\overline{v}}_x}{D^{\overline{v}}_y} - 2\sum_{\overline{v} \in M^{(\ell)}_x} \frac{\pi^{(\ell)}_{\overline{v}}}{\varepsilon^{(\ell)}_{\overline{v},x}} \cdot \braket{D^{\overline{v}}_x}{D^{\overline{v}}_y}.
		\end{align*}
		Finally, we have
		\begin{equation*}
			\bra{C_x^+}(I - O_x^{\dagger}O_y)\ket{C_y^-} = \sum_{\overline{v} \in M^{(t)}_x} \frac{\pi_{\overline{v}}}{\varepsilon^{(t)}_{\overline{v},x}} \bra{(C^{\overline{v}})_x^+}(I - O_x^{\dagger}O_y)\ket{(C^{\overline{v}})_y^-} = 2 \sum_{\overline{v} \in M^{(t)}_x} \frac{\pi_{\overline{v}}}{\varepsilon^{(t)}_{\overline{v},x}} \braket{D^{\overline{v}}_x}{D^{\overline{v}}_y}.
		\end{equation*}
		It follows that
		\begin{align*}
			&\bra{w_x^+}(I - O_x^{\dagger}O_y)\ket{w_y^-} \\
			&\qquad = \bra{S_x^+}(I - O_x^{\dagger}O_y)\ket{S_y^-} + \sum_{\ell=1}^t \bra{(U^{(\ell)})_x^+}(I - O_x^{\dagger}O_y)\ket{(U^{(\ell)})_y^-} + \bra{C_x^+}(I - O_x^{\dagger}O_y)\ket{C_y^-} \\
			&\qquad = 2\left(1 - \braket{D_x}{D_y}\right) + 2\sum_{\ell=1}^t \left(\sum_{\overline{v} \in M^{(\ell-1)}_x} \frac{\pi^{(\ell-1)}_{\overline{v}}}{\varepsilon^{(\ell-1)}_{\overline{v},x}} \braket{D^{\overline{v}}_x}{D^{\overline{v}}_y} - \sum_{\overline{v} \in M^{(\ell)}_x} \frac{\pi^{(\ell)}_{\overline{v}}}{\varepsilon^{(\ell)}_{\overline{v},x}} \braket{D^{\overline{v}}_x}{D^{\overline{v}}_y}\right) \\
			&\qquad\quad + 2\sum_{\overline{v} \in M^{(t)}_x} \frac{\pi_{\overline{v}}}{\varepsilon^{(t)}_{\overline{v},x}} \braket{D^{\overline{v}}_x}{D^{\overline{v}}_y} \\
			&\qquad = 2.
		\end{align*}
		
		It remains to analyze the norms of the vectors. To that end, observe that for an instance $x \in \D$ for which $M_x = \varnothing$, the claimed expression for $w_-(x,W) = \norm{\ket{w_x^-}}^2$ follows immediately. On the other hand, if $M_x \neq \varnothing$, we realize that $\pi^{(\ell)}_{\overline{v}}/\varepsilon^{(\ell)}_{\overline{v},x} = (\mu^{(\ell)}_x)_{\overline{v}}$ for every $\overline{v}\in M_x^{(\ell)}$. It remains to analyze the norm of $\ket{(U^{(\ell)})_x^+}$. To that end, observe that
		\begin{align*}
			\norm{\ket{(U^{(\ell)})_x^+}}^2 &= 2\underset{\overline{v} \sim \mu_x^{(\ell-1)}}{\E} \left[\frac{1}{\varepsilon^{(\ell-1)}_{\overline{v},x}} \cdot \sum_{ww' \in E^{\overline{v}}} |f^{\overline{v}}_x|_{ww'}^2 r^{\overline{v}}_{ww'} w_+(x, U^{\overline{v},(w,w')})\right] \\
			&\leq 2\underset{\overline{v} \sim \mu_x^{(\ell-1)}}{\E} \left[\frac{1}{\varepsilon^{(\ell-1)}_{\overline{v},x}}\left(\sum_{ww' \in E^{\overline{v}}} |f^{\overline{v}}_x|_{ww'}^2 r^{\overline{v}}_{ww'}\right) \max_{ww' \in E^{\overline{v}}} w_+(x, U^{\overline{v},(w,w')})\right].
		\end{align*}
		It remains to analyze the expression in the parentheses. Indeed, we observe that this is the effective resistance of the net flow $\nu^{\overline{v}}_x$ in $G^{\overline{v}}$. Next, we use \cite[Lemma~3.2]{cornelissen2025quantum} to conclude that
		\begin{equation*}
			R_{\mathrm{eff}}(G^{\overline{v}}, r^{\overline{v}}; \nu^{\overline{v}}_x) \leq \frac{1}{\delta^{\overline{v}}}\norm{\frac{\nu^{\overline{v}}_x}{\sqrt{\pi^{\overline{v}}}}}^2 = \frac{1}{\delta^{\overline{v}}}\norm{\sqrt{\pi^{\overline{v}}} - \frac{\sqrt{\pi^{\overline{v}}|_{M_x}}}{\varepsilon^{\overline{v}}_x}}^2 = \frac{1}{\delta^{\overline{v}}} \left(\frac{1}{\varepsilon^{\overline{v}}_x} - 1\right) \leq \frac{1}{\delta^{\overline{v}}\varepsilon^{\overline{v}}_x}.\qedhere
		\end{equation*}
	\end{proof}
	
	This theorem improves over \cite[Theorem~8.2]{cornelissen2025quantum} in two ways. First, it allows for nesting of random walks, which is essential for the results obtained in this work. Second, it removes the requirement that the database's content is classical (i.e., that the database states are computational basis states), which is an improvement that only requires minimal modification of the presentation in \cite{cornelissen2025quantum}.
	
	Taking $t=1$ in \Cref{thm:AmortizedNestedQWalk} gives the amortized MNRS bound.
	
	\begin{corollary}[Reformulation of \Cref{thm:amortized-mnrs}]
		\label{cor:MNRS}
		Let $(G = (V,E),r)$ be a normalized electric network, with stationary distribution $\pi$ and spectral gap $\delta > 0$. Let $\D$ be a finite set, and $x \in \D$. For every vertex $v \in V$, let $\ket{D_x^v}$ be a database state. Let $M_x \subseteq V$ be a set of marked vertices, and let $\varepsilon_x = \pi(M_x)$. Suppose we have feasible solutions to the following three state conversion problems:
		\begin{enumerate}[nosep]
			\item For every $v \in V$, let $S_v$ be a feasible solution for $\{(\ket{0},\ket{D_x^v},O_x)\}_{x \in \D}$.
			\item For every edge $vw \in E$, let $U_{vw}$ be a feasible solution for $\{(\ket{D_x^v}, \ket{D_x^w}, O_x)\}_{x \in \D}$.
			\item For every vertex $v \in V$, let $C_v$ be a feasible solution for $\{(\ket{D_x^v}, (-1)^{v \in M_x}\ket{D_x^v}, O_x)\}_{x \in \D}$.
		\end{enumerate}
		Then, we can generate a feasible solution $W := \mathtt{MNRS}((G,r),(S_v)_v,(U_{vw})_{vw},(C_v)_v)$ for the decision problem that decides between $M_x = \varnothing$ and $M_x \neq \varnothing$ with complexities
		\begin{align*}
			w_+(x,W) &\leq 2\underset{v \sim \pi}{\E} \left[w_+(x,S_v)\right] + \frac{2}{\varepsilon_x\delta} \max_{vw \in E} w_+(x,U_{vw}) + \frac{1}{\varepsilon_x} \underset{v \sim \pi}{\E} [w_+(x,C_v) | v \in M_x], & \text{if } M_x \neq \varnothing, \\
			w_-(x,W) &= 2\underset{v \sim \pi}{\E} \left[w_-(x,S_v)\right] + \underset{vw \sim \pi^E}{\E} \left[w_-(x,U_{vw})\right] + \underset{v \sim \pi}{\E} [w_-(x,C_v)], & \text{if } M_x = \varnothing.
		\end{align*}
	\end{corollary}
	
	\section{Sparse triangle detection}
	\label{sec:sparse-triangle}
	
	In this section, we consider the sparse triangle detection problem.
	
	\begin{definition}
		Let $H = (V_H,E_H)$ be a graph of constant size. We consider an undirected input graph $G = (V,E)$, accessible through the adjacency matrix model, and we consider the decision problem that decides if it contains $H$ as a subgraph. This is a total boolean function that we define as $\mathtt{Subgraph}^H_V : \{0,1\}^{\binom{V}{2}} \to \{0,1\}$. We denote $\mathtt{Subgraph}^H_n := \mathtt{Subgraph}^H_{[n]}$ as shorthand notation.
	\end{definition}
	
	\begin{definition}
		Let $f : \{0,1\}^n \to \{0,1\}$ be a decision problem. If we restrict the boolean function to inputs with Hamming weight at most $m$, where $1 \leq m \leq n$, we refer to the resulting function as $\mathtt{Sparse}f_m : \{0,1\}^n \supseteq \D \to \{0,1\}$, where $\D = \{x \in \{0,1\}^n : |x| \leq m\}$.
	\end{definition}
	
	For $H$ a triangle, let $\mathtt{Triangle}=\mathtt{Subgraph}^H$. In $\mathtt{SparseTriangle}_{n,m}$, the parameter $m$ is a given upper bound on the number of edges $|E|$.
	
	We immediately find that the sparse triangle detection problem becomes trivial whenever $m < 3$. For higher values of $m$, we have $\mathsf{Q}(\mathtt{SparseTriangle}_{n,m}) \in \Omega(n)$, because of a lower bound to search. We also have an easy upper bound of $O(\min\{n\sqrt{m}, n^{3/2}\})$, because we can either search over all triples of vertices, or learn the entire graph with these complexities.
	
	The prior best known query complexity for the sparse triangle finding problem comes from a combination of three papers. In the regime where $4 \leq m \leq n^{7/6}$, the best known upper bound on the query complexity is $O(n + \sqrt{nm})$~\cite{buhrman2001quantum}. In the regime where $n^{7/6} \leq m \leq n^{3/2}$, the best known upper bound on the query complexity is $\widetilde{O}(nm^{1/14} + n^{1/6}m^{2/3})$~\cite{le2017quantum}. Finally, for $n^{3/2} \leq m \leq n^2$, the best known query complexity is $\widetilde{O}(n^{11/12}m^{1/6})$~\cite{carette2020extended}.
	
	In this section, we use the amortized random walk framework to provide improved algorithms for the sparse triangle detection problem, in \Cref{subsec:sparse-triangle-algo}. We also provide a conditional lower bound in \Cref{subsec:conditional-lower-bound}, suggesting that the current parameter scaling cannot be improved without introducing new ideas.
	
	\subsection{Algorithm construction}
	\label{subsec:sparse-triangle-algo}
	
	In this section, we describe an algorithmic template for solving the triangle detection problem. The complexity of the resulting algorithm depends on a few parameters that, depending on the specific assumptions, can be chosen to optimize its efficiency.
	
	First, we consider the following types of inputs:
	
	\begin{definition}
		\label{def:sparse-triangle-input-types}
		Let $G = (V,E)$ be an undirected graph with $|V|=n$, given by its adjacency matrix. Let $1 \leq x \leq n/2$ and $1 \leq y \leq n/2$. The common neighbors of $v$ and $v'$ form the set $N_v\cap N_{v'}$, and its size is their \emph{codegree}. We consider four types of inputs.
		\begin{enumerate}[nosep]
			\item An input $G$ is triangle-free if there is no triangle in $G$.
			\item An input $G$ is a low-degree input if it contains a triangle $vww'$ with $\deg(v) \leq n/y$.
			\item An input $G$ is a high-degree, high-codegree input if it contains a triangle $vww'$, such that $n/y < \min\{\deg(v),\deg(w),\deg(w')\}$, and $|N_w\cap N_{w'}| > n/x$.
			\item An input $G$ is a high-degree, low-codegree input if it contains a triangle $vww'$, such that $n/y \leq \min\{\deg(v),\deg(w),\deg(w')\}$, and $|N_w\cap N_{w'}| \leq n/x$.
		\end{enumerate}
		For any $1 \leq m \leq \binom{n}{2}$, we additionally say that the inputs are $m$-sparse if they contain at most $m$ edges.
	\end{definition}
	
	We show that we can solve the sparse triangle detection problem using several easier decision problems that act on restricted domains.
	
	\begin{lemma}
		\label{lem:sparse-triangle-color-coding}
		Let $3 \leq m \leq \binom{n}{2}$. For graphs with at most $m$ edges, suppose we can distinguish a triangle-free input from each of the three positive input types in \Cref{def:sparse-triangle-input-types} with high probability using at most
		\begin{enumerate}[nosep]
			\item $Q^{(1)}$ queries in Case~I (low degree),
			\item $Q^{(2)}$ queries in Case~II (high degree and high codegree), and
			\item $Q^{(3)}$ queries in Case~III (high degree and low codegree).
		\end{enumerate}
		Then, $\mathsf{Q}(\mathtt{SparseTriangle}_{n,m}) \in O(Q^{(1)} + Q^{(2)} + Q^{(3)})$.
	\end{lemma}
	
	\begin{proof}
		If $G$ contains a triangle, then it is one of the three positive input types in \Cref{def:sparse-triangle-input-types}. Reduce the error of each routine to a sufficiently small constant, run all three routines, and accept if any accepts. Repeating this procedure a constant number of times gives the claimed bounded-error algorithm.
	\end{proof}
	
	It thus remains to construct the three subroutines required in \Cref{lem:sparse-triangle-color-coding}. We construct these routines separately, in \Cref{subsec:case-1,subsec:case-2,subsec:case-3}, respectively.
	
	In all three approaches, we modify the original input graph $G_0 = (V,E_0)$ in the following way. We make a copy of $V$, call it $W$, where every vertex $v \in V$ is mapped to $w_v \in W$. We then form
	\begin{equation}
		\label{eq:duplicate}
		G = (V \sqcup W,E), \qquad \text{where} \qquad E = \{vw_{v'} : vv' \in E_0\} \cup \{v'w_v : vv' \in E_0\} \cup \{w_vw_{v'} : vv' \in E_0\}.
	\end{equation}
	Then $G$ contains a triangle $vww'$, with $v \in V$ and $w,w' \in W$, if and only if $G_0$ contains a triangle. In fact, every triangle in $G$ projects to a triangle in $G_0$. If $G_0$ is $m$-sparse, then $G$ has at most $2m$ edges between $V$ and $W$, at most $m$ edges within $W$, and no edges within $V$. An adjacency matrix query to $G$ can be simulated using at most one query to $G_0$.
	
	Throughout the constructions below, input type and sparsity promises refer to the original graph $G_0$, whereas neighborhoods and adjacency queries refer to its duplicate $G$. Let $d_u:=|N_u\cap W|$. For every $v\in V$, we have $d_v=d_{w_v}=\deg_{G_0}(v)$ and $\deg_G(v)=d_v$, whereas $\deg_G(w_v)=2d_{w_v}$. For $w,w'\in W$ with $w\ne w'$, let $N_{w,w'}=N_w\cap N_{w'}\cap V$. These are precisely the common neighbors of the two corresponding vertices in $G_0$. Thus $d_u$ and $|N_{w,w'}|$ give the degrees and codegrees used in \Cref{def:sparse-triangle-input-types}.
	
	The next idea is to use proximity to test sets as a proxy for vertex degree. If we take $Y \sim \binom{W}{y}$, then any vertex $u\in V\sqcup W$ is connected to $Y$ with probability $\Omega(1)$ if and only if $d_u=\Omega(n/y)$. Thus, by checking connectivity to a randomly sampled set $Y$, we can estimate whether the corresponding original vertex has high degree without explicitly calculating it.
	
	If $X,Y \subseteq V \sqcup W$, then let $X_Y = \{v \in X : N_v \cap Y \neq \varnothing\}$, i.e., the set of all vertices in $X$ that are adjacent to $Y$. We can upper bound the size of this set as follows:
	
	\begin{lemma}
		\label{lem:high-deg-avg-size}
		Let $G_0=(V,E_0)$ be an $n$-vertex graph with at most $m$ edges, and let $G=(V\sqcup W,E)$ be its duplicate from \eqref{eq:duplicate}. Let $T\in\{V,W\}$, $0\leq x,y\leq n$, and sample $X\sim\binom{T}{x}$ and $Y\sim\binom{W}{y}$ independently. Then, $\E_{Y,X} [|X_Y|] \leq \frac{2xmy}{n^2}$.
	\end{lemma}
	
	\begin{proof}
		Since $\sum_{u\in T}d_u=2|E_0|\leq2m$, we immediately find that
		\begin{equation*}
			\underset{Y,X}{\E} [|X_Y|] \leq \sum_{u \in T}\sum_{w \in N_u\cap W} \underset{X}{\P} [u \in X] \cdot \underset{Y}{\P} [w \in Y] = \frac{x}{n}\frac{y}{n}\sum_{u \in T}d_u \leq \frac{2xmy}{n^2}.\qedhere
		\end{equation*}
	\end{proof}
	
	We now give the three algorithms for the cases in \Cref{def:sparse-triangle-input-types}.
	
	\subsubsection{Case I: search for a low-degree input}
	\label{subsec:case-1}
	
	We start by distinguishing low-degree inputs from triangle-free ones. We first describe the algorithm in broad terms, and give an informal overview of its analysis. We present the construction and analysis more formally afterwards.
	
	The idea is to let $s=\lfloor y/2\rfloor$, sample a set $Y \sim \binom{W}{s}$, and use this set as a proxy for the degree of a vertex $v$, i.e., search for vertices $v \in V$ that are not adjacent to $Y$. Indeed, if $\deg(v) \leq n/y$, then with probability at least $1/2$ over the choice of $Y$, $v$ will not be adjacent to $Y$. The smaller sample preserves this guarantee also when $y=1$, in which case $Y=\varnothing$.
	
	We search over the vertices $v \in V$, which introduces an overhead of $\sqrt{n}$. For every $v \in V$, we first check whether it is connected to $Y$ with cost $O(\sqrt{y})$. If it is not, we run an MNRS walk over vertex sets $B \sim \binom{W}{b}$, where we store the edges between $v$ and $B$ in the database. The expected number of edges to store is $O(b/n \cdot m/n)$, since the average degree is $O(m/n)$ and each neighbor of $v$ belongs to the uniformly sampled set $B$ with probability $b/n$. Thus, the amortized setup cost becomes $O(\sqrt{b(1+bm/n^2)})$. We don't use any amortization for the update cost and simply say that it's $O(1)$.
	
	We mark a vertex set $B$ when it contains two vertices $w,w' \in B$ that together form a triangle with $v$. If $v$ belongs to a triangle, this happens with probability $\Omega((b/n)^2)$. Furthermore, the spectral gap of the Johnson graph is $\Omega(1/b)$. For the checking cost, we check all pairs $ww'$ in $B$ that are also in the neighborhood of $v$, of which there are on average $O(b^2/n^2 \cdot \deg(v)^2)$ over the choice of $B$. The average degree of $v$ is $O(m/n)$, and the probability of passing the test is $O(\exp(-y\deg(v)/(2n)))$. Thus, the squared degree term, weighted by the probability of passing the test, averages to $O((n/y)(m/n))$. Hence, we obtain an amortized checking cost of $O(b/n \cdot \sqrt{n/y \cdot m/n})$.
	
	Plugging all these costs into the expression that describes the cost of the MNRS walk, we obtain a naive cost analysis of
	\begin{equation*}
		Q^{(1)} \in O\left(\sqrt{n}\left(\sqrt{y} + \sqrt{b\left(1+\frac{bm}{n^2}\right)} + \frac{n}{\sqrt{b}} + \frac{n}{b} \cdot \frac{b}{n} \cdot \sqrt{\frac{n}{y} \cdot \frac{m}{n}}\right)\right).
	\end{equation*}
	
	We now define the feasible solution to the adversary bound for Case~I and prove this estimate.
	
	\begin{definition}
		Let $V,W$ be disjoint sets with $|V| = |W| = n$, $1 \leq m \leq \binom{n}{2}$, $1 \leq y \leq n/2$ and $2 \leq b \leq n/2$. Let $s=\lfloor y/2\rfloor$. Let $W^{(1)} = \binom{n}{s} \bigvee_{Y \in \binom{W}{s}} \bigvee_{v \in V} (\lnot(y \bigvee_{w \in Y} \mathtt{Query}_{vw}) \land W_v)$, where
		\begin{enumerate}[nosep]
			\item $W_v = \mathtt{MNRS}(J(W,b), (S_{v,B})_B, (U_{v,(B,B')})_{B,B'}, (C_{v,B})_B)$, where
			\begin{enumerate}[nosep]
				\item $S_{v,B} = b^{-1}\mathtt{SL}_{\{v\} \times B}$.
				\item $U_{v,(B,B')} = b/n^2\mathtt{Learn}_{\{v\} \times B \to \{v\} \times B'}$.
				\item $C_{v,B} = b^2/n^2\bigvee_{ww' \in \binom{N_v \cap B}{2}} \mathtt{Query}_{ww'}$.
			\end{enumerate}
		\end{enumerate}
	\end{definition}
	
	The set $Y$ determines whether to run the walk for $v$. For fixed $v$, the walk $W_v$ itself is independent of $Y$.
	
	\begin{lemma}
		\label{lem:sparse-triangle-case-1}
		Let $V,W$ be disjoint sets with $|V| = |W| = n$, $1 \leq m \leq \binom{n}{2}$, $1 \leq y \leq n/2$ and $2 \leq b \leq n/2$. Let $G_0=(V,E_0)$ be an original input and $G=(V\sqcup W,E)$ its duplicate from \eqref{eq:duplicate}.
		\begin{enumerate}[nosep]
			\item If $G_0$ is $m$-sparse and contains a triangle with a vertex of degree at most $n/y$, then $w_+(G, W^{(1)}) \in O(1)$.
			\item If $G_0$ is $m$-sparse and contains no triangle, then
			\begin{equation*}
				w_-(G, W^{(1)}) \in O\left(ny + \frac{b^2m}{n} + nb + \frac{n^3}{b} + \frac{mn}{y}\right).
			\end{equation*}
		\end{enumerate}
	\end{lemma}
	
	\begin{proof}
		For the first claim, suppose that $G_0$ is a low-degree input. Its duplicate $G$ contains a triangle $\overline{v}\overline{w}\overline{w}'$, with $\overline{v}\in V$ and $\overline{w},\overline{w}'\in W$, such that $\deg(\overline{v}) \leq n/y$. For uniformly sampled $Y \sim \binom{W}{s}$, we observe that
		\begin{equation*}
			\underset{Y}{\P}[N_{\overline{v}} \cap Y = \varnothing] = \frac{\binom{n-\deg(\overline{v})}{s}}{\binom{n}{s}} \geq 1-\frac{\deg(\overline{v})s}{n} \geq \frac12.
		\end{equation*}
		On this event the test for $\overline v$ succeeds and its positive witness size is at most $s/y\leq 1$. Since $W_{\overline v}$ is independent of $Y$, \Cref{prop:conditional-expectation} gives $w_+(G,W^{(1)})\leq 2(1+w_+(G,W_{\overline v}))$.
		
		Every $B$ containing $\overline w$ and $\overline w'$ is marked. Thus the marked fraction of the walk on $J(W,b)$ is $\Omega((b/n)^2)$, and its spectral gap is $\Omega(1/b)$. The positive witness sizes for setup, an update and checking a marked $B$ are $O(1)$, $O(b/n^2)$ and $O(b^2/n^2)$, respectively. By \Cref{cor:MNRS},
		\begin{equation*}
			w_+(G,W_{\overline v})\in O\!\left(1+\frac{n^2}{b}\cdot\frac{b}{n^2}+\frac{n^2}{b^2}\cdot\frac{b^2}{n^2}\right)=O(1).
		\end{equation*}
		
		Now suppose that $G_0$ is $m$-sparse and contains no triangle, so that its duplicate $G$ is triangle-free and $\sum_{v\in V}\deg(v)\leq2m$. We observe that
		\begin{align*}
			w_-(G,W^{(1)}) &\leq \underset{Y}{\E} \left[\sum_{v \in V} \left(\mathbbm{1}_{N_v \cap Y \neq \varnothing} w_-\left(G, \lnot\left(y\bigvee_{w \in Y} \mathtt{Query}_{vw}\right)\right) + \mathbbm{1}_{N_v \cap Y = \varnothing} w_-(G,W_v)\right)\right] \\
			&\leq ny + n \cdot \underset{v,Y}{\E} \left[\mathbbm{1}_{N_v \cap Y = \varnothing}w_-(G,W_v)\right].
		\end{align*}
		For the final term, we again take $v \sim V$, $B \sim \binom{W}{b}$, and $(B,B')$ to be uniformly sampled from all pairs such that $|B \; \Delta \; B'| = 2$. Then, we use \Cref{cor:MNRS} to analyze that
		\begin{align*}
			&n \cdot \underset{v,Y}{\E} \left[\mathbbm{1}_{N_v \cap Y = \varnothing} w_-(G,W_v)\right] \leq 2n \cdot \underset{v,Y,B}{\E} \left[\mathbbm{1}_{N_v \cap Y = \varnothing} w_-(G,S_{v,B})\right] \\
			&\qquad + n \cdot \underset{v,Y,(B,B')}{\E} \left[\mathbbm{1}_{N_v \cap Y = \varnothing} w_-(G,U_{v,(B,B')})\right] + n \cdot \underset{v,Y,B}{\E} \left[\mathbbm{1}_{N_v \cap Y = \varnothing} w_-(G,C_{v,B})\right].
		\end{align*}
		
		For the setup term, we observe that
		\begin{align*}
			&n \cdot \underset{v,Y,B}{\E} \left[\mathbbm{1}_{N_v \cap Y = \varnothing} w_-(G,S_{v,B})\right] \in O\left(n \cdot \underset{v,Y,B}{\E} \left[\mathbbm{1}_{N_v \cap Y = \varnothing} b \cdot (|N_v \cap B| + 1)\right]\right) \\
			&\qquad \subseteq O\left(n \cdot \underset{v}{\E} \left[\frac{b^2}{n}\deg(v)\right] + nb\right) \subseteq O\left(\frac{b^2m}{n} + nb\right).
		\end{align*}
		
		For the update term, we have
		\begin{equation*}
			n \cdot \underset{v,Y,(B,B')}{\E} \left[\mathbbm{1}_{N_v \cap Y = \varnothing} w_-(G, U_{v,(B,B')})\right] \in O\left(\frac{n^3}{b}\right).
		\end{equation*}
		
		Finally, for the checking term, we have
		\begin{align*}
			&n \cdot \underset{v,Y,B}{\E} \left[\mathbbm{1}_{N_v \cap Y = \varnothing} w_-(G,C_{v,B})\right] \leq \frac{n^3}{b^2} \cdot \underset{v,Y,B}{\E} \left[\mathbbm{1}_{N_v \cap Y = \varnothing}\binom{|N_v \cap B|}{2}\right] \\
			&\qquad \in O\left( \frac{n^3}{b^2} \cdot \underset{v,Y}{\E} \left[\mathbbm{1}_{N_v \cap Y = \varnothing} \cdot \frac{b^2}{n^2} \deg(v)^2\right]\right) \subseteq O\left(n \cdot \underset{v}{\E} \left[\underset{Y}{\P} [N_v \cap Y = \varnothing] \cdot \deg(v)^2\right]\right) \\
			&\qquad \subseteq O\left(n \cdot \underset{v}{\E} \left[\exp\left(-\frac{y\deg(v)}{2n}\right) \cdot \deg(v)^2\right]\right) \subseteq O\left(n \cdot \underset{v}{\E} \left[\frac{n\deg(v)}{y}\right]\right) \subseteq O\left(\frac{n^2}{y} \cdot \frac{m}{n}\right) = O\left(\frac{mn}{y}\right).
		\end{align*}
		In the final line, we used $\P_Y[N_v\cap Y=\varnothing]\leq\exp(-s\deg(v)/n)\leq e\exp(-y\deg(v)/(2n))$, since $s\geq y/2-1$ and $\deg(v)\leq n$, and $t\exp(-t)\in O(1)$ for all $t\geq0$.
	\end{proof}
	
	\subsubsection{Case II: search for an edge of high codegree}
	\label{subsec:case-2}
	
	In Case II, we only need an edge $ww'$ with more than $n/x$ common neighbors in $V$. We do not use the lower bound on the degrees of the triangle vertices.
	
	We start with a simple search over vertices $v \in V$. Since there are more than $n/x$ vertices $v$ completing the same edge to a triangle, this adds a multiplicative overhead of $O(\sqrt{n/(n/x)}) = O(\sqrt{x})$ to the total complexity. For every vertex $v \in V$, we first learn its neighborhood $N_v \cap W$, with a sparse learner. This costs $O(\sqrt{n(\deg(v)+1)})$, which amortizes to $O(\sqrt{n+m})$ as the average degree of $v$ is $O(m/n)$. Then, we do a simple search over the pairs $ww' \in \binom{N_v \cap W}{2}$, of which there are $O(\deg(v)^2)$. Thus, the cost is $O(\deg(v)) \subseteq O(\sqrt{n(\deg(v)+1)})$, and so the cost of this step is always dominated by the previous one. Thus, the final naively analyzed amortized complexity is $O\left(\sqrt{x(n+m)}\right)$.
	
	We formalize this search using the following feasible solution.
	
	\begin{definition}
		Let $V,W$ be disjoint sets with $|V| = |W| = n$, $1 \leq m \leq \binom{n}{2}$, and $1 \leq x \leq n/2$. Define $W^{(2)} = x^{-1} n \bigvee_{v \in V} (n^{-1}\mathtt{SL}_{\{v\} \times W} \circ \bigvee_{ww' \in \binom{N_v \cap W}{2}} \mathtt{Query}_{ww'})$.
	\end{definition}
	
	The unique outcome of $\mathtt{SL}_{\{v\}\times W}$ is the adjacency row of $v$ restricted to $W$. It determines the set $N_v\cap W$ over which we search for an edge. Thus $\circ$ denotes conditional computation as in \Cref{prop:conditional-decision}.
	
	Now, we analyze its complexities.
	
	\begin{lemma}
		\label{lem:sparse-triangle-case-2}
		Let $V,W$ be disjoint sets with $|V| = |W| = n$, $1 \leq m \leq \binom{n}{2}$, and $1 \leq x \leq n/2$. Let $G_0=(V,E_0)$ be an original input and $G=(V\sqcup W,E)$ its duplicate from \eqref{eq:duplicate}.
		\begin{enumerate}[nosep]
			\item If $G_0$ is $m$-sparse and $G$ contains an edge $ww'$ within $W$ with $|N_{w,w'}|>n/x$, then $w_+(G,W^{(2)})\in O(1)$.
			\item If $G_0$ is $m$-sparse and contains no triangle, then $w_-(G, W^{(2)}) \in O(xn + xm)$.
		\end{enumerate}
	\end{lemma}
	
	\begin{proof}
		Fix such an edge $\overline w\overline w'$. For a uniformly random vertex $v\in V$, we have
		\begin{equation*}
			\underset{v}{\P} [v \in N_{\overline{w},\overline{w}'}] = \frac{|N_{\overline{w},\overline{w}'}|}{n} > \frac{1}{x}.
		\end{equation*}
		Thus, we obtain from \Cref{prop:conditional-expectation,prop:conditional-decision} that
		\begin{align*}
			w_+(G,W^{(2)}) &\leq \frac{1}{x} \underset{v}{\P} [v \in N_{\overline{w},\overline{w}'}]^{-1} \underset{v}{\E} \left[2w_+\left(G, \frac1n\mathtt{SL}_{\{v\} \times W}\right) + w_+\left(G, \bigvee_{ww' \in \binom{N_v \cap W}{2}} \mathtt{Query}_{ww'}\right)\middle| v \in N_{\overline{w},\overline{w}'}\right] \\
			&\in O\left(1\right).
		\end{align*}
		
		On the other hand, suppose that $G_0$ is $m$-sparse and contains no triangle, so that $G$ is triangle-free and $\sum_{v\in V}\deg(v)\leq2m$. Then, we observe that for $v \sim V$, again using \Cref{prop:conditional-expectation,prop:conditional-decision}, that
		\begin{align*}
			w_-(G,W^{(2)}) &\in O\left(x \cdot \underset{v}{\E}\left[nw_-(G,\mathtt{SL}_{\{v\} \times W}) + w_-\left(G, \bigvee_{ww' \in \binom{N_v \cap W}{2}} \mathtt{Query}_{ww'}\right)\right]\right) \\
			&\subseteq O\left(x \cdot \underset{v}{\E}\left[n(\deg(v)+1) + \binom{\deg(v)}{2}\right]\right) \subseteq O\left(x \cdot n \cdot \frac{m}{n} + xn\right) = O\left(xn + xm\right).\qedhere
		\end{align*}
	\end{proof}
	
	\subsubsection{Case III: high degree and low codegree}
	\label{subsec:case-3}
	
	We first describe the algorithm for Case~III. In this overview we omit the additive terms arising from the $+1$ in the sparse learning bound. We include them in the analysis below.
	
	On a positive input in Case~III, the duplicate contains a triangle $vww'$ with $v\in V$ and $w,w'\in W$ such that $\min\{d_v,d_w,d_{w'}\}\geq n/y$ and $|N_{w,w'}|\leq n/x$. To test the degrees, we sample $Y,Y'\sim\binom{W}{2y}$ independently. With constant probability, $v$ has a neighbor in $Y$ and both $w$ and $w'$ have a neighbor in $Y'$.
	
	Following Le Gall~\cite{le2014improved}, we choose a uniformly random set $X\in\binom Vq$ with $q=\lfloor x/2\rfloor$. If $|N_{w,w'}|\leq n/x$, then $X$ contains a common neighbor of $w,w'$ with probability at most $q/x\leq1/2$. We need only the vertices of $X$ that have a neighbor in $Y$. Learning this set $X_Y$ costs $O(x\sqrt y)$ queries, and \Cref{lem:high-deg-avg-size} gives $\E|X_Y|=O(xym/n^2)$.
	
	Next, we run an MNRS walk over vertex sets $A \sim \binom{W}{a}$ with $2 \leq a \leq n/2$, where we keep two pieces of information in the data structure. First, for each vertex in $A$, we store whether it has a neighbor in $Y'$. These bits determine $A_{Y'}$. Similarly as before, this can be done with cost $O(a\sqrt{y})$, and the average size of $|A_{Y'}|$ is $O(amy/n^2)$. Next, we store all connections between $X_Y$ and $A_{Y'}$, of which on average there are $O(amx/n^2)$, as each of the at most $2m$ edges between $V$ and $W$ has its endpoints in $A$ and $X$ with probabilities $a/n$ and $q/n\leq x/n$, respectively. Thus, the amortized setup cost satisfies $O(a\sqrt{y} + \sqrt{|X_Y||A_{Y'}||E \cap (X_Y \times A_{Y'})|})$, which becomes $O(a\sqrt{y} + \sqrt{(amy/n^2)(xmy/n^2)(amx/n^2)})$.
	
	Suppose that a step of the walk replaces $u\in A$ by $u'\notin A$. If $u$ has a neighbor in $Y'$, we first unlearn the adjacency bits between $u$ and $X_Y$. We then replace the bit recording whether $u$ has a neighbor in $Y'$ by the corresponding bit for $u'$. If $u'$ has such a neighbor, we learn the adjacency bits between $u'$ and $X_Y$. The two tests for a neighbor in $Y'$ cost $O(\sqrt y)$ queries in total. The expected number of edges from $u$ and $u'$ to $X_Y$ is $O(mx/n^2)$, so the amortized update cost is $O(\sqrt{y}+\sqrt{(xmy/n^2)(mx/n^2)})$.
	
	Let $\ell=|A_{Y'}|$ be the number of vertices of $A$ with a neighbor in $Y'$, and let $L=amy/n^2$. We mark $A$ if $\ell\leq16L$ and there are $w,w'\in A_{Y'}$ that form a triangle with some $v\in V_Y$ and satisfy $N_{w,w'}\cap X_Y=\varnothing$. For a fixed pair of such vertices in $W_{Y'}$, a uniformly random $A$ contains both with probability $\Theta((a/n)^2)$. We show below that when $|W_{Y'}|\leq8my/n$ and $L\geq1$, the size condition reduces this probability by at most a constant factor. The spectral gap of the Johnson graph is $\Omega(1/a)$.
	
	For the checking routine, we search over $v \in V$ for a vertex that is part of a triangle, which adds a multiplicative overhead of $O(\sqrt{n})$. For every vertex $v$, we first check whether it is connected to $Y$, which costs $O(\sqrt{y})$. For those vertices that are, we subsequently do an MNRS walk over vertex sets $B \sim \binom{A_{Y'}}{b}$, where $b=b(\ell)$ may depend on $\ell$. We mark a vertex set $B$ if it contains a pair $w,w'$ that forms a triangle with $v$, and does not form a triangle with any vertex in $X_Y$. As before, the spectral gap of the walk is $\Omega(1/b)$, and the marked fraction is $\Omega((b/\ell)^2)$, if such a pair $w,w'$ exists.
	
	The reciprocal of the marked fraction of the inner walk contributes a factor of order at most $\ell^2/b^2$. The estimate $\E\ell=O(L)$ alone does not give $\E\ell^2=O(L^2)$. Restricting the check to $\ell\leq16L$ lets us bound this contribution directly.
	
	In the data structure, we store the edges between $v$ and $B$. Since the walk is restricted to the vertices of $A$ with a neighbor in $Y'$, we can expect there to be slightly more edges in every loading step than on average, but this is offset by a smaller search space. For the setup step, there are $O((b/\ell) \cdot (am/n^2))$ edges to load in expectation, and so the amortized setup step costs $O(\sqrt{b \cdot (bn^2/(amy)) \cdot (am/n^2)})$. For the update step, we trivially have a cost of $O(1)$, but since we are not optimizing over sparsity, we can now optimize over the number of vertices $v$ for which we do the MNRS walk in the first place to gain a factor $\sqrt{my/n^2}$. Finally, for the checking step, we only check the vertex pairs $ww' \in \binom{B}{2}$, such that $v \in N_{w,w'}$, but at the same time $N_{w,w'} \cap X_Y = \varnothing$. The number of such pairs satisfies $O(b^2/x)$ in expectation, and so the amortized cost of this step is $O(b/\sqrt{x})$.
	
	Thus, the total naive cost analysis becomes
	\begin{align*}
		&O\left(x\sqrt{y} + a\sqrt{y} + \sqrt{\frac{amy}{n^2} \cdot \frac{xmy}{n^2} \cdot \frac{amx}{n^2}} + \frac{n}{\sqrt{a}}\left(\sqrt{y} + \sqrt{\frac{xmy}{n^2} \cdot \frac{mx}{n^2}}\right)\right. \\
		&\qquad \left. + \frac{n}{a} \cdot \sqrt{n}\left(\sqrt{y} + \sqrt{b \cdot \frac{bm}{n^2} \cdot \frac{n^2}{my}} + \frac{\frac{amy}{n^2}}{\sqrt{b}} \cdot \sqrt{\frac{my}{n^2}} + \frac{\frac{amy}{n^2}}{b} \cdot \frac{b}{\sqrt{x}}\right)\right).
	\end{align*}
	
	We proceed by formally defining the feasible solution to the adversary bound for the decision problem considered in this subsection. The construction samples $X \sim \binom{V}{q}$ with $q = \lfloor x/2\rfloor$, and learns the set $X_Y$. Then, we run a random walk over $A \sim \binom{W}{a}$, where we store $A_{Y'}$ and $E \cap (X_Y \times A_{Y'})$. Next, we run a search over $v \in V$, and finally we run a random walk $B \sim \binom{A_{Y'}}{b}$, where we store $E \cap (\{v\} \times B)$. All these pieces of information are stored in the respective database registers, akin to the construction in \Cref{prop:conditional-decision} and \Cref{cor:MNRS}. The details are given below.
	
	\begin{definition}
		Let $V,W$ be disjoint sets with $|V| = |W| = n$, $1 \leq m \leq \binom{n}{2}$, $1 \leq y \leq n/4$, $1 \leq x \leq n/2$, and $2\leq a\leq n/2$. Let $q=\lfloor x/2\rfloor$, $L=amy/n^2$ and, for each $A$, let $\ell=|A_{Y'}|$ and $b=b(\ell)$ when $\ell\geq2$. Define
		\begin{equation*}
			\begin{aligned}
				W^{(3)} &= \binom{n}{2y} \bigvee_{Y' \in \binom{W}{2y}}
				\binom{n}{2y} \bigvee_{Y \in \binom{W}{2y}}
				\binom{n}{q} \bigvee_{X \in \binom{V}{q}} \\
				&\qquad x^{-1}y^{-1/2} \mathtt{Learn}_X\left(v \mapsto \sqrt{y}\bigvee_{w \in Y} \mathtt{Query}_{vw}\right) \circ W_{Y,Y',X_Y},
			\end{aligned}
		\end{equation*}
		where
		\begin{enumerate}[nosep]
			\item $W_{Y,Y',X_Y} = \mathtt{MNRS}(J(W,a), (S_{Y,Y',X_Y,A})_A, (U_{Y,Y',X_Y,(A,A')})_{A,A'}, (C_{Y,Y',X_Y,A})_A)$, where
			\begin{enumerate}[nosep]
				\item $S_{Y,Y',X_Y,A} = a^{-1}y^{-1/2} \mathtt{Learn}_A(w \mapsto \sqrt{y}\bigvee_{v \in Y'} \mathtt{Query}_{vw}) \circ n^4/(axm^2y^2)\mathtt{SL}_{X_Y \times A_{Y'}}$.
				\item For a step from $A$ to $A'$, the update is
				\begin{equation*}
					\begin{aligned}
						U_{Y,Y',X_Y,(A,A')}&=\frac{a}{xmy}\mathtt{SL}^{\dagger}_{X_Y\times(A\setminus A')_{Y'}}\\
						&\quad\circ\frac{a}{n^2\sqrt y}\mathtt{Learn}_{A\to A'}\left(w\mapsto\sqrt y\bigvee_{v\in Y'}\mathtt{Query}_{vw}\right)\\
						&\quad\circ\frac{a}{xmy}\mathtt{SL}_{X_Y\times(A'\setminus A)_{Y'}}.
					\end{aligned}
				\end{equation*}
				\item $C_{Y,Y',X_Y,A} = (\ell\leq16L) \land (a/n)^2\bigvee_{v \in V} \left(\left(\bigvee_{w \in Y} \mathtt{Query}_{vw}\right) \land W_{X_Y,A_{Y'},v}\right)$, where
				\begin{enumerate}[nosep]
					\item $W_{X_Y,A_{Y'},v} = \mathtt{MNRS}(J(A_{Y'},b), (S'_{X_Y,A_{Y'},v,B})_B, (U'_{X_Y,A_{Y'},v,(B,B')})_{B,B'},(C'_{X_Y,A_{Y'},v,B})_B)$, where
					\begin{enumerate}[nosep]
						\item $S'_{X_Y,A_{Y'},v,B} = b^{-1}\mathtt{SL}_{\{v\} \times B}$.
						\item $U'_{X_Y,A_{Y'},v,(B,B')} = b/\ell^2\mathtt{Learn}_{\{v\} \times B \to \{v\} \times B'}$.
						\item $C'_{X_Y,A_{Y'},v,B} = b^2/\ell^2\bigvee_{ww' \in \binom{N_v \cap B}{2} \setminus \bigcup_{v'\in X_Y}\binom{N_{v'}}{2}} \mathtt{Query}_{ww'}$.
					\end{enumerate}
				\end{enumerate}
			\end{enumerate}
		\end{enumerate}
	\end{definition}
	
	For $\ell=|A_{Y'}|<2$, the inner routine rejects without queries. Otherwise, its subset size becomes $\min\{\ell,\max\{2,\lceil b(\ell)\rceil\}\} \in \Theta(b(\ell))$; we suppress this rounding in the notation. If the subset is all of $A_{Y'}$, we perform setup and checking directly, without a walk. Empty learners act trivially. In the inner walk expectations below, branches with $\ell<2$ contribute zero, and direct implementations have no update contribution.
	
	Next, we analyze the complexities of the resulting solution.
	
	\begin{lemma}
		\label{lem:sparse-triangle-case-3}
		Let $V,W$ be disjoint sets with $|V| = |W| = n$, $1 \leq m \leq \binom{n}{2}$, $2\leq a\leq n/2$, $\max\{1,n^2/(am)\} \leq y \leq \min\{n/4,n^2/m\}$ and $1 \leq x \leq n/2$. Let $b : [1,a] \to [1,a/2]$ be a function satisfying $b(\ell)\leq\ell$, such that both $\ell \mapsto b(\ell)^2/\ell$ and $\ell \mapsto \ell^2/b(\ell)$ are increasing functions. Let $L=amy/n^2$ and $b_*=b(L)$. The bounds on $y$ ensure that $1\leq L\leq a$. Let $G_0=(V,E_0)$ be an original input and $G=(V\sqcup W,E)$ its duplicate from \eqref{eq:duplicate}.
		\begin{enumerate}[nosep]
			\item If $G_0$ is $m$-sparse and satisfies the conditions of Case~III, then $w_+(G, W^{(3)}) \in O(1)$.
			\item If $G_0$ is $m$-sparse and contains no triangle, then
			\begin{align*}
				w_-(G, W^{(3)}) &\in O\left(x^2y + a^2y + \frac{a^2x^2m^3y^2}{n^6} + \frac{axm^2y^2}{n^4} + \frac{n^2y}{a} + \frac{x^2m^2y}{an^2} + \frac{xmy}{a} + \frac{n^3y}{a^2}\right. \\
				&\qquad \left. + \frac{n^3b_*^2}{a^2y} + \frac{nmyb_*}{a^2} + \frac{m^3y^3}{n^3b_*} + \frac{m^2y^2}{xn}\right).
			\end{align*}
		\end{enumerate}
	\end{lemma}
	
	\begin{proof}
		First, suppose that $G_0$ is $m$-sparse and satisfies the conditions of Case~III. Its duplicate $G$ contains a triangle $\overline{v}\overline{w}\overline{w}'$, with $\overline{v} \in V$, $\overline{w},\overline{w}' \in W$, $\min\{d_{\overline{v}},d_{\overline{w}},d_{\overline{w}'}\}\geq n/y$, and $|N_{\overline{w},\overline{w}'}| \leq n/x$. Choose $Y,Y'\in\binom{W}{2y}$ and $X\in\binom{V}{q}$ independently and uniformly. Let $\mathcal E$ be the event that $\overline w,\overline w'\in W_{Y'}$, $\overline v\in V_Y$, $N_{\overline w,\overline w'}\cap X_Y=\varnothing$ and $|W_{Y'}|\leq8my/n$. Since $X_Y\subseteq X$, independence gives
		\begin{align*}
			\underset{Y,Y',X}{\P}[\mathcal E]
			&\geq \underset{Y'}{\P}\left[\overline{w},\overline{w}'\in W_{Y'},\ |W_{Y'}|\leq 8my/n\right]
			\underset{Y}{\P}[\overline{v}\in V_Y]
			\underset{X}{\P}[N_{\overline{w},\overline{w}'}\cap X=\varnothing] \\
			&\geq \left(1-\frac{2}{e^2}-\frac12\right)
			\left(1-\frac1{e^2}\right)
			\left(1-\frac{q|N_{\overline{w},\overline{w}'}|}{n}\right)
			\geq \frac12\left(1-\frac{2}{e^2}-\frac12\right)\left(1-\frac1{e^2}\right)\in\Omega(1).
		\end{align*}
		Here every relevant vertex has at least $n/y$ neighbors in $W$, so its probability of missing a uniform $2y$-subset of $W$ is at most $e^{-2}$. By \Cref{lem:high-deg-avg-size}, $\E[|W_{Y'}|]\leq4my/n$, so the size cutoff fails with probability at most $1/2$. Finally, $q\leq x/2$. Thus, we obtain from \Cref{prop:conditional-expectation} that
		\begin{align*}
			w_+(G,W^{(3)})
			&\in O\left(\P[\mathcal E]^{-1}\underset{Y,Y',X}{\E}\!\left[\frac{1}{x\sqrt y}w_+\!\left(G,\mathtt{Learn}_X\!\left(v\mapsto\sqrt y\bigvee_{w\in Y}\mathtt{Query}_{vw}\right)\right)+w_+(G,W_{Y,Y',X_Y})\middle|\mathcal E\right]\right) \\
			&\subseteq O\left(1+\underset{Y,Y',X}{\E}[w_+(G,W_{Y,Y',X_Y})\mid \mathcal E]\right).
		\end{align*}
		Fix $Y,Y',X$ satisfying $\mathcal E$. Choose $A$ uniformly from $\binom Wa$ and condition on $\overline w,\overline w'\in A$. The expected number of additional vertices of $A$ in $W_{Y'}$ is $(a-2)(|W_{Y'}|-2)/(n-2)\leq8L$. By Markov's inequality and $L\geq1$,
		\begin{equation*}
			\P_A[\ell\leq16L\mid\overline w,\overline w'\in A]\geq1-\frac{8L}{16L-2}\geq\frac37.
		\end{equation*}
		Whenever both endpoints belong to $A$ and $\ell\leq16L$, the fixed triangle certifies that $A$ is marked. Hence the marked fraction satisfies $\varepsilon\geq\frac37\,a(a-1)/(n(n-1))=\Omega(a^2/n^2)$.
		We also recall from \Cref{thm:johnson-graph-spectral-gap} that the spectral gap of the MNRS walk is $\Omega(1/a)$. Thus, we obtain from \Cref{cor:MNRS} that
		\begin{align*}
			&\underset{Y,Y',X}{\E} [w_+(G,W_{Y,Y',X_Y})|\mathcal E] \in O\left(\underset{Y,Y',X,A}{\E} \left[w_+(G, S_{Y,Y',X_Y,A})|\mathcal E\right]\right. \\
			&\qquad \left. + \frac{n^2}{a} \underset{Y,Y',X}{\E} \left[\max_{\substack{A,A'\in\binom Wa\\ |A\mathbin{\Delta}A'|=2}} w_+(G,U_{Y,Y',X_Y,(A,A')})\middle|\mathcal E\right] + \frac{n^2}{a^2} \underset{Y,Y',X}{\E}\left[\max_{A\text{ marked}}w_+(G,C_{Y,Y',X_Y,A})\middle|\mathcal E\right]\right).
		\end{align*}
		
		For the setup term, we use \Cref{lem:high-deg-avg-size} to conclude that
		\begin{align*}
			&\underset{Y,Y',X,A}{\E} [w_+(G,(S_{Y,Y',X_Y,A})_A)|\mathcal E] \leq \frac{\underset{Y,Y',X,A}{\E} [w_+(G,(S_{Y,Y',X_Y,A})_A)]}{\underset{Y,Y',X,A}{\P} [\mathcal E]} \\
			&\quad \in O\left(\frac{1}{a\sqrt{y}} \cdot \underset{Y,Y',X,A}{\E} \left[w_+\left(G, \mathtt{Learn}_A\left(w \mapsto \sqrt{y}\bigvee_{v \in Y'} \mathtt{Query}_{vw}\right)\right)\right]\right. \\
			&\qquad \left.+ \frac{n^4}{axm^2y^2} \cdot \underset{Y,Y',X,A}{\E} \left[w_+\left(G, \mathtt{SL}_{X_Y \times A_{Y'}}\right)\right]\right) \subseteq O\left(\frac{1}{a\sqrt{y}} \cdot a\sqrt{y} + \frac{n^4}{axm^2y^2} \cdot \underset{Y,Y',X,A}{\E} \left[|X_Y| \cdot |A_{Y'}|\right]\right) \\
			&\quad \subseteq O\left(1 + \frac{n^4}{axm^2y^2} \cdot \underset{Y,X}{\E}[|X_Y|] \cdot \underset{Y',A}{\E} [|A_{Y'}|]\right) \subseteq O(1).
		\end{align*}
		
		For the update term, we similarly use \Cref{lem:high-deg-avg-size} and $\P[\mathcal E]=\Omega(1)$ to obtain
		\begin{align*}
			&\frac{n^2}{a}\underset{Y,Y',X}{\E}\left[\max_{A,A':|A\,\Delta\,A'|=2}w_+(G,U_{Y,Y',X_Y,(A,A')})\middle|\mathcal E\right] \\
			&\qquad\in O\left(\frac{n^2}{a}\left(\frac{a}{n^2\sqrt y}\cdot 2\sqrt y+\frac{a}{xmy}\underset{Y,X}{\E}[|X_Y|]\right)\right)\subseteq O(1).
		\end{align*}
		
		For the checking term, fix any marked $A$ and a witnessing triangle $\overline v\overline w\overline w'$. Let $\ell=|A_{Y'}|$. The inner walk has marked fraction $\Omega((b/\ell)^2)$ and spectral gap $\Omega(1/b)$, unless $b=\ell$, in which case it is implemented directly. Thus, uniformly over all marked $A$,
		\begin{equation*}
			w_+(G,W_{X_Y,A_{Y'},\overline v})
			\in O\left(\frac1b\cdot b+\frac{\ell^2}{b}\cdot\frac b{\ell^2}
			+\frac{\ell^2}{b^2}\cdot\frac{b^2}{\ell^2}\right)\subseteq O(1).
		\end{equation*}
		Since $\overline v\in V_Y$, OR and AND composition give
		\begin{equation*}
			w_+(G,C_{Y,Y',X_Y,A})
			\leq \frac{a^2}{n^2}\left(1+w_+(G,W_{X_Y,A_{Y'},\overline v})\right)
			\in O(a^2/n^2).
		\end{equation*}
		This bounds the average over marked states required by \Cref{cor:MNRS}, and completes the analysis of positive inputs.
		
		Next, suppose that $G_0$ is $m$-sparse and contains no triangle. Then $G$ is triangle-free, with at most $2m$ edges between $V$ and $W$. Again, let $Y,Y' \sim \binom{W}{2y}$ independently and $X \sim \binom{V}{q}$. Then,
		\begin{align*}
			w_-(G,W^{(3)})
			&\in O\left(\underset{Y,Y',X}{\E}\left[x\sqrt y\,w_-\left(G,\mathtt{Learn}_X\left(v\mapsto\sqrt y\bigvee_{w\in Y}\mathtt{Query}_{vw}\right)\right)+w_-(G,W_{Y,Y',X_Y})\right]\right) \\
			&\subseteq O\left(x^2y+\underset{Y,Y',X}{\E}[w_-(G,W_{Y,Y',X_Y})]\right).
		\end{align*}
		
		For the latter term, we let $A \sim \binom{W}{a}$, and $(A,A')$ a uniform sample of sets $A,A' \in \binom{W}{a}$ for which $|A \; \Delta \; A'| = 2$. Then, we use \Cref{cor:MNRS} to analyze that
		\begin{align*}
			&\underset{Y,Y',X}{\E} [w_-(G, W_{Y,Y',X_Y})] \leq 2\underset{Y,Y',X,A}{\E} [w_-(G,S_{Y,Y',X_Y,A})] \\
			&\qquad + \underset{Y,Y',X,(A,A')}{\E} [w_-(G,U_{Y,Y',X_Y,(A,A')})] + \underset{Y,Y',X,A}{\E} [w_-(G,C_{Y,Y',X_Y,A})].
		\end{align*}
		
		For the setup term, we analyze that
		\begin{align*}
			&\underset{Y,Y',X,A}{\E} [w_-(G,S_{Y,Y',X_Y,A})] \in O\left(\underset{Y,Y',X,A}{\E} \left[a^2y + \frac{axm^2y^2}{n^4}(|E \cap (A_{Y'} \times X_Y)| + 1)\right]\right) \\
			&\qquad \subseteq O\left(a^2y + \frac{axm^2y^2}{n^4} \cdot \left(m \cdot \frac{a}{n} \cdot \frac{x}{n} + 1\right)\right) = O\left(a^2y + \frac{a^2x^2m^3y^2}{n^6} + \frac{axm^2y^2}{n^4}\right).
		\end{align*}
		
		For the update term, we have
		\begin{align*}
			&\underset{Y,Y',X,(A,A')}{\E} [w_-(G,U_{Y,Y',X_Y,(A,A')})] \in O\left(\underset{Y,Y',X,(A,A')}{\E} \left[\frac{n^2}{a} \cdot y + \frac{xmy}{a} \cdot (|E \cap (X_Y \times (A \; \Delta \; A')_{Y'})| + 1)\right]\right) \\
			&\qquad \subseteq O\left(\frac{n^2y}{a} + \frac{xmy}{a} \cdot \left(\underset{X,(A,A')}{\E} [|E \cap (X \times (A \; \Delta \; A'))|] + 1\right)\right) \subseteq O\left(\frac{n^2y}{a} + \frac{xmy}{a} \cdot \left(m \cdot \frac{x}{n} \cdot \frac{1}{n} + 1\right)\right) \\
			&\qquad \subseteq O\left(\frac{n^2y}{a} + \frac{x^2m^2y}{an^2} + \frac{xmy}{a}\right).
		\end{align*}
		
		Finally, for the checking term, we take $v \sim V$, and we find that
		\begin{align*}
			&\underset{Y,Y',X,A}{\E} [w_-(G,C_{Y,Y',X_Y,A})] \leq \underset{Y,Y',X,A}{\E} \left[\mathbbm{1}_{\ell\leq16L} \cdot \frac{n^2}{a^2} \sum_{v \in V} \left(\mathbbm{1}_{v \not\in V_Y}2y + \mathbbm{1}_{v \in V_Y} w_-(G,W_{X_Y,A_{Y'},v})\right)\right] \\
			&\qquad \leq \frac{2n^3y}{a^2} + \frac{n^3}{a^2} \cdot \underset{Y,Y',X,A,v}{\E} \left[\mathbbm{1}_{\ell\leq16L \land v \in V_Y} \cdot w_-(G,W_{X_Y,A_{Y'},v})\right].
		\end{align*}
		For fixed $Y'$ and $A$, let $B$ be uniform in $\binom{A_{Y'}}{b}$ and let $(B,B')$ denote a uniformly random transition of the inner walk. By \Cref{cor:MNRS}, we have
		\begin{align*}
			&\frac{n^3}{a^2} \cdot \underset{Y,Y',X,A,v}{\E} [\mathbbm{1}_{\ell\leq16L \land v \in V_Y} \cdot w_-(G,W_{X_Y,A_{Y'},v})] \leq \frac{n^3}{a^2} \left(2\underset{Y,Y',X,A,v,B}{\E} [\mathbbm{1}_{\ell\leq16L \land v \in V_Y} \cdot w_-(G,S'_{X_Y,A_{Y'},v,B})]\right. \\
			&\qquad \left. + \underset{Y,Y',X,A,v,(B,B')}{\E} \left[\mathbbm{1}_{\ell\leq16L \land v \in V_Y} \cdot w_-(G,U'_{X_Y,A_{Y'},v,(B,B')})\right] \right. \\
			&\qquad \left. + \underset{Y,Y',X,A,v,B}{\E} \left[\mathbbm{1}_{\ell\leq16L \land v \in V_Y} \cdot w_-(G,C'_{X_Y,A_{Y'},v,B})\right]\right).
		\end{align*}
		
		We first record the bounds on $b=b(\ell)$ used for setup and updates. For $2\leq\ell\leq L$, monotonicity gives $b^2/\ell\leq b_*^2/L$ and $\ell^2/b\leq L^2/b_*$, and the first inequality also gives $b\leq b_*$. For $L\leq\ell\leq16L$, the same assumptions give $\sqrt{\ell/L}\leq b/b_*\leq(\ell/L)^2$. Thus throughout the range $2\leq\ell\leq16L$ we have $b=O(b_*)$, $b^2/\ell=O(b_*^2/L)$ and $\ell^2/b=O(L^2/b_*)$. For setup, averaging over $B$ gives
		\begin{align*}
			&\frac{n^3}{a^2} \cdot \underset{Y,Y',X,A,v,B}{\E} [\mathbbm{1}_{\ell\leq16L \land v \in V_Y} \cdot w_-(G,S'_{X_Y,A_{Y'},v,B})] \in O\left(\frac{n^3}{a^2} \cdot \underset{Y,Y',X,A,v,B}{\E} [\mathbbm{1}_{\ell\leq16L \land v \in V_Y} \cdot b(|N_v \cap B| + 1)]\right) \\
			&\qquad \subseteq O\left(\frac{n^3}{a^2} \cdot \underset{Y,Y',X,A,v}{\E} \left[\mathbbm{1}_{\ell\leq16L \land v \in V_Y} \cdot \left(\frac{b^2|N_v \cap A_{Y'}|}{\ell} + b\right)\right]\right) \\
			&\qquad \subseteq O\left(\frac{n^3}{a^2} \left(\frac{b_*^2}{L} \cdot \underset{v,A}{\E} [|N_v \cap A|] + b_*\underset{v,Y}{\P} [v \in V_Y]\right)\right) \\
			&\qquad \subseteq O\left(\frac{n^3}{a^2} \left(\frac{b_*^2n^2}{amy} \cdot \frac{am}{n^2} + b_* \cdot \frac{my}{n^2}\right)\right) = O\left(\frac{n^3b_*^2}{a^2y} + \frac{nmyb_*}{a^2}\right).
		\end{align*}
		
		For the update term we use $\ell^2/b=O(L^2/b_*)$ to obtain
		\begin{align*}
			&\frac{n^3}{a^2} \cdot \underset{Y,Y',X,A,v,(B,B')}{\E} \left[\mathbbm{1}_{\ell\leq16L \land v \in V_Y} \cdot w_-(G,U'_{X_Y,A_{Y'},v,(B,B')}) \right] \\
			&\qquad \in O\left(\frac{n^3}{a^2} \cdot \frac{L^2}{b_*} \cdot \underset{v,Y}{\P} [v \in V_Y]\right) \subseteq O\left(\frac{m^2y^2}{nb_*} \cdot \frac{my}{n^2}\right) = O\left(\frac{m^3y^3}{n^3b_*}\right).
		\end{align*}
		
		For the checking term, fix $Y,w,w'$ and let $S=(N_{w,w'})_Y$. Choose $X$ uniformly from $\binom Vq$ and $v$ independently and uniformly from $V$. If $v\in S$ and $X\cap S=\varnothing$, then $v$ is the unique element of $S$ in $X\cup\{v\}$. Thus $X\cup\{v\}$ determines both $v$ and $X$. Counting the possible unions gives
		\begin{equation*}
			\P_{X,v}[v\in S,\ X\cap S=\varnothing]
			\leq \frac{\binom n{q+1}}{n\binom nq}
			=\frac{n-q}{n(q+1)}\leq\frac1{q+1}=O(1/x),
		\end{equation*}
		since $q=\lfloor x/2\rfloor$. This bound also holds after averaging over $Y$. Conditional on $Y',A$, a fixed pair in $A_{Y'}$ belongs to $B$ with probability $b(b-1)/(\ell(\ell-1))\leq b^2/\ell^2$. This cancels the factor $\ell^2/b^2$ in the checking cost. Since $(Y',A,B)$ is independent of $(Y,X,v)$, we obtain
		\begin{align*}
			&\frac{n^3}{a^2}\underset{Y,Y',X,A,v,B}{\E}\left[\mathbbm{1}_{\ell\leq16L\land v\in V_Y} \cdot w_-(G,C'_{X_Y,A_{Y'},v,B})\right] \\
			&\qquad \in O\left(\frac{n^3}{a^2} \underset{Y,Y',X,v,A,B}{\E}\left[\mathbbm{1}_{v\in V_Y} \cdot \mathbbm{1}_{\ell\leq16L} \cdot \frac{\ell^2}{b^2} \cdot \left|\binom{N_v \cap B}{2} \setminus \bigcup_{v'\in X_Y}\binom{N_{v'}}{2}\right|\right]\right) \\
			&\qquad \subseteq O\left(\frac{n^3}{a^2} \underset{Y,Y',X,v,A,B}{\E}\left[\mathbbm{1}_{v\in V_Y} \cdot \mathbbm{1}_{\ell\leq16L} \cdot \frac{\ell^2}{b^2} \cdot \sum_{ww' \in \binom{W}{2}} \mathbbm{1}_{ww' \in \binom{B}{2}} \mathbbm{1}_{v \in (N_{w,w'})_Y \land X \cap (N_{w,w'})_Y = \varnothing}\right]\right) \\
			&\qquad \subseteq O\left(\frac{n^3}{a^2} \sum_{ww' \in \binom{W}{2}} \underset{Y',A}{\E}\left[\mathbbm{1}_{\ell\leq16L} \cdot \mathbbm{1}_{ww' \in \binom{A_{Y'}}{2}}\right] \cdot \underset{Y,X,v}{\E} \left[\mathbbm{1}_{v \in (N_{w,w'})_Y \land X \cap (N_{w,w'})_Y = \varnothing}\right]\right) \\
			&\qquad \subseteq O\left(\frac{n^3}{a^2} \cdot L^2 \cdot \frac1x\right) = O\left(\frac{m^2y^2}{xn}\right).\qedhere
		\end{align*}
	\end{proof}
	
	\subsubsection{Parameter optimization}
	
	Finally, we compile all the components developed in the previous subsections into a big feasible solution.
	
	\begin{theorem}
		\label{thm:sparse-triangle-algorithm-template}
		Let $3 \leq m \leq \binom{n}{2}$, $2\leq a\leq n/2$, $\max\{1,n^2/(am)\} \leq y \leq \min\{n/4,n^2/m\}$, $1 \leq x \leq n/2$, and $2 \leq b_1 \leq n/2$. Let $b : [1,a] \to [1,a/2]$ be a continuous function that satisfies $b(\ell) \leq \ell$, and $\ell^2/b(\ell)$ and $b(\ell)^2/\ell$ are increasing as a function of $\ell \in [1,a]$. Let $b_* = b(amy/n^2)$. Then, $\mathsf{Q}(\mathtt{SparseTriangle}_{n,m}) \in O(\sqrt{C_1^2 + C_2^2 + C_3^2})$, where
		\begin{align*}
			C_1^2 &\in O\left(ny + \frac{b_1^2m}{n} + nb_1 + \frac{n^3}{b_1} + \frac{mn}{y}\right), \\
			C_2^2 &\in O\left(xn + xm\right), \\
			C_3^2 &\in O\left(x^2y + a^2y + \frac{a^2x^2m^3y^2}{n^6} + \frac{axm^2y^2}{n^4} + \frac{n^2y}{a} + \frac{x^2m^2y}{an^2} + \frac{xmy}{a} + \frac{n^3y}{a^2}\right. \\
			&\qquad \left. + \frac{n^3b_*^2}{a^2y} + \frac{nmyb_*}{a^2} + \frac{m^3y^3}{n^3b_*} + \frac{m^2y^2}{xn}\right).
		\end{align*}
	\end{theorem}
	
	\begin{proof}
		By \Cref{lem:sparse-triangle-color-coding}, it suffices to distinguish each of the three positive input types from triangle-free inputs. The required feasible solutions are given in \Cref{lem:sparse-triangle-case-1,lem:sparse-triangle-case-2,lem:sparse-triangle-case-3}, respectively. Each query to the duplicate costs at most one query to the original graph.
	\end{proof}
	
	Now that we have developed a generic template for a sparse triangle finding algorithm in the previous section, we can tune the parameters to optimize the resulting complexity at any given sparsity $n \leq m \leq n^2$. This allows us to prove the main result in this subsection.
	
	\begin{theorem}
		\label{thm:sparse-complexities}
		If $n \leq m \leq n^{17/11}$, then we have that $\mathsf{Q}(\mathtt{SparseTriangle}_{n,m}) \in O(n^{5/6}m^{1/6})$. Similarly, if $n^{17/11} \leq m \leq n^{17/10}$, then $\mathsf{Q}(\mathtt{SparseTriangle}_{n,m}) \in  O(m^{12/17})$.
	\end{theorem}
	
	\begin{proof}
		For $n \leq m \leq 8n$, the $O(n)$-query algorithm of~\cite{buhrman2001quantum} suffices, so assume $m > 8n$. We round subset sizes to integers and handle cases of bounded size directly. We take $b_1 = n^{4/3}/m^{1/3}$, and $b(\ell) = \min\{a/2,\ell^{4/5}\}$. Next, in the regime where $n \leq m \leq n^{17/11}$, we take $y = (m/n)^{2/3}$, $a = n^{17/12}/m^{5/12}$, and $x = \max\{1,m^3/n^4\}$. In the regime where $n^{17/11} \leq m \leq n^{17/10}$, we take $y = n/m^{7/17}$, $x = n/m^{4/17}$, $a = n/m^{5/34}$. The statement follows from plugging these parameter choices into \Cref{thm:sparse-triangle-algorithm-template}.
	\end{proof}
	
	Finally, we can now merge our new results together with the results obtained by Buhrman et al.~\cite{buhrman2001quantum}, and Carette, Lauri\`ere and Magniez~\cite{carette2020extended}, to obtain the current best known upper bounds on the query complexity for the sparse triangle detection problem.
	
	\begin{corollary}
		\label{cor:sparse-triangle-results}
		Let $3 \leq m \leq \binom{n}{2}$. Then, we have the following upper bound on the query complexity for sparse triangle detection:
		\begin{equation*}
			\mathsf{Q}(\mathtt{SparseTriangle}_{n,m}) \in \begin{cases}
				O(n), & \text{if } m \leq n, \\
				O(n^{5/6}m^{1/6}), & \text{if } n \leq m \leq n^{17/11}, \\
				O(m^{12/17}), & \text{if } n^{17/11} \leq m \leq n^{17/10}, \\
				O(n^{11/12}m^{1/6}), & \text{if } n^{17/10} \leq m \leq \binom{n}{2}.
			\end{cases}
		\end{equation*}
	\end{corollary}
	
	\begin{proof}
		The first regime follows from \cite{buhrman2001quantum}, and the middle two are proved in \Cref{thm:sparse-complexities}. For the last regime, use the construction of Case III with the degree tests and size cutoff omitted, so that $X_Y=X$ and $A_{Y'}=A$. Sample $|X|=\lfloor x/2\rfloor$. Case II handles any triangle edge with more than $n/x$ common neighbors, since its proof does not use the degree condition. Otherwise, fix a triangle $vww'$ with $v\in V$ and $w,w'\in W$. Since $|N_{w,w'}|\leq n/x$, a union bound gives $\P[X\cap N_{w,w'}\ne\varnothing]\leq |X|/x\leq 1/2$.
		
		In the remaining branch, the outer walk on $J(W,a)$ stores the edges in $X\times A$, with setup $\mathtt{SL}_{X\times A}/(ax)$ and update $\frac{a}{n^2x}\mathtt{SL}_{X\times A\to X\times A'}$. Its checking routine is $(a/n)^2\bigvee_{v\in V}W_{X,A,v}$, with the same inner walk and scalings $1/b$, $b/a^2$, $b^2/a^2$ as above. The preceding analysis gives positive cost $O(1)$ and, including Case II, negative cost
		\begin{equation*}
			O\left(x(n+m)+\frac{a^2x^2m}{n^2}+ax
			+\frac{x^2m}{a}+\frac{n^2x}{a}
			+\frac{nb^2m}{a^2}+\frac{n^3b}{a^2}
			+\frac{n^3}{b}+\frac{n^3}{x}\right).
		\end{equation*}
		Here the last term follows from the same estimate for avoiding $N_{ww'}$. Taking $a=n^{3/4}$ and $x=b=n^{7/6}/m^{1/3}$ makes every term $O(n^{11/6}m^{1/3})$ for $n^{17/10}\leq m\leq\binom n2$, proving the stated bound.
	\end{proof}
	
	\subsection{Conditional lower bounds}
	\label{subsec:conditional-lower-bound}
	
	Recall that in $\UniformDegreeTriangle_{n,m}$ the graph has at most $m$ edges and, for some $d$, every vertex has degree between $d/2$ and $d$. Carette, Lauri\`ere and Magniez proved the following upper bounds.
	
	\begin{theorem}[{\cite[Theorem~6]{carette2020extended}}]\label{thm:CLMUniformDegree}
		Let $m,n \in \mathbb{N}$ such that $n \leq m \leq \binom{n}{2}$. Then,
		\begin{equation*}
			\Q(\UniformDegreeTriangle_{n,m}) \in \begin{cases}
				\widetilde{O}(n^{5/6}m^{1/6}), & \text{if } n \leq m \leq n^{8/5}, \\
				\widetilde{O}(m/\sqrt{n}), & \text{if } n^{8/5} \leq m \leq n^{17/10}, \\
				\widetilde{O}(n^{11/12}m^{1/6}), & \text{if } n^{17/10} \leq m \leq \binom{n}{2}.
			\end{cases}
		\end{equation*}
	\end{theorem}
	
	To transfer a lower bound from graphs with uniform degrees to general sparse graphs, we may increase the number of vertices by adding isolated vertices.
	
	\begin{lemma}\label{lem:paddingIsolatedVertices}
		For $r\leq n$ and $s\leq m$ in the respective domains, we have $\Q(\SparseTriangle_{n,m})\geq\Q(\UniformDegreeTriangle_{r,s})$.
	\end{lemma}
	\begin{proof}
		Given any instance $H$ of $\UniformDegreeTriangle_{r,s}$, add $n-r$ isolated vertices. The resulting graph has at most $s\leq m$ edges and contains a triangle if and only if $H$ does. An adjacency query involving an added vertex returns zero, and any other query takes one query to $H$.
	\end{proof}
	
	\begin{theorem}\label{thm:conditionalLowerBounds}
		Suppose that the upper bounds in \Cref{thm:CLMUniformDegree} are tight up to polylogarithmic factors. Then the upper bounds in \Cref{cor:sparse-triangle-results} are tight up to polylogarithmic factors for all $n\leq m\leq\binom n2$.
	\end{theorem}
	\begin{proof}
		For $n\leq m\leq n^{17/11}$ and $n^{17/10}\leq m\leq\binom n2$, the bounds in \Cref{thm:CLMUniformDegree} and \Cref{cor:sparse-triangle-results} agree up to polylogarithmic factors. Since every instance of $\UniformDegreeTriangle_{n,m}$ is also an instance of $\SparseTriangle_{n,m}$, the assumed lower bounds apply directly.
		
		For $n^{17/11}\leq m\leq n^{17/10}$, let $r=\lfloor m^{10/17}\rfloor$ and $s=\lfloor r^{17/10}\rfloor$. Then $r\leq n$ and $s\leq m$. By \Cref{lem:paddingIsolatedVertices} and the assumed lower bound for graphs on $r$ vertices with uniform degrees and at most $s$ edges,
		\begin{equation*}
			\Q(\SparseTriangle_{n,m})\geq\Q(\UniformDegreeTriangle_{r,s})
			=\widetilde\Omega(s/\sqrt r)=\widetilde\Omega(r^{6/5})=\widetilde\Omega(m^{12/17}).
		\end{equation*}
		Under the hypothesis of \Cref{thm:intro-conditional-triangle}, the same reduction gives $\Omega(r^{6/5})=\Omega(m^{12/17})$ without any polylogarithmic loss.
	\end{proof}
	
	\section{Dense \texorpdfstring{$k$}{k}-clique detection}
	\label{sec:dense-clique}
	
	Let $G=(V,E)$ be an arbitrary graph on $n$ vertices, given by its adjacency matrix. We extend Le Gall's sampling argument for triangle detection~\cite{le2014improved} to $k$-cliques. An edge $cd$ belongs to a triangle if and only if $c$ and $d$ have a common neighbor. More generally, $cd$ belongs to a $K_k$ if and only if $G[N_c\cap N_d]$ contains a $K_{k-2}$. We use a random sample to bound the number of such $(k-2)$-cliques that we need to consider before querying $cd$.
	
	\begin{theorem}
		\label{thm:dense-clique}
		For every fixed $k\geq 4$, we have
		\begin{equation*}
			\Q(\Clique_n^k)\in\widetilde O(n^{\alpha_k}),\qquad
			\alpha_k=
			\begin{cases}
				10/7,& k=4,\\
				110/71,& k=5,\\
				6(k-1)^2/\Delta_k,& k\geq6,
			\end{cases}
			\qquad \Delta_k=3k^2-3k+2.
		\end{equation*}
	\end{theorem}
	
	For large fixed $k$, our exponent and the exponent of Lee, Magniez and Santha~\cite{lee2012learning} satisfy
	\begin{equation*}
		\alpha_k=2-\frac2k-\frac{4}{3k^2}+O(k^{-3}),\qquad
		\gamma_k=2-\frac2k-\frac{2}{k^3}+O(k^{-4}).
	\end{equation*}
	Thus the saving over $2-2/k$ increases from order $1/k^3$ to order $1/k^2$. We first explain how the sample reduces the cost of checking whether a vertex index sequence is marked. We then analyze the two walks and choose their parameters.
	
	\subsection{Overview of the algorithm}
	\label{subsec:dense-clique-overview}
	
	Choose a uniformly random $r_X$-subset $X$ of $V$. The first walk searches for a $K_k$ containing a vertex of $X$. To see how the sample helps the second walk, suppose that no $K_k$ contains a vertex of $X$. Fix a $K_k$ with vertex set $R\cup\{c,d\}$, where $|R|=k-2$. Then $R$ is the unique $(k-2)$-clique among the common neighbors of $c,d$ in $X\cup R$. Indeed, any other such clique would contain a vertex of $X$ and would form a $K_k$ with $c,d$.
	
	We can check uniqueness without querying $cd$. Let $\mathcal T_X$ be the set of ordered tuples $(a_1,\ldots,a_{k-2},c,d)$ of distinct vertices such that $R=\{a_1,\ldots,a_{k-2}\}$ satisfies
	\begin{equation}
		\label{eq:clique-uniqueness}
		R\cap X=\varnothing
		\quad\text{and}\quad
		R\text{ is the unique }(k-2)\text{-clique in }G[(X\cup R)\cap N_c\cap N_d].
	\end{equation}
	The second walk searches for a tuple in $\mathcal T_X$ with $cd\in E$.
	
	\begin{lemma}
		\label{lem:clique-split}
		For every $k\geq3$ and every $X$, the graph $G$ contains a $K_k$ if and only if some $K_k$ contains a vertex of $X$ or there is a tuple $(a_1,\ldots,a_{k-2},c,d)\in\mathcal T_X$ with $cd\in E$.
	\end{lemma}
	\begin{proof}
		If the second condition holds, then $R$ induces a clique and every vertex of $R$ is adjacent to both $c$ and $d$. Since $cd\in E$, the set $R\cup\{c,d\}$ induces a $K_k$. Conversely, suppose that $G$ contains a $K_k$ and no such clique contains a vertex of $X$. Choose any edge $cd$ of a $K_k$. The argument above shows that the remaining vertices satisfy \eqref{eq:clique-uniqueness}.
	\end{proof}
	
	The uniqueness condition also bounds the number of tuples the second walk has to consider. We state the bound for $k\geq3$ so that we can use it for triangles in \Cref{sec:sparse-clique}.
	
	\begin{lemma}[Sampling a unique clique]
		\label{lem:unique-clique-sampling}
		Let $k\geq3$ be fixed and choose $X$ uniformly among the $r_X$-subsets of $V$, where $1\leq r_X\leq n-k+2$. Then
		\begin{equation*}
			\E_X|\mathcal T_X|\leq n(n-1)(k-2)!\,
			\frac{\binom n{r_X+k-2}}{\binom n{r_X}}
			=O\!\left(\frac{n^k}{r_X^{k-2}}\right).
		\end{equation*}
	\end{lemma}
	\begin{proof}
		Fix distinct vertices $c,d$. On the pairs $(X,R)$ satisfying \eqref{eq:clique-uniqueness}, the map $(X,R)\mapsto X\cup R$ is injective. Indeed, the common neighbors of $c,d$ in the union induce a graph with a unique $(k-2)$-clique, which determines $R$. Removing $R$ from the union recovers $X$. Thus there are at most $\binom n{r_X+k-2}$ such pairs. There are $n(n-1)$ choices of $(c,d)$ and $(k-2)!$ orderings of each $R$. Dividing by $\binom n{r_X}$ proves the bound, since the ratio of binomial coefficients is at most $(n/r_X)^{k-2}$.
	\end{proof}
	
	For each $X$ we run both walks. Each stores enough adjacency bits to verify all but one edge of a proposed clique. They search for the last edge among pairs determined by the database. In the second walk, the preceding lemma bounds the expected number of pairs considered in the final search.
	
	The second walk uses three vertex sets $A,B,C$ of sizes $r_A,r_B,r_C$, respectively. We choose $r_X\leq r_A\leq r_B\leq r_C\leq n$ and $r_Xr_C=\Theta(r_A^2)$. This balances the cost of learning all adjacencies between $X$ and the largest set $C$ with that of learning the graph induced by $A$. The first walk uses the same parameters.
	
	At each level we walk on a Johnson graph $J(U,r)$. Its vertices are the $r$-subsets of $U$, and a step replaces one element of the current subset. We round the sample sizes to integers and choose the constant factors so that $r\leq |U|/2$ and the subset can contain all vertices or positions required at that level. For bounded $n$ we may query the whole graph.
	
	\paragraph{Case 1. A $K_k$ contains a vertex of $X$.}
	Let $a\in X$ and denote the other vertices of the proposed clique by $b_1,\ldots,b_{k-2},d$. We seek a $(k-1)$-clique on $\{a,b_1,\ldots,b_{k-2}\}$ together with the edges from $d$ to $a,b_1,\ldots,b_{k-3}$. We leave the edge $b_{k-2}d$ for the final search.
	
	The first two levels are walks on $J(V,r_A)$. Under their stationary distribution, $A_1$ and $A_2$ are independent, uniformly random $r_A$-subsets of $V$. Given $A_1,A_2$, the third level is a walk on $J((X\times A_2)\sqcup(A_1\times A_2),\ell')$, where $\ell'=\Theta(r_A^3/r_B)$. Let $\mathcal P$ be the set of $\ell'$ sampled positions. The disjoint union has $(r_X+r_A)r_A=\Theta(r_A^2)$ positions. It distinguishes the two copies of a position when its first vertex belongs to both $X$ and $A_1$.
	
	For sets $P,Q$, let $G[P,Q]$ denote the adjacency bits between $P$ and $Q$. We represent the induced subgraph $G[P]$ by the adjacency bits within $P$. Let $x$ be the adjacency matrix of $G$. For the vertex index sequence $\overline v=(A_1,A_2,\mathcal P)$, the database is $D_x^{\overline v} =\bigl(G[A_1],G[X,A_1],(x_e)_{e\in\mathcal P}\bigr)$. Setup uses $O(r_A^2)$ queries. Replacing a vertex of $A_1$ changes its adjacencies within $A_1$ and to $X$, as well as its sampled row in $A_1\times A_2$. This row contains $\ell'/(r_X+r_A)$ sampled positions on average. Replacing a vertex of $A_2$ changes the corresponding column in each of the two sets of positions. Together these columns contain $\ell'/r_A$ sampled positions on average. A step of the third walk uses at most two queries to unlearn the old adjacency bit and learn the new one.
	
	As in \Cref{sec:amortized-quantum-walk}, a prefix is marked if it extends to a marked vertex index sequence of full length. Here $(A_1,A_2,\mathcal P)$ is marked if some $K_k$ as above satisfies all three of the following conditions. The set $A_1$ contains $b_1,\ldots,b_{k-2}$, the set $A_2$ contains $d$, and $\mathcal P$ contains $(a,d)$ from $X\times A_2$ and $(b_i,d)$ from $A_1\times A_2$ for every $1\leq i\leq k-3$. For a fixed such clique, the probabilities of these events, each conditioned on the preceding events, are
	\begin{equation}
		\label{eq:sample-fractions}
		\eta_1=\frac{(r_A)_{k-2}}{(n)_{k-2}},\qquad
		\eta_2=\frac{r_A}{n},\qquad
		\eta_3=\frac{(\ell')_{k-2}}{((r_X+r_A)r_A)_{k-2}},\qquad
		q_i=\prod_{j=1}^i\eta_j,
	\end{equation}
	where $(z)_j=z(z-1)\cdots(z-j+1)$. At any marked prefix of length $i-1$, fix a $K_k$ satisfying the first $i-1$ conditions. The probability that the next set satisfies the $i$th condition for this clique is $\eta_i$. Thus the marked fraction at level $i$ is at least $\eta_i$.
	
	The database determines a list $\mathcal L_X(\overline v)$ of candidate pairs $(b,d)\in A_1\times A_2$. Include $(b,d)$ if some $a\in X$ and $b_1,\ldots,b_{k-3}\in A_1$ satisfy the following conditions. All $k$ vertices are distinct, and $\{a,b_1,\ldots,b_{k-3},b\}$ induces a $(k-1)$-clique. The positions $(a,d)$ and $(b_i,d)$ for $1\leq i\leq k-3$ belong to $\mathcal P$ as above, and their adjacency bits are all one. The list contains at most $r_A^2$ pairs. Grover search therefore finds a pair with $x_{bd}=1$, if one exists, using $O(r_A)$ queries.
	
	\paragraph{Case 2. No $K_k$ contains a vertex of $X$.}
	Under this assumption, \Cref{lem:clique-split} shows that it suffices to find a tuple $(a_1,\ldots,a_{k-2},c,d)\in\mathcal T_X$ with $cd\in E$. At the first three levels, $A,B,C$ are sampled independently and uniformly from the subsets of $V$ of sizes $r_A,r_B,r_C$, respectively. We want $R=\{a_1,\ldots,a_{k-2}\}\subseteq A$, $c\in B$, and $d\in C$. The sets $A,B,C$ may overlap. The vertices of the tuple must be distinct.
	
	Given $A,B,C$, the last two levels sample $\mathcal P_B$ and $\mathcal P_C$ independently and uniformly from the $\ell$-subsets of $A\times B$ and $A\times C$, respectively, where $\ell=\Theta(r_A^2)$. The distribution of the sampled positions is independent of $G$. We store the adjacency bit at every sampled position, including those with value zero. For the vertex index sequence $\overline v=(A,B,C,\mathcal P_B,\mathcal P_C)$, the database is
	\begin{equation}
		\label{eq:clique-database}
		D_x^{\overline v}=\bigl(G[X],G[X,A],G[X,B],G[X,C],G[A],
		(x_e)_{e\in\mathcal P_B},(x_e)_{e\in\mathcal P_C}\bigr).
	\end{equation}
	The entries of $G[A]$ determine whether $R$ induces a clique. If $\mathcal P_B$ contains $R\times\{c\}$ and $\mathcal P_C$ contains $R\times\{d\}$, the stored bits tell us whether $R\subseteq N_c\cap N_d$. The remaining entries let us check \eqref{eq:clique-uniqueness}. The number of adjacency bits stored in the database, and hence the setup cost in the dense algorithm, is at most
	\begin{equation}
		\label{eq:clique-setup}
		S=r_X^2+r_X(r_A+r_B+r_C)+r_A^2+2\ell=\Theta(r_A^2).
	\end{equation}
	
	\paragraph{Updating the database.}
	When $u\in A$ is replaced by $u'$, we unlearn the adjacency bits from $u$ to $X$ and to $A\setminus\{u\}$ and learn the corresponding bits for $u'$. In $\mathcal P_B$ and $\mathcal P_C$, we replace each position $(u,v)$ by $(u',v)$ and update its adjacency bit. Replacing a vertex of $B$ or $C$ requires updating its adjacencies to $X$ and the sampled entries of the corresponding column. Replacing a vertex gives a bijection between the sets of positions before and after the update. It therefore maps a uniformly random $\ell$-subset to a uniformly random $\ell$-subset. A step of the walk on $\mathcal P_B$ or $\mathcal P_C$ replaces a single position.
	
	\begin{lemma}[Mean number of positions affected by an update]
		\label{lem:clique-updates}
		Fix a step that replaces one vertex in $A$, $B$ or $C$. In the dense algorithm, let $U_A,U_B,U_C$ bound the expected numbers of adjacency bits to learn in the respective updates, where the expectation is over $\mathcal P_B$ and $\mathcal P_C$. We may take
		\begin{equation}
			\label{eq:clique-updates}
			U_A=r_X+r_A+2\ell/r_A,\qquad
			U_B=r_X+\ell/r_B,\qquad U_C=r_X+\ell/r_C.
		\end{equation}
		The same bounds hold for the number of adjacency bits to unlearn.
	\end{lemma}
	\begin{proof}
		Each position of $A\times B$ is sampled with probability $\ell/(r_A r_B)$. Thus a fixed row of $\mathcal P_B$ contains $\ell/r_A$ positions on average, and a fixed column contains $\ell/r_B$. The corresponding means for $\mathcal P_C$ are $\ell/r_A$ and $\ell/r_C$. An update of $A$ changes one row in each sample, as well as at most $r_X+r_A$ bits in $G[X,A]$ and $G[A]$. An update of $B$ or $C$ changes one column of the corresponding sample and $r_X$ bits in $G[X,B]$ or $G[X,C]$, respectively.
	\end{proof}
	
	Since $\ell=\Theta(r_A^2)$, $r_Xr_C=\Theta(r_A^2)$ and $r_B\leq r_C$, the dense setup and update bounds satisfy
	\begin{equation*}
		S=\Theta(r_A^2),\qquad U_A=\Theta(r_A),\qquad
		U_B=\Theta(r_A^2/r_B),\qquad U_C=\Theta(r_A^2/r_C).
	\end{equation*}
	We justify averaging over $\mathcal P_B,\mathcal P_C$ in \Cref{subsec:dense-clique-analysis}.
	
	\paragraph{Marked vertex index sequences.}
	The sequence $\overline v$ is marked if some tuple $(a_1,\ldots,a_{k-2},c,d)\in\mathcal T_X$ with $cd\in E$ satisfies
	\begin{equation*}
		R\subseteq A,\qquad c\in B,\qquad d\in C,\qquad
		R\times\{c\}\subseteq\mathcal P_B,\qquad
		R\times\{d\}\subseteq\mathcal P_C.
	\end{equation*}
	For each marked prefix of length $i-1$, fix a tuple in $\mathcal T_X$ with $cd\in E$ satisfying the first $i-1$ conditions. Let $\varepsilon_i$ be the probability that the next set satisfies the $i$th condition for this tuple. The marked fraction at level $i$ is at least $\varepsilon_i$, where
	\begin{equation}
		\label{eq:clique-fractions}
		\begin{gathered}
			\varepsilon_1=\frac{(r_A)_{k-2}}{(n)_{k-2}},\qquad
			\varepsilon_2=\frac{r_B}n,\qquad \varepsilon_3=\frac{r_C}n,\\
			\varepsilon_4=\frac{(\ell)_{k-2}}{(r_A r_B)_{k-2}},\qquad
			\varepsilon_5=\frac{(\ell)_{k-2}}{(r_A r_C)_{k-2}},\qquad
			p_i=\prod_{j=1}^i\varepsilon_j.
		\end{gathered}
	\end{equation}
	
	\paragraph{Checking whether $\overline v$ is marked.}
	For each $(c,d)\in B\times C$ with $c\ne d$, the database in \eqref{eq:clique-database} identifies the common neighbors of $c,d$ in $X$. We look for a set $R\subseteq A\setminus X$ of size $k-2$ disjoint from $\{c,d\}$ such that $R\times\{c\}\subseteq\mathcal P_B$, $R\times\{d\}\subseteq\mathcal P_C$, and all the corresponding adjacency bits are one. For such an $R$, the common neighbors of $c,d$ in $X\cup R$ are precisely $(X\cap N_c\cap N_d)\cup R$. The database contains $G[X]$, $G[X,A]$ and $G[A]$, so we can check \eqref{eq:clique-uniqueness} without further queries.
	
	Let $\mathcal L_X(\overline v)$ contain each pair $(c,d)$ for which such a set $R$ exists. The uniqueness condition concerns only the common neighbors of $c,d$ in $X\cup R$. Since $X\cup R$ depends on $R$, different choices of $R$ can give the same pair $(c,d)$. We list each pair only once. Constructing the list uses no further queries. It remains to search the list for a pair with $x_{cd}=1$.
	
	\begin{lemma}[Average number of candidate pairs]
		\label{lem:clique-candidates}
		For every fixed $X$, let $\overline v$ be a vertex index sequence of length five drawn from the stationary distribution. Then $\E_{\overline v}[|\mathcal L_X(\overline v)|\mid X]\leq p_5|\mathcal T_X|$. Consequently, $\E_{X,\overline v}|\mathcal L_X(\overline v)|=O(p_5 n^k/r_X^{k-2})$.
	\end{lemma}
	\begin{proof}
		Each listed pair occurs as the last two entries of at least one tuple in $\mathcal T_X$ satisfying the five inclusion conditions. For a fixed tuple in $\mathcal T_X$, the probability that all five conditions hold is exactly $p_5$ by \eqref{eq:clique-fractions}. Summing these probabilities counts every listed pair at least once. Averaging over $X$ and applying \Cref{lem:unique-clique-sampling} proves the second bound.
	\end{proof}
	
	\subsection{Analysis of the algorithm}
	\label{subsec:dense-clique-analysis}
	
	We first derive the query bound for arbitrary choices of the sample sizes satisfying the conditions in \Cref{subsec:dense-clique-overview}. We will show that the bound for the walk in Case 2 also applies to the walk in Case 1.
	
	\paragraph{The state conversions.}
	Fix $X$. Let $W_X^{(1)}$ and $W_X^{(2)}$ be the feasible solutions to the bidirectional decision adversary bound obtained by applying \Cref{thm:AmortizedNestedQWalk} to Cases 1 and 2, respectively. We describe the state conversions for both walks using the notation of \Cref{sec:amortized-quantum-walk}.
	
	Let $\overline v$ be a vertex index sequence of full length, three in Case 1 and five in Case 2. In both cases $D_x^{\overline v}$ denotes the database and $\mathcal L_X(\overline v)$ the list of candidate pairs that it determines. For a proper prefix $\overline u$, let $\pi^{\overline u}$ be the stationary distribution of the next Johnson graph. The database state for this prefix is $\ket{D_x^{\overline u}} =\sum_w\sqrt{\pi^{\overline u}_w}\ket w\ket{D_x^{\overline u,w}}$. Expanding this identity over the remaining levels expresses the database state as a superposition over all completions of the prefix. Thus a vertex update acts on a superposition over the indices of the remaining walks.
	
	Setup prepares $\ket{D_x^{\overline v}}$ from $\ket0$. For adjacent vertices $w,w'$ of the Johnson graph at prefix $\overline u$, the update converts $\ket{D_x^{\overline u,w}}$ to $\ket{D_x^{\overline u,w'}}$. Checking multiplies $\ket{D_x^{\overline v}}$ by $(-1)^{\mathbbm{1}_{\overline v\in M_x}}$. In either walk, $\overline v\in M_x$ if and only if some pair in $\mathcal L_X(\overline v)$ is an edge of $G$.
	
	\begin{lemma}[Setup and updates]
		\label{lem:dense-loading}
		For each setup or update, let $L$ be the bound below on the expected number of affected positions, up to a constant factor.
		\begin{equation*}
			\begin{array}{c|c|ccc|c}
				&\text{Setup}&\multicolumn{3}{c|}{\text{Vertex updates}}&
				\text{Position updates}\\ \hline
				W_X^{(1)} & r_A^2 & A_1:\ r_A & A_2:\ r_A^2/r_B & &1\\
				W_X^{(2)} & S & A:\ U_A & B:\ U_B & C:\ U_C &1
			\end{array}
		\end{equation*}
		Here $S,U_A,U_B,U_C$ are given in \eqref{eq:clique-setup} and \eqref{eq:clique-updates}. For each operation there is a feasible solution to the bidirectional adversary bound for the corresponding state conversion problem with $w_+=O(1)$ and $w_-=O(L^2)$. These bounds hold for every input and every $X$, uniformly over the vertex index sequences for setup and the transitions for updates.
	\end{lemma}
	\begin{proof}
		For setup, use $\mathtt{Learn}$ from \Cref{sec:prelims} to learn all the adjacency bits in the database. When a single position changes, unlearn the old bit and learn the new one. Both operations use $O(L)$ queries, so both witness sizes are $O(L)$ by \Cref{thm:ZeroErrorFeasibleSolution}.
		
		Fix a transition of a walk on vertex sets. Replacing the vertex induces a bijection between the possible choices of sampled positions before and after the update. This bijection preserves their probabilities. For each fixed choice of the remaining indices, unlearn the adjacency bits at the positions that change, relabel the positions and learn the new bits. By \Cref{thm:ZeroErrorFeasibleSolution}, the number of queries bounds both witness sizes for this conversion. Since the corresponding terms in the two superpositions have equal amplitudes, \Cref{thm:ParallelComposition} bounds both witness sizes for the update by the mean query count over the remaining indices.
		
		In Case 2, \Cref{lem:clique-updates} gives mean query counts $O(U_A)$, $O(U_B)$ and $O(U_C)$ for the three vertex updates. In Case 1, the mean query counts are $O(r_A)$ for $A_1$ and $O(\ell'/r_A)=O(r_A^2/r_B)$ for $A_2$. These bounds hold for every fixed transition, so we can take the maximum over transitions required by \Cref{thm:AmortizedNestedQWalk}. In each case both witness sizes are $O(L)$, and rescaling by $1/L$ as in \Cref{thm:Resize} proves the claim.
	\end{proof}
	
	\begin{lemma}[Checking]
		\label{lem:dense-check}
		For checking, there is a feasible solution with positive witness size $O(1)$ when $\overline v$ is marked and negative witness size $O(|\mathcal L_X(\overline v)|)$ when $\overline v$ is unmarked. On a graph with no $K_k$, the mean negative witness size for fixed $X$ is $O(r_A^2)$ in Case 1 and $O(p_5|\mathcal T_X|)$ in Case 2.
	\end{lemma}
	\begin{proof}
		Condition on the value of the database, which determines $\mathcal L_X(\overline v)$. For a nonempty list, use the OR composition of the solutions $\mathtt{Query}_{cd}$ over $(c,d)\in \mathcal L_X(\overline v)$. By \Cref{thm:var-time-search,thm:decision-to-state-conversion}, the resulting phase has the stated witness bounds. An empty list gives the identity. The database states for distinct values are orthogonal, so \Cref{prop:conditional-computation} combines the solutions for all database values. The average bounds follow from $|\mathcal L_X(\overline v)|\leq r_A^2$ in Case 1 and \Cref{lem:clique-candidates} in Case 2.
	\end{proof}
	
	\paragraph{Witness sizes for the two walks.}
	In Case 2, let $\delta_i$ be the spectral gap at level $i$. By \Cref{thm:johnson-graph-spectral-gap}, we have $\delta_1=\Theta(1/r_A)$, $\delta_2=\Theta(1/r_B)$, $\delta_3=\Theta(1/r_C)$ and $\delta_4,\delta_5=\Theta(1/\ell)$. Define
	\begin{equation}
		\label{eq:dense-costs}
		\begin{aligned}
			T_S&=r_A^2,&
			T_A&=\left(\frac n{r_A}\right)^{(k-2)/2}r_A^{3/2},\\
			T_B&=\frac{n^{(k-1)/2}}{r_A^{(k-2)/2}}\frac{r_A^2}{r_B},&
			T_C&=\frac{n^{k/2}}{r_A^{(k-2)/2}\sqrt{r_B}}\frac{r_A^2}{r_C},\\
			T_{\mathcal P_B}&=\frac{n^{k/2}r_B^{(k-3)/2}}{r_A^{k-3}\sqrt{r_C}},&
			T_{\mathcal P_C}&=\frac{n^{k/2}(r_Br_C)^{(k-3)/2}}{r_A^{(3k-8)/2}},\\
			T_{\mathrm{check}}&=\frac{n^{k/2}}{r_X^{(k-2)/2}}.
		\end{aligned}
	\end{equation}
	
	\begin{lemma}
		\label{lem:dense-walk-cost}
		Let $T$ be the sum of the seven terms in \eqref{eq:dense-costs}. Combining the walks gives a feasible solution to the bidirectional decision adversary bound for $\Clique_n^k$ with positive witness size $O(1)$ and negative witness size $O(T^2)$. In particular, $\Q(\Clique_n^k)\in\widetilde O(T)$.
	\end{lemma}
	\begin{proof}
		We first bound the witness sizes of $W_X^{(2)}$. For each update at level $i$, rescale the solution of \Cref{lem:dense-loading} by $p_i\delta_i$. Rescale the checking solution of \Cref{lem:dense-check} by $p_5$. Along every marked prefix the product of the conditional marked fractions through level $i$ is at least $p_i$ by \eqref{eq:clique-fractions}. Thus the factor $1/(p_i\delta_i)$ in the positive witness bound of \Cref{thm:AmortizedNestedQWalk} cancels the rescaling of the update at level $i$. Setup and checking each contribute $O(1)$. This proves $w_+(x,W_X^{(2)})=O(1)$ whenever some tuple in $\mathcal T_X$ has $cd\in E$.
		
		If $G$ contains no $K_k$, every vertex index sequence is unmarked. For fixed $X$, the factor $p_5$ in the bound on the expected number of candidate pairs in \Cref{lem:clique-candidates} cancels the factor $1/p_5$ from rescaling the checking solution. Checking therefore contributes $O(|\mathcal T_X|)$ to the negative witness size. Averaging over $X$ and using \Cref{lem:unique-clique-sampling} gives
		\begin{equation}
			\label{eq:dense-witness}
			\E_X w_-(x,W_X^{(2)})
			=O\!\left(S^2+\frac{U_A^2}{p_1\delta_1}
			+\frac{U_B^2}{p_2\delta_2}+\frac{U_C^2}{p_3\delta_3}
			+\frac1{p_4\delta_4}+\frac1{p_5\delta_5}
			+\frac{n^k}{r_X^{k-2}}\right).
		\end{equation}
		To evaluate the update terms, observe that
		\begin{equation*}
			\begin{aligned}
				p_1&=\Theta((r_A/n)^{k-2}),&
				p_2&=p_1 r_B/n,& p_3&=p_2 r_C/n,\\
				p_4&=\Theta\bigl(p_3(r_A/r_B)^{k-2}\bigr),&
				p_5&=\Theta\bigl(p_4(r_A/r_C)^{k-2}\bigr).
			\end{aligned}
		\end{equation*}
		In \eqref{eq:dense-witness}, an update at level $i$ contributes a term $L^2/(p_i\delta_i)$, where $L$ is the corresponding bound in \Cref{lem:dense-loading}. The five successive values of $L$ are $U_A,U_B,U_C,1,1$. Substituting $p_i$ and $\delta_i$ into $L/\sqrt{p_i\delta_i}$ gives the five update terms in \eqref{eq:dense-costs} up to constant factors. The first and last terms of \eqref{eq:dense-witness} give $T_S$ and $T_{\mathrm{check}}$ in the same way.
		
		For $W_X^{(1)}$, the spectral gaps of the first two walks are $\Theta(1/r_A)$ and the third is $\Theta(1/\ell')$. We rescale as above using the products $q_i$ from \eqref{eq:sample-fractions}. The positive witness size is $O(1)$ whenever a $K_k$ contains a vertex of $X$. On a graph with no $K_k$, we obtain
		\begin{equation*}
			\E_X w_-(x,W_X^{(1)})
			=O\!\left(r_A^4+\frac{r_A^3}{q_1}
			+\frac{r_A}{q_2}\left(\frac{r_A^2}{r_B}\right)^2
			+\frac{\ell'}{q_3}+\frac{r_A^2}{q_3}\right).
		\end{equation*}
		The first three terms sum to $\Theta(T_S^2+T_A^2+T_B^2)$. For the last two terms, substitute $\ell'=\Theta(r_A^3/r_B)$ and $q_3=\Theta((r_A/n)^{k-1}(r_A/r_B)^{k-2})$ to obtain
		\begin{equation*}
			\sqrt{\frac{\ell'}{q_3}}
			=\Theta\!\left(\sqrt{\frac{r_C}n}\,T_{\mathcal P_B}\right),\qquad
			\frac{r_A}{\sqrt{q_3}}
			=\Theta\!\left(\sqrt{\frac{r_B}n}
			\left(\frac{r_A}{r_C}\right)^{(k-3)/2}T_{\mathcal P_C}\right).
		\end{equation*}
		Both multiplicative factors are at most one since $r_A\leq r_C$ and $r_B,r_C\leq n$. Thus $\E_X w_-(x,W_X^{(1)})=O(T^2)$ as well.
		
		\paragraph{Combining the two walks.}
		By \Cref{lem:clique-split}, the OR of the two predicates equals $\Clique_n^k$ for every $X$. Let $W_X=W_X^{(1)}\lor W_X^{(2)}$ be the feasible solution given by \Cref{thm:var-time-search}. On a positive input, for each $X$ at least one predicate is true and the corresponding solution has positive witness size $O(1)$. On a negative input, the two negative witness sizes add. To average over the uniform choice of $X$, take $W=\binom n{r_X}\cdot\bigvee_{X\in\binom V{r_X}} W_X$. By \Cref{prop:conditional-expectation}, the positive witness size is $O(1)$ and the negative witness size is $\E_X w_-(x,W_X)=O(T^2)$. Rescaling by $T$ and applying \Cref{thm:decision-to-state-conversion,thm:state-conversion-complexity} gives the query bound.
	\end{proof}
	
	\paragraph{Choice of parameters.}
	Increasing $r_A$ increases both the setup cost and the probability that $A$ contains a fixed $(k-2)$-clique. Increasing $r_B$ reduces the expected number of sampled positions affected by an update of $B$, but it also reduces the probability that $\mathcal P_B$ contains $R\times\{c\}$. The same tradeoff holds for $C$.
	
	\begin{proof}[Proof of \Cref{thm:dense-clique}]
		We choose the parameters so that $T_S$, $T_C$ and $T_{\mathcal P_C}$ have the same order. To see which other terms can be as large, observe that
		\begin{equation}
			\label{eq:clique-ratios}
			\frac{T_A}{T_S}=\sqrt{\frac{n^{k-2}}{r_A^{k-1}}},\qquad
			\frac{T_B}{T_C}=\frac{r_C}{\sqrt{nr_B}},\qquad
			\frac{T_{\mathcal P_B}}{T_{\mathcal P_C}}
			=\left(\frac{r_A}{r_C}\right)^{(k-2)/2}.
		\end{equation}
		For $k=4,5$ we also balance the checking term with setup. For $k\geq6$ we instead choose $r_C^2=\Theta(nr_B)$, so the updates of $B$ and $C$ have the same order. For $i\in\{X,A,B,C\}$, let $r_i=\Theta(n^{\rho_i})$, where the exponents are given by
		\begin{equation}
			\label{eq:dense-parameters}
			\begin{array}{c|cccc}
				k&\rho_X&\rho_A&\rho_B&\rho_C\\ \hline
				4&4/7&5/7&6/7&6/7\\[2pt]
				5&45/71&55/71&60/71&65/71\\[2pt]
				k\geq6&
				\dfrac{3k^2-8k+4}{\Delta_k}&
				\dfrac{3(k-1)^2}{\Delta_k}&
				\dfrac{3k^2-5k+2}{\Delta_k}&
				\dfrac{3k^2-4k+2}{\Delta_k}
			\end{array}
		\end{equation}
		These exponents satisfy $0<\rho_X\leq \rho_A\leq \rho_B\leq \rho_C<1$ and $\rho_X+\rho_C=2\rho_A$. Moreover, $\rho_A\geq(k-2)/(k-1)$ and $2\rho_C\leq1+\rho_B$, so all three ratios in \eqref{eq:clique-ratios} are $O(1)$. Substituting in \eqref{eq:dense-costs} gives $T_S,T_C,T_{\mathcal P_C}=\Theta(n^{2\rho_A})$, where $2\rho_A=\alpha_k$. The exponent of $T_{\mathrm{check}}$ equals $\alpha_k$ for $k=4,5$. For $k\geq6$ it is smaller by $(k^2-6k+4)/(2\Delta_k)$. The theorem now follows from \Cref{lem:dense-walk-cost}.
	\end{proof}
	
	\section{Sparse \texorpdfstring{$k$}{k}-clique detection}
	\label{sec:sparse-clique}
	
	Suppose that $G$ has at most $m$ edges. We use this information twice. First, we use sparse learning to reduce the setup and update costs of the walks in \Cref{sec:dense-clique}. Second, we use degree information to reduce the number of vertices on which we run these walks. A clique containing a vertex of small degree can be found by searching its neighborhood for a $K_{k-1}$. If all vertices of a fixed clique have large degree, we construct a smaller graph that contains the clique with constant probability.
	
	Recall that $\Delta_k=3k^2-3k+2$ and $\Delta'_k=k^2(k-2)-4$. Define $\mu_0=\frac{k+2}{k+1}$ and $\mu_1=\frac{3k^2-8k-8}{2k^2-7k-2}$. For $n^{\mu_0}\leq m\leq n^2$, applying the walks with sparse learning directly to the input graph uses $\widetilde O(C_k(n,m))$ queries, where
	\begin{equation}
		\label{eq:direct-clique-bound}
		C_k(n,m)=
		\begin{cases}
			n^{1-\frac{2(k-2)(k-3)}{\Delta'_k}}\,
			m^{\frac12-\frac{2(2k-5)}{\Delta'_k}},
			& n^{\mu_0}\leq m\leq n^{\min\{\mu_1,2\}},\\[4pt]
			n^{1-\frac{6(k-3)}{\Delta_k}}\,
			m^{\frac12-\frac8{\Delta_k}},
			& k\geq6,\quad n^{\mu_1}\leq m\leq n^2.
		\end{cases}
	\end{equation}
	For $k=4,5$ we have $\mu_1>2$, so only the first line applies. We allow $m$ up to $n^2$ to include the unrestricted case.
	
	To state the improvement from preprocessing, let $\alpha_3=5/4$ and use the exponents $\alpha_j$ from \Cref{thm:dense-clique} for $j\geq4$. As in \Cref{subsec:intro-sparse-cliques}, let
	\begin{equation*}
		(a_k,b_k)=
		\begin{cases}
			\left(1-\dfrac{2(k-2)(k-3)}{\Delta'_k},
			\dfrac12-\dfrac{2(2k-5)}{\Delta'_k}\right),&4\leq k\leq11,\\[5pt]
			\left(1-\dfrac{6(k-3)}{\Delta_k},
			\dfrac12-\dfrac8{\Delta_k}\right),&k\geq12.
		\end{cases}
	\end{equation*}
	For a degree threshold $d$, let $h=m/d$. The graph on which we run the sparse walks after preprocessing has $\widetilde O(h)$ vertices. For our choice of $d$, the exponents above satisfy $C_k(h,m)=h^{a_k}m^{b_k}$. We verify this identity in \Cref{subsec:sparse-clique-analysis}. Define
	\begin{equation}
		\label{eq:sparse-clique-exponents}
		\tau_k=\frac{a_k+b_k-1/2}{a_k+\alpha_{k-1}-1/2},\qquad
		\sigma_k=\frac12+\left(\alpha_{k-1}-\frac12\right)\tau_k,\qquad
		\kappa_k=\frac1{1-\tau_k}.
	\end{equation}
	
	\begin{theorem}
		\label{thm:sparse-clique}
		Fix $k\geq4$. Let $\Clique^k_{n,m}$ denote $k$-clique detection on $n$-vertex graphs with at most $m$ edges. For $n\geq k$ and $\binom k2\leq m\leq\binom n2$, we have
		\begin{equation*}
			\Q(\Clique^k_{n,m})\in
			\begin{cases}
				\widetilde O\bigl(n+n^{1/2+1/k}m^{1/2-1/k}+m^{\sigma_k}\bigr),
				&m\leq n^{\kappa_k},\\
				\widetilde O\bigl(C_k(n,m)\bigr),&m\geq n^{\kappa_k}.
			\end{cases}
		\end{equation*}
		For $k\geq12$, this simplifies to $\widetilde O\bigl(n+\min\{m^{\sigma_k},n^{a_k}m^{b_k}\}\bigr)$. The implicit constants may depend on $k$. If $n<k$ or $m<\binom k2$, we can reject without querying the graph.
	\end{theorem}
	
	For $4\leq k\leq11$, let $\lambda_k=(1/2+1/k)/(\sigma_k-1/2+1/k)$. In the range where we use preprocessing, the bound is $\widetilde O(n)$ up to $m=n$, $\widetilde O(n^{1/2+1/k}m^{1/2-1/k})$ from $n$ to $n^{\lambda_k}$, and $\widetilde O(m^{\sigma_k})$ from $n^{\lambda_k}$ to $n^{\kappa_k}$. At the last threshold the two algorithms give the same bound. We will show that $\kappa_k\geq\mu_0$, so the second line of the theorem always lies in the domain of $C_k$.
	
	For large fixed $k$,
	\begin{equation*}
		\sigma_k=\frac{11}{10}-\frac{26}{25k}+O(k^{-2}),\qquad
		\tau_k=\frac25-\frac4{25k}+O(k^{-2}),\qquad
		\kappa_k=\frac53-\frac4{9k}+O(k^{-2}).
	\end{equation*}
	For $m=\Theta(n^\mu)$ with $1\leq\mu\leq2$, the limiting exponent is therefore $\min\{11\mu/10,1+\mu/2\}$, as in \eqref{eq:intro-clique-large-k}. For $1\leq\mu<5/3$, the saving over the better of the Childs--Kothari and Lee--Magniez--Santha bounds tends to $1-3\mu/5$. In particular, it tends to $2/5$ at $\mu=1$ and to $1/10$ at $\mu=3/2$. For each fixed $5/3\leq\mu<2$, the saving is $1/k+O(k^{-2})$. At $\mu=2$, the comparison in \Cref{sec:dense-clique} gives a saving of $4/(3k^2)+O(k^{-3})$.
	
	\subsection{Overview of the algorithm}
	\label{subsec:sparse-clique-overview}
	
	\paragraph{Sparse learning.}
	We keep the walks and the databases of \Cref{sec:dense-clique}. For setup and vertex updates we replace $\mathtt{Learn}$ by $\mathtt{SL}$ from \Cref{thm:sparse-learning}. Let $I$ be the multiset of positions whose adjacency bits we learn or unlearn, and let $z_I$ count the ones among these bits, with multiplicity. The positive and negative witness sizes are $O(|I|)$ and $O(1+z_I)$, respectively.
	
	Let $L$ be the dense bound for the operation in \Cref{lem:dense-loading}. For a fixed vertex update, averaging over the sampled positions gives $\E|I|=O(L)$. This suffices for the positive witness bound. The edge density alone does not bound the fraction of ones for a fixed transition, since the degrees of the two vertices involved may be much larger than the average degree. We therefore also average over $X$, the prefix and the transition. Under these choices all pairs of distinct vertices have the same expected multiplicity, so $\E z_I=O(mL/n^2)$. For setup the same estimate follows by averaging over $X$ and the full vertex index sequence. Rescaling by $1/L$ thus gives positive witness size $O(1)$ for every setup or update and mean negative witness size $O(L+mL^2/n^2)$.
	
	We choose the parameters so that $mr_X/n^2=\Omega(1)$. Since $L=\Omega(r_X)$ for setup and every vertex update, the mean negative witness size is $O(mL^2/n^2)$. Thus in Case 2 the amortized setup cost is $O((\sqrt m/n)S)$ and the amortized cost of updating $i\in\{A,B,C\}$ is $O((\sqrt m/n)U_i)$. The same factor applies to setup and vertex updates in Case 1. Updating one position still uses $O(1)$ queries, and checking still searches the same list of candidate pairs.
	
	In the notation of \eqref{eq:dense-costs}, the resulting query bound is
	\begin{equation}
		\label{eq:sparse-walk-cost}
		\widetilde O\!\left(
		\frac{\sqrt m}{n}(T_S+T_A+T_B+T_C)
		+T_{\mathcal P_B}+T_{\mathcal P_C}+T_{\mathrm{check}}\right).
	\end{equation}
	Optimizing the sample sizes gives $C_k(n,m)$ in \eqref{eq:direct-clique-bound}. We use this bound both on the input graph and on the smaller graph obtained below.
	
	\paragraph{Degree preprocessing.}
	Choose the degree threshold $d$ so that $1\leq d\leq h=m/d\leq n$. There are at most $2h$ vertices of degree greater than $d$. The first search handles cliques containing a vertex of degree at most $d$. For the other two searches, we construct a set of expected size $O(h)$ that contains any fixed clique of vertices of degree greater than $d$ with constant probability.
	
	We use the following sampling rule twice. From a population of size $N$, choose $\min\{N,\lceil(N/d)\ln(8k)\rceil\}$ elements uniformly without replacement. A fixed set of more than $d$ elements is missed with probability at most $1/(8k)$. Indeed, if we sample the whole population the probability is zero. Otherwise it is at most $(1-d/N)^{(N/d)\ln(8k)}\leq 1/(8k)$.
	
	Use this rule to sample $Y$ from $V$. For any set $U$, let $V_U=\{v\in V:N_v\cap U\ne\varnothing\}$. Fix a $K_k$ with vertex set $K$ such that $\deg(v)>d$ for all $v\in K$. A union bound over the neighborhoods of the $k$ vertices gives the first inequality below. For the expectation bound, each $v$ belongs to $V_Y$ with probability at most $\deg(v)|Y|/n$.
	\begin{equation}
		\label{eq:sparse-clique-retention}
		\P_Y[K\subseteq V_Y]\geq\frac78,\qquad
		\E_Y|V_Y|\leq \frac{|Y|}{n}\sum_{v\in V}\deg(v)
		\leq\frac{2m|Y|}{n}=O(h).
	\end{equation}
	The expectation bound holds for every graph. By Markov's inequality we can choose a constant $c_0\geq1$ so that $\P_Y[|V_Y|>c_0h]\leq1/8$. Thus with probability at least $3/4$, we have both $K\subseteq V_Y$ and $|V_Y|\leq c_0h$. A vertex of $K$ may have few neighbors in $V_Y$ even if it has many neighbors in $G$. This is why we distinguish the last two searches below.
	
	We represent a set $A\subseteq V$ by a list of fixed length. Partition $V$ uniformly at random into $b$ parts whose sizes differ by at most one. In a fixed order on each part, list the first $\lceil c_1\log n\rceil$ vertices belonging to $A$, filling unused entries with distinct added isolated vertices. Each listed vertex of $G$ belongs to $A$ and occurs only once. The list has $b\lceil c_1\log n\rceil=\widetilde O(b)$ entries. If $|A|\leq c_0b$, choosing $c_1$ sufficiently large ensures that the list contains all of $A$ with high probability. The walks can learn one entry at a time.
	
	In the first two searches, we consider each vertex $v$ and powers of two $\hat d$. For each choice, sample each vertex independently with probability $1/\hat d$. Let $D_{v,\hat d}(G)=1$ if the sample contains a neighbor of $v$. We search the neighborhood only when this predicate is true. If $\deg(v)\leq\hat d<2\deg(v)$, this happens with constant probability. For each $\hat d$, the expected number of vertices for which the predicate is true is at most $2m/\hat d$.
	
	\begin{enumerate}
		\item \textbf{A vertex of small degree in $G$.} Search over all $v\in V$ and $\hat d<2d$. Use $\hat d$ parts to represent $N_v$ and search the list for a $K_{k-1}$. Use a single Johnson walk if $\hat d\leq m^{3/10}$ and the nested walks otherwise. This search is independent of $Y$.
		\item \textbf{A vertex of small degree in $G[V_Y]$.} Search over all $v\in V$ and $\hat d\geq d$. Use $\lceil d\rceil$ parts to represent $N_v\cap V_Y$ and search this list for a $K_{k-1}$. Any such clique forms a $K_k$ together with $v$, regardless of whether $v\in V_Y$. Thus we can search over $V$ directly, without first constructing the list for $V_Y$.
		\item \textbf{All clique vertices have large degree in $G[V_Y]$.} Use $\lceil h\rceil$ parts to represent $V_Y$. Apply the sampling rule for $Y$ to the indices of this list. To form $Z$, we learn only the $\widetilde O(h/d)$ entries at the sampled indices, including any added isolated vertices. Using the same partition, learn the entire list for $V_Y\cap V_Z$ and run the walks with sparse learning on this second list.
	\end{enumerate}
	
	In the third case, if the first list contains all of $V_Y$, each vertex of $K$ has more than $d$ neighbors in the list. The sample $Z$ therefore contains a neighbor of every vertex of $K$ with probability at least $7/8$. Since $V_Y\cap V_Z\subseteq V_Y$, every part has room for all its vertices in the intersection whenever it has room for all its vertices in $V_Y$.
	
	To determine whether $v\in V_Y\cap V_Z$, we search for a $z\in Z$ such that $zv\in E$ and $v\in V_Y$. We first check whether $zv\in E$, which requires at most one query, and check membership in $V_Y$ only if the edge is present. The sum of the degrees of the sampled vertices therefore bounds the number of membership checks. Each such check is an OR of $|Y|=O(n/d)$ adjacency bits.
	
	\paragraph{Choosing the degree threshold.}
	The neighborhood searches contribute a term $\sqrt m\,d^{\alpha_{k-1}-1/2}$, while the last walk costs $\widetilde O(C_k(m/d,m))$. In the applicable range, $C_k(m/d,m)=m^{a_k+b_k}d^{-a_k}$. Balancing the two terms gives
	\begin{equation*}
		d=m^{\tau_k},\qquad h=m^{1-\tau_k},\qquad
		\sqrt m\,d^{\alpha_{k-1}-1/2}=C_k(h,m)=m^{\sigma_k}.
	\end{equation*}
	In particular, $m=h^{\kappa_k}$. The condition $h\leq n$ explains the transition at $m=n^{\kappa_k}$ in \Cref{thm:sparse-clique}. The change in $(a_k,b_k)$ at $k=12$ occurs when $\kappa_k$ crosses $\mu_1$. We verify both range conditions in the proof of the theorem.
	
	\subsection{Analysis of the algorithm}
	\label{subsec:sparse-clique-analysis}
	
	\paragraph{Sparse learning.}
	We first justify \eqref{eq:sparse-walk-cost}. The graph is fixed throughout the averaging argument. Randomness comes from $X$, from the stationary distributions of the walks, and from their transitions.
	
	\begin{lemma}[Average number of present edges]
		\label{lem:clique-edge-average}
		Let $I$ be a random multiset of ordered positions in $V\times V$ whose distribution is independent of the input and invariant under every permutation of $V$. Let $z_I$ count the positions at which the adjacency bit is one, with multiplicity. Then
		\begin{equation*}
			\E z_I=\frac{2|E|}{n(n-1)}
			\E\bigl|\{(u,v)\in I:u\ne v\}\bigr|
			=O\!\left(\frac m{n^2}\E|I|\right).
		\end{equation*}
	\end{lemma}
	\begin{proof}
		Every ordered pair of distinct vertices has the same expected multiplicity. The adjacency bit is one for exactly $2|E|$ of these pairs and zero on the diagonal. Summing their expected multiplicities proves the claim.
	\end{proof}
	
	\begin{lemma}
		\label{lem:sparse-loading}
		Suppose $mr_X/n^2=\Omega(1)$. For setup and each vertex update in \Cref{lem:dense-loading}, there is a feasible solution to the bidirectional adversary bound for the corresponding state conversion problem with positive witness size $O(1)$ and mean negative witness size $O(mL^2/n^2)$. The positive bound holds for every input, every $X$ and every vertex index sequence or transition. For each fixed input, the mean is over $X$ and the stationary distribution of the vertex index sequence for setup or of the prefix and transition for an update. Consequently, the two walks solve $\Clique^k_{n,m}$ within the query bound \eqref{eq:sparse-walk-cost}.
	\end{lemma}
	\begin{proof}
		Fix $X$. For setup, fix a vertex index sequence of full length. For an update, fix a prefix $\overline u$ and a transition from $w$ to $w'$ in the next Johnson graph. First fix the indices of all remaining walks. Let $I$ be the multiset of positions whose adjacency bits we unlearn or learn, with distinct labels for repeated positions.
		
		Use $\mathtt{SL}$ for setup and $\mathtt{SL}_{\mathcal I\to\mathcal J}$ for an update from a set of labeled positions $\mathcal I$ to $\mathcal J$. By \Cref{thm:sparse-learning,prop:inversion,thm:sequential-composition}, the positive and negative witness sizes are $O(|I|)$ and $O(1+z_I)$, respectively. If $I$ is empty, use the identity.
		
		Let $\E_{\rm inner}$ denote expectation over the indices of the remaining walks, sampled successively from their stationary distributions given $(\overline u,w)$. The bijections in \Cref{lem:dense-loading} map this distribution to the corresponding distribution given $(\overline u,w')$. By \Cref{thm:ParallelComposition}, we may therefore average both witness sizes over these indices. Since $\E_{\rm inner}|I|=O(L)$ for every fixed prefix and transition, rescaling by $1/L$ gives $w_+=O(1)$ and $w_-=O\bigl(L(1+\E_{\rm inner}z_I)\bigr)$. For setup, $|I|=O(L)$ holds for each vertex index sequence, so no such averaging is needed.
		
		Now average over $X$ and the vertex index sequence or the prefix and transition. The joint distribution of these choices, including the vertices removed and added in an update, is invariant under every permutation of $V$. Thus \Cref{lem:clique-edge-average} gives $\E w_-=O\!\left(L+\frac{m}{n^2}L^2\right) =O\!\left(\frac{m}{n^2}L^2\right)$. The last equality uses $L=\Omega(r_X)$, which follows from $r_Xr_C=\Theta(r_A^2)$ and $r_B\leq r_C$ in both walks.
		
		Rescale the solutions for updates and checking as in \Cref{lem:dense-walk-cost}. The positive witness bound holds for every transition, as required by \Cref{thm:AmortizedNestedQWalk}. On a negative input, the theorem averages the negative witness sizes. Hence the contributions of setup and vertex updates to the bound in \eqref{eq:dense-witness} and to the corresponding bound for $W_X^{(1)}$ are multiplied by $m/n^2$. We use the same solutions as in \Cref{sec:dense-clique} for position updates and checking. Combining the two walks and taking square roots gives \eqref{eq:sparse-walk-cost}.
	\end{proof}
	
	\paragraph{Choice of parameters for sparse learning.}
	The two ranges in \eqref{eq:direct-clique-bound} arise from the same balance as in \Cref{sec:dense-clique}. As the number of edges increases, the update of $B$ eventually costs as much as the update of $C$. This happens at $m=n^{\mu_1}$ when $k\geq6$.
	
	\begin{lemma}
		\label{lem:direct-sparse-clique}
		For $n^{\mu_0}\leq m\leq n^2$, the clique walks with sparse learning give a feasible solution to the bidirectional decision adversary bound for $\Clique^k_{n,m}$ with positive witness size $\widetilde O(1)$ and negative witness size $\widetilde O(C_k(n,m)^2)$. In particular, the query complexity is $\widetilde O(C_k(n,m))$.
	\end{lemma}
	\begin{proof}
		Let $m=n^\mu$ and $r_i=\Theta(n^{\rho_i})$ for $i\in\{X,A,B,C\}$. We choose $\rho_X+\rho_C=2\rho_A$ throughout. The ratios in \eqref{eq:clique-ratios} still compare the corresponding terms of \eqref{eq:sparse-walk-cost}, since both terms in each ratio receive the same factor.
		
		\emph{The range $\mu_0\leq\mu\leq\min\{\mu_1,2\}$.} We choose the exponents so that $(\sqrt m/n)T_S$, $(\sqrt m/n)T_C$, $T_{\mathcal P_C}$ and $T_{\mathrm{check}}$ have the same order. This gives
		\begin{equation*}
			\begin{aligned}
				\rho_X&=1+\frac{4(k-3)-(k^2-8)\mu}{\Delta'_k},&
				\rho_A&=1-\frac{(k-2)(k-3)+(2k-5)\mu}{\Delta'_k},\\
				\rho_B&=1-\frac{k^2-4k+8+(k-6)\mu}{\Delta'_k},&
				\rho_C&=1+\frac{(k^2-4k+2)\mu-2k(k-3)}{\Delta'_k}.
			\end{aligned}
		\end{equation*}
		To check the constraints, observe that
		\begin{equation*}
			\bigl(\rho_A-\rho_X,\rho_B-\rho_A,\rho_C-\rho_B,\mu-2+\rho_X\bigr)
			=\frac{(k+1)(\mu-\mu_0)}{\Delta'_k}\bigl(k-3,1,k-4,(k-2)^2\bigr).
		\end{equation*}
		In particular, the sizes are ordered and $mr_X/n^2=\Omega(1)$. The largest exponent $\rho_C$ is increasing in $\mu$ and at $\mu=2$ equals $1-2(k-2)/\Delta'_k<1$. The smallest exponent $\rho_X$ is decreasing and at $\mu=2$ equals $k(k-2)^2/\Delta'_k>0$. Also,
		\begin{equation*}
			\rho_A-\frac{k-2}{k-1}\geq\frac{3k-8}{(k-1)\Delta'_k},\qquad
			2\rho_C-1-\rho_B=\frac{(2k^2-7k-2)(\mu-\mu_1)}{\Delta'_k}\leq0.
		\end{equation*}
		Thus all three ratios in \eqref{eq:clique-ratios} are bounded. Substituting the exponents into \eqref{eq:dense-costs} gives
		\begin{equation*}
			\frac{\sqrt m}{n}T_S,\quad \frac{\sqrt m}{n}T_C,\quad
			T_{\mathcal P_C},\quad T_{\mathrm{check}}
			=\Theta\!\left(\frac{\sqrt m}{n}r_A^2\right)=\Theta(C_k(n,m)).
		\end{equation*}
		
		\emph{The range $\mu_1\leq\mu\leq2$ for $k\geq6$.} At $\mu_1$ we have $2\rho_C=1+\rho_B$. We impose this equality throughout the second range and choose the exponents so that $(\sqrt m/n)T_S$, $(\sqrt m/n)T_B$, $(\sqrt m/n)T_C$ and $T_{\mathcal P_C}$ have the same order. The resulting exponents are
		\begin{equation*}
			\begin{aligned}
				\rho_X&=\frac{3k^2-6k+16-(k+6)\mu}{\Delta_k},&
				\rho_A&=\frac{3k^2-6k+11-4\mu}{\Delta_k},\\
				\rho_B&=\frac{3k^2-9k+10+2(k-2)\mu}{\Delta_k},&
				\rho_C&=\frac{3k^2-6k+6+(k-2)\mu}{\Delta_k}.
			\end{aligned}
		\end{equation*}
		At $\mu=\mu_1$ these coincide with the preceding exponents, and at $\mu=2$ they give the last row of \eqref{eq:dense-parameters}. The ordering, the density constraint $\mu-2+\rho_X\geq0$, and the inequalities $\rho_A\geq(k-2)/(k-1)$ and $2\rho_C\leq1+\rho_B$ are affine in $\mu$. They hold at both endpoints and hence throughout the interval. The same argument applies to the exponent of $n T_{\mathrm{check}}/(\sqrt m\,T_S)$, which is zero at $\mu_1$ and $-(k^2-6k+4)/(2\Delta_k)$ at $2$. Direct substitution gives
		\begin{equation*}
			\frac{\sqrt m}{n}T_S,\quad \frac{\sqrt m}{n}T_B,\quad
			\frac{\sqrt m}{n}T_C,\quad T_{\mathcal P_C}
			=\Theta\!\left(\frac{\sqrt m}{n}r_A^2\right)=\Theta(C_k(n,m)).
		\end{equation*}
		These ranges cover the stated domain since $\mu_1-\mu_0=\Delta'_k/((k+1)(2k^2-7k-2))>0$ and $2-\mu_1=(k^2-6k+4)/(2k^2-7k-2)$. The witness bounds now follow from \Cref{lem:sparse-loading} and the normalization in \Cref{lem:dense-walk-cost}.
	\end{proof}
	
	\paragraph{Averaging witness sizes.}
	In the preprocessing algorithm, the positive witness bound need only hold on a set of samples of constant probability. On a graph with no $K_k$, we bound the negative witness size by averaging over all samples. We recall how OR composition gives these two bounds.
	
	Let $\xi$ range over the possible samples with probabilities $p_\xi>0$. For each $\xi$, let $f_\xi$ be a Boolean function and let $W_\xi$ be a feasible solution to the bidirectional decision adversary bound for $f_\xi$. For $f=\bigvee_\xi f_\xi$, use the feasible solution $W=\bigvee_\xi p_\xi^{-1}\cdot W_\xi$.
	
	If every $f_\xi(x)$ is zero, then \Cref{prop:conditional-expectation} gives
	\begin{equation}
		\label{eq:clique-average-negative}
		w_-(x,W)=\E_\xi w_-(x,W_\xi).
	\end{equation}
	If $B_x$ is any set of positive probability on which $f_\xi(x)=1$, the positive witness bound in \Cref{prop:conditional-expectation} gives
	\begin{equation}
		\label{eq:clique-average-positive}
		w_+(x,W)\leq
		\frac{\E_\xi[w_+(x,W_\xi)\mid \xi\in B_x]}
		{\P_\xi[\xi\in B_x]}.
	\end{equation}
	It suffices to exhibit such a set of constant probability with conditional mean $\widetilde O(1)$. The set $B_x$ is used only in the analysis.
	
	\paragraph{Learning the vertices used by the walks.}
	When a walk adds an index to its current set, it learns the corresponding vertex. When it removes the index, it unlearns that vertex. We first bound both witness sizes for these state conversions for every partition. We then show that, for a small set $A$, a random partition gives a list containing all of $A$ with high probability.
	
	\begin{lemma}
		\label{lem:clique-learn-set}
		Let $\mathcal I$ be a known finite index set of size polynomial in $n$. Each index $i$ specifies a known vertex $v(i)\in V$ and a predicate $f_i$. Suppose the bidirectional decision adversary bound for $f_i$ has a feasible solution with positive witness size $O(1)$ and negative witness size at most $t_i(x)$, where $t_i(x)\geq1$ is defined on every input.
		
		Partition $V$ into $b$ ordered parts. In each part $B$, list the first $\lceil c_1\log n\rceil$ distinct vertices $v(i)\in B$ with $f_i(x)=1$, for a fixed constant $c_1>0$. Fill unused entries with distinct added isolated vertices. Let $t_B(x)=\sum_{i:v(i)\in B}t_i(x)$ and $t(x)=\sum_Bt_B(x)$. Let $a_j(x)$ denote the entry at index $j$ of this list. For any $\lambda>0$ independent of the input, the following state conversion problems have feasible solutions with the indicated bounds on both witness sizes.
		\begin{enumerate}[nosep]
			\item For an index $j$ in part $B$, learning one entry, $\ket j\ket{\perp}\mapsto\ket j\ket{a_j(x)}$, has both witness sizes $\widetilde O(\lambda+t_B(x)/\lambda)$.
			\item Learning the whole list, $\ket{\perp}\mapsto\ket{(a_j(x))_{j=1}^{b\lceil c_1\log n\rceil}}$, has both witness sizes $\widetilde O(b\lambda+t(x)/\lambda)$.
		\end{enumerate}
	\end{lemma}
	\begin{proof}
		For a known $J\subseteq\mathcal I$, let $f_J=\bigvee_{i\in J}f_i$. By \Cref{thm:var-time-search}, OR composition gives a feasible solution for $f_J$ with positive witness size $O(1)$ and negative witness size at most $\sum_{i\in J}t_i(x)$. Rescale this solution by $\lambda$ and apply \Cref{thm:decision-to-state-conversion} to implement the phase of $f_J$. Both witness sizes are bounded by
		\begin{equation*}
			O\!\left(\lambda\,\mathbbm{1}_{f_J(x)=1}
			+\frac{\sum_{i\in J}t_i(x)}{\lambda}\mathbbm{1}_{f_J(x)=0}\right).
		\end{equation*}
		Applying the phase on the $\ket1$ component of $(\ket0+\ket1)/\sqrt2$ and then applying a Hadamard gate recovers the Boolean answer. By \Cref{thm:ParallelComposition}, this costs at most a constant factor in the witness bounds.
		
		To find the first vertex $v(i)\in B$ with $f_i(x)=1$, first evaluate the OR over all indices with $v(i)\in B$. If it is one, bisect $B$ and evaluate the OR for the first half. The answer determines which half contains the first such vertex. Repeat until one vertex remains. Exclude all indices corresponding to this vertex and repeat the search until the list is full or the OR is zero. In the latter case, fill the remaining entries with the added isolated vertices.
		
		Every OR ranges over indices with $v(i)\in B$, so each answer costs $O(\lambda+t_B(x)/\lambda)$ in both witness sizes. We perform $O(\log n)$ searches with $O(\log n)$ steps each. The choice of interval at each step depends only on answers already learned. By \Cref{prop:conditional-computation,thm:sequential-composition}, the total cost for the part is $\widetilde O(\lambda+t_B(x)/\lambda)$. Copy the requested entry to a fresh register and reverse the computation to erase all intermediate data. By \Cref{prop:inversion}, this at most doubles the cost. The inverse state conversion unlearns the entry while retaining its index, with the same witness bounds.
		
		For the whole list, copy all entries of each part and sum the bounds over the parts. This gives $\widetilde O(b\lambda+t(x)/\lambda)$. Excluding all indices corresponding to each vertex found ensures that it occurs at most once, even if several indices $i$ with $f_i(x)=1$ correspond to that vertex.
	\end{proof}
	
	\begin{lemma}
		\label{lem:clique-partition}
		Let $A\subseteq V$ and let $\Pi$ be a uniformly random balanced partition of $V$ into $1\leq b\leq2n$ parts. Then $\E_\Pi\max_{B\in\Pi}|A\cap B|=O(|A|/b+\log n)$. For any fixed $c_0$, if $|A|\leq c_0b$ and $c_1$ is sufficiently large, the list of the first $\lceil c_1\log n\rceil$ members of $A$ in each part contains all of $A$ with probability at least $1-n^{-10}$.
	\end{lemma}
	\begin{proof}
		If $b>n$, each part has at most one vertex. Otherwise, a fixed part $B$ has size at most $2n/b$. Sampling without replacement gives
		\begin{equation*}
			\P[|A\cap B|\geq u]\leq\binom{|A|}{u}(2/b)^u
			\leq\left(\frac{2e|A|}{bu}\right)^u.
		\end{equation*}
		For $u\geq4e|A|/b+C\log n$, the last expression is at most $n^{-12}$ for a sufficiently large $C$. When $|A|\leq c_0b$, choose $c_1$ so that $c_1\log n\geq 4ec_0+C\log n$. A union bound shows that with probability at least $1-n^{-10}$ every part contains at most $\lceil c_1\log n\rceil$ members of $A$. The list then contains all of $A$. Since the maximum is at most $n$, the same tail bound gives the stated expectation.
	\end{proof}
	
	\paragraph{Sampling according to the degree of a vertex.}
	For a given power of two $\hat d$, we search the neighborhood of $v$ only if a random sample contains a neighbor of $v$. The following lemma gives a lower bound on the probability of searching any particular neighborhood of the desired size and an upper bound on the expected number of neighborhoods searched.
	
	\begin{lemma}
		\label{lem:clique-degree-tests}
		Let $\hat d\in\{1,2,4,\ldots,2^{\lceil\log_2 n\rceil}\}$. Form a sample by including each vertex independently with probability $1/\hat d$. Let $D_{v,\hat d}(G)=1$ if and only if the sample contains a neighbor of $v$. If $\deg(v)\leq\hat d<2\deg(v)$, then $\P[D_{v,\hat d}(G)=1]\geq1-e^{-1/2}$. For every $\hat d$,
		\begin{equation*}
			\P[D_{v,\hat d}(G)=1]\leq\min\{1,\deg(v)/\hat d\},\qquad
			\sum_{v\in V}\P[D_{v,\hat d}(G)=1]\leq\min\{n,2m/\hat d\}.
		\end{equation*}
		For a fixed sample, the bidirectional decision adversary bound for $D_{v,\hat d}$ has a feasible solution with positive witness size $O(1)$ and negative witness size $O(n)$.
	\end{lemma}
	\begin{proof}
		If $\deg(v)\leq\hat d<2\deg(v)$, the probability of missing $N_v$ is $(1-1/\hat d)^{\deg(v)}\leq e^{-\deg(v)/\hat d}\leq e^{-1/2}$. The upper bounds follow by a union bound over $N_v$ and the inequality $\sum_v \deg(v)\leq2m$. For a fixed sample, take the OR of $\mathtt{Query}_{uv}$ over the sampled vertices $u$. The witness bounds follow from \Cref{thm:var-time-search}.
	\end{proof}
	
	\paragraph{Clique detection on a list of vertices.}
	In \Cref{sec:dense-clique}, an index identifies a known vertex. In a neighborhood list, learning the vertex at an index also costs queries. We account for this cost separately. For $j\geq4$, let $\beta_j$ be the exponent $\rho_C$ in \eqref{eq:dense-parameters} with $k=j$, and let $\beta_3=3/4$. Thus
	\begin{equation*}
		\beta_4=6/7,\qquad \beta_5=65/71,\qquad
		\beta_j=\frac{3j^2-4j+2}{\Delta_j}\quad(j\geq6).
	\end{equation*}
	If both witness sizes for learning an entry are bounded by $\lambda$, the next lemma gives a query bound of $\widetilde O((n')^{\alpha_j}+\lambda (n')^{\beta_j})$ on a list of length $n'$. We will also need the version in which these witness sizes depend on the input.
	
	\begin{lemma}
		\label{lem:clique-vertex-learning}
		Fix $j\geq3$. Let a list of $n'$ distinct entries represent a graph, where each entry is a vertex of $G$ or an added isolated vertex. Suppose there is a feasible solution to the state conversion problem of learning an entry while retaining its index. Let $w_+(G)$ and $w_-(G)$ bound its positive and negative witness sizes, respectively, uniformly over all indices. Once two vertices are known, assume their adjacency can be determined by at most one query to $G$.
		
		For every scaling parameter $\lambda>0$ independent of the input, the bidirectional decision adversary bound for $K_j$ detection on this graph has a feasible solution $W$ with witness sizes
		\begin{equation}
			\label{eq:clique-vertex-witnesses}
			w_+(G,W)=\widetilde O(1+w_+(G)/\lambda),\qquad
			w_-(G,W)=\widetilde O\bigl((n')^{2\alpha_j}+\lambda (n')^{2\beta_j}w_-(G)\bigr)
		\end{equation}
		on positive and negative inputs, respectively. We may also replace $(\alpha_j,\beta_j)$ by $(2j/(j+1),j/(j+1))$.
	\end{lemma}
	
	\begin{proof}
		Run the walks on list indices and store the vertices at the current indices. When replacing an index, first unlearn the adjacency bits involving the old vertex and then unlearn the vertex itself. Next learn the vertex at the new index and the required adjacency bits. Since each index determines a unique vertex, we can use the inverse state conversion to unlearn it. We combine these state conversions using \Cref{prop:conditional-computation,thm:sequential-composition}.
		
		\emph{A single walk.} We first prove the alternative bound. Use $J([n'],r)$ with $r=\Theta((n')^{j/(j+1)})$, storing the vertices at the current indices and all adjacencies among them. A set is marked if the corresponding vertices contain a $K_j$. The probability of including a fixed $K_j$ gives a lower bound $\varepsilon=\Theta((r/n')^j)$ on the marked fraction. The spectral gap is $\delta=\Theta(1/r)$. The database determines whether the current set is marked. Setup and each update use $O(r^2)$ and $O(r)$ adjacency queries, respectively. By \Cref{thm:ZeroErrorFeasibleSolution,cor:MNRS}, if we rescale the corresponding solutions by $1/r^2$ and $\varepsilon\delta/r$, the adjacency queries contribute $O(1)$ to the positive witness size. Their contribution to the negative witness size is $O\bigl(r^4+r^2/(\varepsilon\delta)\bigr)=O((n')^{4j/(j+1)})$. Learning the vertices for setup and for an update has witness sizes $O(rw_\pm(G))$ and $O(w_\pm(G))$, respectively. Rescale the corresponding solutions by $1/(\lambda r)$ and $\varepsilon\delta/\lambda$. Learning the vertices then contributes $O(w_+(G)/\lambda)$ to the positive witness size. Its contribution to the negative witness size is $O\!\left(\lambda\left(r^2+1/(\varepsilon\delta)\right)w_-(G)\right) =O\bigl(\lambda (n')^{2j/(j+1)}w_-(G)\bigr)$.
		
		\emph{The nested walks for $j\geq4$.} Use \eqref{eq:dense-parameters} with $n=n'$ and $k=j$. The second walk of \Cref{sec:dense-clique} stores the vertices at the indices in $X,A,B,C$. Setup learns at most $r_X+r_A+r_B+r_C\leq4r_C$ vertices. Each vertex update replaces one entry, and a position update requires no new vertices.
		
		We bound the cost of learning vertices at the first three levels. By \eqref{eq:clique-fractions} and the spectral gaps of the Johnson graphs, $p_1\delta_1=\Theta(p_1/r_A)$, $p_2\delta_2=\Theta(p_1/n')$ and $p_3\delta_3=\Theta(p_2/n')$. Since $r_A\leq n'$ and $p_2\leq p_1$, it follows that
		\begin{equation}
			\label{eq:clique-vertex-factors}
			\sum_{i=1}^3\frac1{p_i\delta_i}
			=\Theta\!\left(\frac{n'}{p_2}\right)
			=\Theta\!\left(\frac{(n')^j}{r_A^{j-2}r_B}\right).
		\end{equation}
		By \eqref{eq:dense-costs}, the last expression is of order $(r_C T_C/T_S)^2$. The parameters in \eqref{eq:dense-parameters} give $T_C=\Theta(T_S)$, so the sum is $\Theta(r_C^2)$.
		
		For the state conversions that learn the vertices, rescale the solution for setup by $1/(\lambda r_C)$ and the solution for an update at level $i$ by $p_i\delta_i/\lambda$. By \Cref{thm:AmortizedNestedQWalk}, learning the vertices contributes $O(w_+(G)/\lambda)$ to the positive witness size. Its contribution to the negative witness size is
		\begin{equation*}
			O\!\left(\lambda\left(r_C^2+\sum_{i=1}^3\frac1{p_i\delta_i}\right)w_-(G)\right)
			=O\bigl(\lambda(n')^{2\beta_j}w_-(G)\bigr),
		\end{equation*}
		since $r_C=\Theta((n')^{\beta_j})$. In the first walk, setup learns $O(r_X+r_A)$ vertices. Both vertex updates have spectral gap $\Theta(1/r_A)$, and \eqref{eq:sample-fractions} gives $r_A/q_1=r_A/p_1$ and $r_A/q_2=n'/p_1$. Thus the same bounds hold with $q_i$ in place of $p_i$.
		
		For each input, the list defines a fixed graph on $[n']$. We sample $X$ and the vertex index sequences on this index set. By \Cref{lem:dense-walk-cost}, the state conversions for learning adjacency bits and for checking contribute $O(1)$ to the positive witness size and $O((n')^{2\alpha_j})$ to the mean negative witness size. Combining the two walks and averaging over $X$ gives \eqref{eq:clique-vertex-witnesses}.
		
		\emph{The triangle case.} For $j=3$, take $r_X=\Theta((n')^{1/2})$, $r_A=r_B=r_C=\Theta((n')^{3/4})$ and $\ell=\Theta(r_Xr_A)$. Apply \eqref{eq:clique-uniqueness} with $k=3$ to the graph on $[n']$. A triple $(a,c,d)$ of distinct indices belongs to $\mathcal T_X$ precisely when $a\notin X$ is a common neighbor of $c,d$ and $X$ contains no common neighbor of $c,d$. By \Cref{lem:unique-clique-sampling}, $\E_X|\mathcal T_X|=O((n')^3/r_X)$. We search for a triple in $\mathcal T_X$ with $cd\in E$.
		
		The walk stores the adjacency bits between $X$ and each of $A,B,C$, as well as the bits at positions in $\mathcal P_B$ and $\mathcal P_C$. Since $A$ need only contain $a$, we can omit the adjacency bits within $A$. The products of the lower bounds on the marked fractions are
		\begin{equation*}
			p_1=r_A/n',\quad p_2=(r_A/n')^2,\quad p_3=(r_A/n')^3,\quad
			p_4=p_3\ell/r_A^2,\quad p_5=p_3(\ell/r_A^2)^2.
		\end{equation*}
		Setup learns $O(r_Xr_A+\ell)$ adjacency bits. A vertex update changes $O(r_X+\ell/r_A)=O(r_X)$ positions on average, by the row and column calculation of \Cref{lem:clique-updates}. As in \Cref{lem:dense-loading}, parallel composition over the indices of the remaining walks gives both witness sizes $O(r_X)$ before rescaling. A position update uses $O(1)$ queries. For a fixed triple in $\mathcal T_X$, the probability that $a\in A$, $c\in B$, $d\in C$, $(a,c)\in\mathcal P_B$ and $(a,d)\in\mathcal P_C$ is $p_5$. The mean number of candidate pairs is therefore $O(p_5(n')^3/r_X)$.
		
		The first three spectral gaps have order $1/r_A$ and the last two have order $1/\ell$. After rescaling as in \Cref{lem:dense-walk-cost}, learning the adjacency bits and checking contribute $O(1)$ to the positive witness size. Their contribution to the mean negative witness size is
		\begin{equation*}
			O\!\left((r_Xr_A+\ell)^2
			+r_X^2\sum_{i=1}^3\frac1{p_i\delta_i}
			+\sum_{i=4}^5\frac1{p_i\delta_i}+\frac{(n')^3}{r_X}\right)
			=O((n')^{5/2}).
		\end{equation*}
		Setup learns $O(r_A)$ vertices. The calculation in \eqref{eq:clique-vertex-factors} also holds for $j=3$ and gives $\sum_{i=1}^3 1/(p_i\delta_i)=\Theta((n')^3/r_A^2)=\Theta(r_A^2)$. Learning the vertices therefore contributes $O(w_+(G)/\lambda)$ to the positive witness size and $O(\lambda (n')^{3/2}w_-(G))$ to the negative witness size.
		
		To find a triangle containing a vertex of $X$, use a single walk on $J([n'],r_A)$. Store the vertices of $X$ and of the current set, together with the adjacencies between the two sets. Among pairs in the current set with a common neighbor in $X$, search for an edge. The numbers of adjacency queries are $S=O(r_Xr_A)$, $U=O(r_X)$ and $C=O(r_A)$, with $\varepsilon=\Omega((r_A/n')^2)$ and $\delta=\Theta(1/r_A)$. As in the single walk above, the contributions to the negative witness size from adjacency queries and from learning the vertices are, respectively,
		\begin{equation*}
			O\bigl(S^2+U^2/(\varepsilon\delta)+C^2/\varepsilon\bigr)=O((n')^{5/2}),
			\qquad O\bigl(\lambda(r_A^2+1/(\varepsilon\delta))w_-(G)\bigr)
			=O(\lambda (n')^{3/2}w_-(G)).
		\end{equation*}
		If no triangle contains a vertex of $X$, the other walk detects a triangle by \Cref{lem:clique-split} with $k=3$. Combining the two walks and averaging over $X$ proves \eqref{eq:clique-vertex-witnesses} for $j=3$.
	\end{proof}
	
	\paragraph{The three preprocessing cases.}
	Let $\alpha=\alpha_{k-1}$ and $\beta=\beta_{k-1}$. In the first search we use the single walk of \Cref{lem:clique-vertex-learning} with exponents $(2-2/k,1-1/k)$ for $\hat d\leq m^{3/10}$. For larger $\hat d$ and throughout the second search we use the nested walks with exponents $(\alpha,\beta)$. The case $k=4$ determines the cutoff. As we show below, the contribution of the adjacency queries in the single walk to the query bound is at most $\sqrt m\,(m^{3/10})^{3/2-2/k}$ up to logarithmic factors. For $k=4$ this expression equals $m^{4/5}=m^{\sigma_4}$. We round the numbers of parts up to integers and absorb the logarithmic number of entries per part in $\widetilde O$.
	
	We will use conjunction to bound the cost of a neighborhood search conditional on a predicate $D$. Let $W_D$ and $W_f$ be feasible solutions for $D$ and the neighborhood search predicate $f$, respectively. By negation and \Cref{thm:var-time-search}, the positive witness sizes add for $W_D\land W_f$. On a negative input to $D\land f$, we have
	\begin{equation*}
		w_-(G,W_D\land W_f)\leq
		\begin{cases}
			w_-(G,W_D),&D(G)=0,\\
			w_-(G,W_f),&D(G)=1\text{ and }f(G)=0.
		\end{cases}
	\end{equation*}
	Thus we need to bound the contribution of the neighborhood search only for choices with $D(G)=1$.
	
	In the next three lemmas, $f^{(1)},f_Y^{(2)},f_Y^{(3)}$ denote the Boolean functions computed by the three searches, and $W^{(1)},W_Y^{(2)},W_Y^{(3)}$ denote the corresponding feasible solutions to the bidirectional decision adversary bound. The first search is independent of $Y$. For the last two, fix any $Y$ of the size specified in \Cref{subsec:sparse-clique-overview}. We take the OR over the choices of samples and partitions of positive probability, rescaling each solution by the reciprocal of the probability of its choice as in \eqref{eq:clique-average-negative} and \eqref{eq:clique-average-positive}. In the first two searches we also take the OR over $v$ and $\hat d$.
	
	\begin{lemma}[A vertex of small degree in $G$]
		\label{lem:clique-first-case}
		If $f^{(1)}(G)=1$, then $G$ contains a $K_k$. If some $K_k$ has a vertex of degree at most $d$, then $f^{(1)}(G)=1$ and $w_+(G,W^{(1)})=\widetilde O(1)$. On every graph with no $K_k$,
		\begin{equation}
			\label{eq:clique-first-negative}
			w_-(G,W^{(1)})=\widetilde O\!\left(
			n^2+n^{1+2/k}m^{1-2/k}+m^{19/10-6/(5k)}
			+n m^{1-\frac35(1-\beta)}+m d^{2\alpha-1}\right).
		\end{equation}
	\end{lemma}
	\begin{proof}
		For each $v\in V$ and power of two $\hat d<2d$ in \Cref{lem:clique-degree-tests}, evaluate $D_{v,\hat d}$. If the sample contains a neighbor of $v$, search for a $K_{k-1}$ in $N_v$.
		
		Independently partition $V$ into $\hat d$ balanced parts and form the list for $N_v$. Each part contains $O(n/\hat d)$ vertices, and testing membership in $N_v$ takes one query. Taking $\lambda=\sqrt{n/\hat d}$ in \Cref{lem:clique-learn-set} bounds both witness sizes for learning an entry by $\widetilde O(\sqrt{n/\hat d})$ for every partition. Search this list for a $K_{k-1}$ using the single walk for $\hat d\leq m^{3/10}$ and the nested walks for $\hat d>m^{3/10}$. Applying \Cref{lem:clique-vertex-learning} with the same $\lambda$ gives positive witness size $\widetilde O(1)$ and negative witness size
		\begin{equation}
			\label{eq:clique-first-local}
			\begin{cases}
				\widetilde O(\hat d^{4-4/k}+n\hat d^{1-2/k}),&\hat d\leq m^{3/10},\\
				\widetilde O(\hat d^{2\alpha}+n\hat d^{2\beta-1}),&\hat d>m^{3/10}.
			\end{cases}
		\end{equation}
		Take the conjunction of $D_{v,\hat d}$ and the predicate that the list contains a $K_{k-1}$. The OR of these conjunctions over $v,\hat d$, the samples and the partitions defines $f^{(1)}$.
		
		\emph{Correctness and positive witness size.} A $K_{k-1}$ in the list consists of distinct neighbors of $v$, so it forms a $K_k$ together with $v$. Conversely, fix a $K_k$ with a vertex $v$ with $\deg(v)\leq d$. The least power of two $\hat d\geq \deg(v)$ satisfies $\hat d<2\deg(v)\leq2d$. By \Cref{lem:clique-degree-tests}, the sample contains a neighbor of $v$ with constant probability. Independently, the list contains all of $N_v$ with probability at least $1-n^{-10}$ by \Cref{lem:clique-partition}. On these choices the conjunction is true and its positive witness size is $\widetilde O(1)$. The claim follows from \eqref{eq:clique-average-positive}.
		
		\emph{Negative witness size.} If $G$ contains no $K_k$, every neighborhood search returns zero. The predicates $D_{v,\hat d}$ contribute $\widetilde O(n^2)$ in total. For each $\hat d$, we need the bound in \eqref{eq:clique-first-local} only for vertices with $D_{v,\hat d}(G)=1$. By \eqref{eq:clique-average-negative} and \Cref{lem:clique-degree-tests}, we may therefore multiply that bound by $\min\{n,2m/\hat d\}$.
		
		For $\hat d\leq m^{3/10}$, the two terms in the first line of \eqref{eq:clique-first-local} satisfy
		\begin{equation*}
			\frac{2m}{\hat d}\hat d^{4-4/k}\leq 2m^{19/10-6/(5k)},\qquad
			n\min\{n,2m/\hat d\}\hat d^{1-2/k}\leq n^{1+2/k}(2m)^{1-2/k}.
		\end{equation*}
		The second inequality uses $\min\{a,b\}\leq a^{2/k}b^{1-2/k}$ for $a,b>0$. For $m^{3/10}<\hat d<2d$, we use $2\alpha-1>0$ and $2\beta-2<0$ to obtain
		\begin{equation*}
			\frac{2m}{\hat d}\bigl(\hat d^{2\alpha}+n\hat d^{2\beta-1}\bigr)
			=O\!\left(md^{2\alpha-1}+nm^{1-\frac35(1-\beta)}\right).
		\end{equation*}
		Summing over the $O(\log n)$ choices of $\hat d$ proves \eqref{eq:clique-first-negative}.
	\end{proof}
	
	For fixed $Y$, membership in $V_Y$ is an OR of $|Y|=O(n/d)$ adjacency bits. The corresponding positive and negative witness sizes are $O(1)$ and $O(|Y|)$, respectively. We use these bounds in both remaining searches.
	
	\begin{lemma}[{A vertex of small degree in $G[V_Y]$}]
		\label{lem:clique-second-case}
		If $f_Y^{(2)}(G)=1$, then $G$ contains a $K_k$. Suppose $G[V_Y]$ contains a $K_k$ with a vertex $v$ such that $\deg(v)>d$ and $|N_v\cap V_Y|\leq d$. Then $f_Y^{(2)}(G)=1$ and $w_+(G,W_Y^{(2)})=\widetilde O(1)$. For every fixed $Y$ and every graph with no $K_k$,
		\begin{equation}
			\label{eq:clique-second-negative}
			w_-(G,W_Y^{(2)})
			=\widetilde O(n^2+m d^{2\alpha-1}+nm d^{2\beta-2}).
		\end{equation}
	\end{lemma}
	\begin{proof}
		Search over all $v\in V$ and powers of two $\hat d\geq d$ in \Cref{lem:clique-degree-tests}. Evaluate $D_{v,\hat d}$ using the neighborhood of $v$ in $G$. If the sample contains a neighbor of $v$, search for a $K_{k-1}$ in $N_v\cap V_Y$.
		
		Independently of the sample, choose a uniformly random balanced partition $\Pi$ of $V$ into $\lceil d\rceil$ parts to represent $N_v\cap V_Y$. To decide whether $w$ belongs to this set, query $vw$ and check $w\in V_Y$ only if $vw\in E$. The positive witness size is $O(1)$ and the negative witness size is $O(1+|Y|\mathbbm{1}_{vw\in E})$. Let
		\begin{equation*}
			t_{\max}=\max_{B\in\Pi}\bigl(|B|+|Y|\,|N_v\cap B|\bigr),\qquad
			\lambda=\frac{\sqrt{n\hat d}}{d}.
		\end{equation*}
		By \Cref{lem:clique-learn-set}, both witness sizes for learning an entry are $\widetilde O(\lambda+t_{\max}/\lambda)$. Applying \Cref{lem:clique-vertex-learning} with the same $\lambda$ gives the following bounds for the neighborhood search.
		\begin{equation}
			\label{eq:clique-second-local}
			w_+=\widetilde O(1+t_{\max}/\lambda^2),\qquad
			w_-=\widetilde O\bigl(d^{2\alpha}+d^{2\beta}(\lambda^2+t_{\max})\bigr).
		\end{equation}
		Take the conjunction of $D_{v,\hat d}$ and the predicate that the list contains a $K_{k-1}$. The OR of these conjunctions over $v,\hat d$, the samples and the partitions defines $f_Y^{(2)}$.
		
		Since $|Y|=O(n/d)$, applying \Cref{lem:clique-partition} to $N_v$ gives
		\begin{equation}
			\label{eq:clique-second-average}
			\E_\Pi t_{\max}
			=\widetilde O\!\left(\frac nd\left(1+\frac{\deg(v)}d\right)\right).
		\end{equation}
		
		\emph{Correctness and positive witness size.} A $K_{k-1}$ in the list forms a $K_k$ together with $v$ even if $v\notin V_Y$. Conversely, fix a clique and a vertex $v$ as in the lemma. Choose $\hat d$ with $\deg(v)\leq\hat d<2\deg(v)$. Since $\deg(v)>d$, this choice is included in the search. By \Cref{lem:clique-degree-tests,lem:clique-partition}, with constant probability the sample contains a neighbor of $v$ and the list contains all of $N_v\cap V_Y$. On this event the conjunction is true. By \eqref{eq:clique-second-average}, $\E_\Pi t_{\max}=\widetilde O(\lambda^2)$. Since $t_{\max}$ is nonnegative, conditioning on an event of constant probability preserves this upper bound up to a constant factor. Thus \eqref{eq:clique-second-local} and \eqref{eq:clique-average-positive} give the claimed positive witness size.
		
		\emph{Negative witness size.} If $G$ contains no $K_k$, the predicates $D_{v,\hat d}$ contribute $\widetilde O(n^2)$ in total. For fixed $\hat d$, the partition is independent of the sample. We may therefore average \eqref{eq:clique-second-local} over $\Pi$ using \eqref{eq:clique-second-average} and multiply the result for each $v$ by $\P[D_{v,\hat d}(G)=1]$. Since $\hat d\geq d$, the contribution of the neighborhood searches at this value of $\hat d$ is at most
		\begin{equation*}
			\begin{aligned}
				&\widetilde O\!\left(\sum_{v\in V}\P[D_{v,\hat d}(G)=1]
				\bigl[d^{2\alpha}+nd^{2\beta-2}(\hat d+\deg(v))\bigr]\right)\\
				&\qquad=\widetilde O\!\left(md^{2\alpha-1}+nm d^{2\beta-2}\right).
			\end{aligned}
		\end{equation*}
		Here we used $\sum_v\P[D_{v,\hat d}(G)=1]\leq2m/\hat d$ and $\sum_v \deg(v)\leq2m$. Summing over $\hat d$ proves \eqref{eq:clique-second-negative}.
	\end{proof}
	
	\begin{lemma}[{Large degrees in $G[V_Y]$}]
		\label{lem:clique-third-case}
		Suppose $h^{\mu_0}\leq m\leq h^2$. If $f_Y^{(3)}(G)=1$, then $G$ contains a $K_k$. Suppose $|V_Y|\leq c_0h$ and $G[V_Y]$ contains a $K_k$ each of whose vertices has more than $d$ neighbors in $V_Y$. Then $f_Y^{(3)}(G)=1$ and $w_+(G,W_Y^{(3)})=\widetilde O(1)$. For every fixed $Y$ and every graph with no $K_k$,
		\begin{equation}
			\label{eq:clique-third-negative}
			w_-(G,W_Y^{(3)})
			=\widetilde O\!\left(\frac{n^2m}{d^4}+\frac{nm^2}{d^3}+C_k(h,m)^2\right).
		\end{equation}
	\end{lemma}
	\begin{proof}
		Choose a uniformly random balanced partition $\Pi$ of $V$ into $\lceil h\rceil$ parts. The list for $V_Y$ has length $h'=\lceil h\rceil\lceil c_1\log n\rceil$. Each part contains $O(n/h)$ vertices, and membership in $V_Y$ is an OR of $|Y|$ adjacency bits. Taking $\lambda=\sqrt{n|Y|/h}$ in \Cref{lem:clique-learn-set} bounds both witness sizes for learning an entry by $\widetilde O(\sqrt{n|Y|/h})=\widetilde O(n/\sqrt m)$, since $|Y|=O(n/d)$ and $hd=m$.
		
		Choose a uniformly random subset of $\min\{h',\lceil(h'/d)\ln(8k)\rceil\}$ indices from $[h']$. Learn the corresponding entries in increasing order of index and let $Z$ be the set of these entries. We include the added isolated vertices in $Z$ and assign them degree zero. Since the entries are distinct, $|Z|=O(h'/d)=\widetilde O(h/d)$ is fixed before we query the graph. By sequential composition, learning $Z$ has both witness sizes $\widetilde O(n|Z|/\sqrt m)$. Rescaling by $\sqrt m/(n|Z|)$ gives positive witness size $\widetilde O(1)$ and negative witness size $\widetilde O(n^2|Z|^2/m)$.
		
		Conditional on $Z$, use the same partition $\Pi$ to construct the list for $V_Y\cap V_Z$. For each $(z,v)\in Z\times V$, the predicate is $zv\in E$ and $v\in V_Y$, with output vertex $v$. Checking the edge first gives positive witness size $O(1)$ and negative witness size $O(1+|Y|\mathbbm{1}_{zv\in E})$. In the notation of \Cref{lem:clique-learn-set}, we can therefore take
		\begin{equation*}
			t(G)=O\!\left(n|Z|+|Y|\sum_{z\in Z}\deg(z)\right)
			=O\!\left(n|Z|\left(1+\frac{\sum_{z\in Z}\deg(z)}{d|Z|}\right)\right).
		\end{equation*}
		Apply that lemma with $\lambda=\sqrt{n|Z|/h}$ and rescale the solution for learning the entire list by $1/\sqrt{hn|Z|}$. Each vertex occurs at most once in the resulting list, even if it has several neighbors in $Z$.
		
		The lists for $V_Y\cap V_Z$ and $V_Y$ have the same length $h'$. Consider the graph induced by the listed vertices of $G$ together with the added isolated vertices. This graph has at most $m$ edges. To apply \Cref{lem:direct-sparse-clique} on $h'$ vertices, use the edge bound $m'=\max\{m,\lceil(h')^{\mu_0}\rceil\}$. Since $h^{\mu_0}\leq m\leq h^2$, we have $(h')^{\mu_0}\leq m'\leq(h')^2$ and $m'=O(m(\log n)^{\mu_0})$. The two expressions in \eqref{eq:direct-clique-bound} agree at their common endpoint and their exponents are bounded for fixed $k$. Thus replacing $h,m$ by $h',m'$ changes the bound by at most a polylogarithmic factor, even if the two pairs of parameters lie in different ranges. In particular, $C_k(h',m')=\widetilde O(C_k(h,m))$.
		
		By \Cref{prop:conditional-decision}, we can first learn $Z$, then learn the list for $V_Y\cap V_Z$ conditional on $Z$, and finally detect a $K_k$ conditional on the list. For fixed $\Pi$ and sampled indices, the resulting feasible solution satisfies the following bounds on positive and negative inputs, respectively.
		\begin{equation}
			\label{eq:clique-third-local}
			\begin{aligned}
				w_+&=\widetilde O\!\left(1+\frac{\sum_{z\in Z}\deg(z)}{d|Z|}\right),\\
				w_-&=\widetilde O\!\left(\frac{n^2|Z|^2}{m}
				+hn|Z|\left(1+\frac{\sum_{z\in Z}\deg(z)}{d|Z|}\right)+C_k(h,m)^2\right).
			\end{aligned}
		\end{equation}
		The OR over $\Pi$ and the sampled indices defines $f_Y^{(3)}$.
		
		For every fixed $Y$ and $\Pi$, each vertex of $V_Y$ occurs at most once in the first list and each index is selected with probability $|Z|/h'$. Hence
		\begin{equation}
			\label{eq:clique-third-average}
			\E_Z\!\left[\frac{\sum_{z\in Z}\deg(z)}{d|Z|}\right]
			\leq \frac{1}{dh'}\sum_{v\in V_Y}\deg(v)
			\leq\frac{2m}{dh'}\leq 2,
		\end{equation}
		where the last inequality uses $h'\geq h=m/d$. This holds even if the first list omits some vertices of $V_Y$.
		
		\emph{Correctness and positive witness size.} Every $K_k$ found in the second list consists of vertices of $G$ and hence is a $K_k$ in $G$. Conversely, fix a clique as in the lemma. Since $|V_Y|\leq c_0h$, with probability at least $1-n^{-10}$ every part of $\Pi$ contains at most $\lceil c_1\log n\rceil$ vertices of $V_Y$ by \Cref{lem:clique-partition}. On this event the first list contains all of $V_Y$, and the second list contains all of $V_Y\cap V_Z$ for every choice of $Z$.
		
		Conditional on such a partition, each clique vertex has more than $d$ neighbors in the first list. By the sampling bound in \Cref{subsec:sparse-clique-overview}, the probability that $Z$ misses all neighbors of a given clique vertex is at most $1/(8k)$. Thus the second list contains the clique with conditional probability at least $7/8$. The joint event has constant probability, so the conditional expectation of the nonnegative ratio in \eqref{eq:clique-third-average} is $O(1)$ on this event. By \eqref{eq:clique-third-local} and \eqref{eq:clique-average-positive}, the positive witness size is $\widetilde O(1)$.
		
		\emph{Negative witness size.} If $G$ contains no $K_k$, every choice of partition and indices gives a negative input to the final walk. Averaging \eqref{eq:clique-third-local} using \eqref{eq:clique-average-negative} and \eqref{eq:clique-third-average} gives the bound $\widetilde O(n^2|Z|^2/m+hn|Z|+C_k(h,m)^2)$. Substituting $|Z|=\widetilde O(h/d)$ and $h=m/d$ proves \eqref{eq:clique-third-negative}.
	\end{proof}
	
	\paragraph{Combining the cases and choosing the parameters.}
	We first combine the three searches for an arbitrary degree threshold $d$ in the range where the last walk applies.
	
	\begin{lemma}
		\label{lem:sparse-clique-preprocessing}
		Let $1\leq d\leq h=m/d\leq n$ and $m\geq h^{\mu_0}$. The query complexity of $\Clique^k_{n,m}$ is at most
		\begin{equation}
			\label{eq:sparse-clique-preprocessing}
			\begin{split}
				\widetilde O\!\Bigg(
				&n+n^{1/2+1/k}m^{1/2-1/k}
				+m^{19/20-3/(5k)}
				+\sqrt n\,m^{1/2-\frac3{10}(1-\beta)}\\
				&+\sqrt m\,d^{\alpha-1/2}
				+\sqrt{nm}\,d^{\beta-1}
				+\frac{n\sqrt m}{d^2}
				+\frac{\sqrt n\,m}{d^{3/2}}
				+C_k(m/d,m)\Bigg).
			\end{split}
		\end{equation}
	\end{lemma}
	
	\begin{proof}
		The first search is independent of $Y$. For the other two searches, take the OR for each fixed $Y$ and then average over $Y$. Since $Y$ is uniform among sets of its size, \Cref{thm:var-time-search} gives the following function and feasible solution.
		\begin{equation*}
			\begin{aligned}
				f&=f^{(1)}\lor\bigvee_Y\bigl(f_Y^{(2)}\lor f_Y^{(3)}\bigr),\\
				W&=W^{(1)}\lor\bigvee_Y\binom n{|Y|}\cdot\bigl(W_Y^{(2)}\lor W_Y^{(3)}\bigr).
			\end{aligned}
		\end{equation*}
		By \Cref{lem:clique-first-case,lem:clique-second-case,lem:clique-third-case}, $f(G)=1$ implies that $G$ contains a $K_k$.
		
		Conversely, fix a $K_k$ with vertex set $K$. If some vertex of $K$ has degree at most $d$ in $G$, then \Cref{lem:clique-first-case} gives $f^{(1)}(G)=1$ and $w_+(G,W^{(1)})=\widetilde O(1)$. Otherwise \eqref{eq:sparse-clique-retention} and our choice of $c_0$ give $K\subseteq V_Y$ and $|V_Y|\leq c_0h$ simultaneously with probability at least $3/4$.
		
		Fix such a $Y$. If some $v\in K$ has at most $d$ neighbors in $V_Y$, then $\deg(v)>d$ in $G$ and \Cref{lem:clique-second-case} applies. If all vertices of $K$ have more than $d$ neighbors in $V_Y$, then \Cref{lem:clique-third-case} applies. In either case the OR of the last two searches is true with positive witness size $\widetilde O(1)$. Equation~\eqref{eq:clique-average-positive} now gives $w_+(G,W)=\widetilde O(1)$. Thus $f=\Clique^k_{n,m}$ with the claimed positive witness bound.
		
		If $G$ contains no $K_k$, then \Cref{thm:var-time-search} and \eqref{eq:clique-average-negative} give $w_-(G,W)=w_-(G,W^{(1)}) +\E_Y w_-(G,W_Y^{(2)})+\E_Y w_-(G,W_Y^{(3)})$. Substitute \eqref{eq:clique-first-negative}, \eqref{eq:clique-second-negative} and \eqref{eq:clique-third-negative}. The square root of each summand gives the corresponding term of \eqref{eq:sparse-clique-preprocessing}. Rescaling to balance the two witness bounds and applying \Cref{thm:decision-to-state-conversion,thm:state-conversion-complexity} gives the claimed query complexity.
	\end{proof}
	
	\begin{proof}[Proof of \Cref{thm:sparse-clique}]
		Choose $d=m^{\tau_k}$ and $h=m^{1-\tau_k}$. We first verify that $C_k(h,m)$ applies in the third search and then bound the remaining costs of preprocessing.
		
		\emph{Verification of the sparsity conditions.} Since $m=h^{\kappa_k}$, it suffices to compare $\kappa_k$ with $\mu_0,\mu_1$ and $2$. We also record the bounds needed to analyze the neighborhood searches and the cost of learning the lists. We claim that
		\begin{equation*}
			\frac3{10}\leq\tau_k\leq\frac12,\qquad \sigma_k+3\tau_k\geq2,\qquad
			\begin{cases}
				\mu_0\leq\kappa_k\leq\min\{\mu_1,2\},&4\leq k\leq11,\\
				\mu_1\leq\kappa_k\leq2,&k\geq12.
			\end{cases}
		\end{equation*}
		For $4\leq k\leq11$, substituting the eight values of $k$ into \eqref{eq:sparse-clique-exponents} gives these inequalities, $1/2<\sigma_k<1$ and $1\leq\lambda_k\leq\kappa_k$.
		
		For $k\geq12$, we have $\mu_1\leq13/8$ and $\alpha_{k-1}\geq9/5$. After clearing denominators, these inequalities reduce to $2k^2-27k+38\geq0$ and $k^2-13k+16\geq0$, respectively. Both hold at $k=12$ and their left sides increase thereafter. Since $a_k<1$, $b_k<1/2$ and $\alpha_{k-1}-1/2\geq13/10$, \eqref{eq:sparse-clique-exponents} gives $\tau_k<1/2$.
		
		For the lower bound $\tau_k\geq5/13$, it suffices by \eqref{eq:sparse-clique-exponents} to show that
		\begin{equation*}
			8a_k+13b_k-5\alpha_{k-1}-4
			=\frac12-\frac{48k-40}{\Delta_k}+\frac{30k-40}{\Delta_{k-1}}\geq0.
		\end{equation*}
		At $k=12$ the expression equals $3869/33034>0$. For $k\geq13$, it exceeds $1/2-18k/\Delta_k>0$ since $\Delta_{k-1}<\Delta_k$ and $\Delta_k>36k$. It follows that $\mu_1\leq13/8\leq\kappa_k<2$ and $\sigma_k\geq1/2+(13/10)(5/13)=1$. In particular, $\sigma_k+3\tau_k>2$.
		
		Thus in both cases $d\leq h$ and $h^{\mu_0}\leq m\leq h^2$. Substituting $h=m^{1-\tau_k}$ into \eqref{eq:direct-clique-bound} and using \eqref{eq:sparse-clique-exponents} gives
		\begin{equation}
			\label{eq:sparse-clique-balance}
			C_k(h,m)=m^{a_k+b_k}d^{-a_k}
			=m^{\sigma_k}=\sqrt m\,d^{\alpha_{k-1}-1/2}.
		\end{equation}
		The constraint $h\leq n$ holds exactly when $m\leq n^{\kappa_k}$, which is the range we consider first. In this range the two terms in \eqref{eq:sparse-clique-preprocessing} for learning $Z$ and the list for $V_Y\cap V_Z$ satisfy
		\begin{equation*}
			\frac{n\sqrt m}{d^2}\leq n,\qquad
			\frac{\sqrt n\,m}{d^{3/2}}\leq\sqrt{n m^{\sigma_k}}
			\leq\max\{n,m^{\sigma_k}\}.
		\end{equation*}
		These inequalities follow from $\tau_k\geq3/10$ and $\sigma_k+3\tau_k\geq2$, respectively.
		
		\emph{Neighborhood searches.} We now verify that the cutoff $m^{3/10}$ in the first search suffices for every $k\geq4$. Recall that $\beta=\beta_{k-1}$. We use the two inequalities
		\begin{equation*}
			\frac{19}{20}-\frac{3}{5k}\leq\sigma_k,\qquad
			\frac3{10}(1-\beta)\geq\frac{2(1-\sigma_k)}{k+2}.
		\end{equation*}
		For $4\leq k\leq11$, both follow by direct substitution of $\sigma_k$ and $\beta_{k-1}$. For $k\geq12$, they follow from $\sigma_k\geq1$ and $\beta<1$.
		
		The first inequality gives $m^{19/20-3/(5k)}\leq m^{\sigma_k}$. Since $d=m^{\tau_k}\geq m^{3/10}$ and $\beta<1$, the second gives
		\begin{equation*}
			\sqrt{nm}\,d^{\beta-1}
			\leq \sqrt n\,m^{1/2-\frac3{10}(1-\beta)}
			\leq \left(n^{1/2+1/k}m^{1/2-1/k}\right)^{k/(k+2)}
			\left(m^{\sigma_k}\right)^{2/(k+2)}.
		\end{equation*}
		This weighted geometric mean is at most the larger of its two arguments. Together with \eqref{eq:sparse-clique-balance}, these bounds reduce \eqref{eq:sparse-clique-preprocessing} to $\widetilde O(n+n^{1/2+1/k}m^{1/2-1/k}+m^{\sigma_k})$. When $k\geq12$, the middle term is at most $\max\{n,m\}\leq\max\{n,m^{\sigma_k}\}$.
		
		\emph{Applying the walk directly.} For $m\geq n^{\kappa_k}$, we have $m\geq n^{\mu_0}$, so \Cref{lem:direct-sparse-clique} applies to the original graph. At $m=n^{\kappa_k}$ we have $h=n$ and $C_k(n,m)=m^{\sigma_k}$ by \eqref{eq:sparse-clique-balance}. In each subsequent range the power of $m$ in $C_k(n,m)$ is less than $\sigma_k$. The two expressions for $C_k$ agree where they meet, so $C_k(n,m)\leq m^{\sigma_k}$ throughout this range. We may also use \Cref{thm:dense-clique} for every $m$, which gives the first bound in \Cref{thm:intro-sparse-clique}.
		
		For $k\geq12$, we have $\kappa_k\geq\mu_1$, so the direct bound above the threshold is $n^{a_k}m^{b_k}$. Below the threshold, $m^{\sigma_k}\leq n^{a_k}m^{b_k}$ since $\sigma_k>b_k$ and the two expressions agree at the threshold. This proves the simplified bound in the theorem.
		
		Expanding \eqref{eq:sparse-clique-exponents} gives the stated asymptotics. To obtain the simpler bound in the abstract for $4\leq k\leq11$, observe that $\sigma_k<1$ and $n^{1/2+1/k}m^{1/2-1/k}\leq\max\{n,m\}$. Thus $\widetilde O(n+m)$ queries suffice. Since $1\leq m\leq n^2$, we have $n+m\leq2n\sqrt m$ and $n+m\leq n+m^{11/10}$.
		
		For $k\geq12$, use $0<a_k<1$, $b_k<1/2$ and $1/2<\alpha_{k-1}<2$ to obtain
		\begin{equation*}
			\sigma_k<\frac12+
			\frac{a_k(\alpha_{k-1}-1/2)}{a_k+\alpha_{k-1}-1/2}
			<\frac12+\frac{3/2}{1+3/2}=\frac{11}{10}.
		\end{equation*}
		Since $n^{a_k}m^{b_k}\leq n\sqrt m$ and $m\geq1$, this yields $\widetilde O(\min\{n\sqrt m,n+m^{11/10}\})$.
	\end{proof}
	
	\section*{Acknowledgments}
	
	AC is supported by ERC Starting Grant 101163189 and ARIA grant PR-SCTR-00292. ASG received support from the National Science Foundation (grant 26-17356) and the Department of Energy (grant DE-SC0020264 and the Office of Science, Office of Advanced Scientific Computing Research, Accelerated Research in Quantum Computing program). SP acknowledges the support from the Dutch Ministry of Education, Culture, and Science through Gravitation project ``Challenges in Cyber Security - 024.006.037'' for this work.
	
	\section*{AI Acknowledgment}
	All the main ideas and most of the proofs are our own. We used OpenAI’s GPT 6 Astra and GPT 6.2 Astra for literature searches and manuscript preparation. In particular, GPT 6 Astra helped identify errors in earlier drafts and fill gaps in proofs, while GPT 6.2 Astra helped improve the exposition. We take full responsibility for the final manuscript, including all mathematical claims.
	
	\IfFileExists{alphaurl.bst}{\bibliographystyle{alphaurl}}{\bibliographystyle{alpha}}
	\clearpage
	\bibliography{references}
	
\end{document}